\pdfoutput=1
\documentclass[11pt]{article}
\usepackage{graphicx,color} 
\usepackage{jheppub}
\usepackage{hyperref}
\usepackage{pgfplots}
\pgfplotsset{compat=1.18}
\usepackage{enumitem}
\usepackage{amsmath}
\usepackage{amssymb}
\usepackage{relsize}
\usepackage{xcolor}
\usepackage{enumerate}
\usepackage{mathtools}
\usepackage{comment}
\usepackage[utf8]{inputenc}
\usepackage{subcaption}
\usepackage{tikz}
\usepackage[section]{placeins}
\usepackage[compat=1.1.0]{tikz-feynman}
\usetikzlibrary{decorations.pathmorphing,decorations.markings,arrows.meta}
\usepackage{parskip}
\usepackage{multirow}
\usepackage{bbold}
\newcommand{\beq}{\begin{equation}}
\newcommand{\eeq}{\end{equation}}
\usepackage{float}

\def\d{\delta}

\def\D{\Delta}
\def\o{\omega}

\def\f{\phi}
\def\F{\Phi}

\def\s{\psi}
\def\c{\sigma}

\def\g{\gamma}
\def\G{\Gamma}

\def \O{\mathcal{O}}

\def\x{\mathbf{x}}

\def\la{\langle}
\def\ra{\rangle}
\def\vf{\varphi}
\def\s{\sigma}
\def\ls{\mathcal{L}_\sigma}
\newcommand{\nn}{\nonumber\\}

\usepackage[normalem]{ulem}

\title{Renormalisation Group Flow in Long Range Ising Model with Disorder 
}

\author{Parijat Dey} \emailAdd{parijat.dey@bose.res.in}
\author{and Dipyendu Dhar} \emailAdd{dipyendu.dhar@bose.res.in}
\affiliation{Department of Astrophysics and High Energy Physics,\\
S.N. Bose National Centre for Basic Sciences,
Salt Lake, Kolkata 700106, India}

\abstract{We study random field long range Ising model in $d$ dimensions with interaction that decays with distance  as $ 1/r^{d+\sigma}$. We consider two types of disorder, characterised by the correlations of the random field $h(x)$: 
(i) short range correlated with $\overline{h(x)h(x')}\sim\delta^d(x-x')$  and (ii) long range, power-law correlated with $\overline{ h(x)h(x')}\sim |x-x'|^{-d+\rho}$. We study these models using perturbative renormalisation group (RG) near the upper critical dimension $d=d_{uc}-\epsilon$ and compute the $\beta$-function to $O(\epsilon^2)$. We show that the theory flows to a non-trivial fixed point which depends on the nature of disorder. The fixed point becomes unstable below a critical dimension, which depends on $d$ and $\sigma$. For long range disorder,  we show that there exists a family of continuously varying fixed points, labeled by $\rho$ and $ \sigma$, each describing a distinct conformal field theory (CFT). We compute the anomalous dimensions of operators in these CFTs. The fixed point admits a supersymmetric description in terms of a  Parisi-Sourlas CFT when  $\rho=2-\sigma$. In this case the anomalous dimensions of a set of operators in $d$ dimensions agree with the critical exponents of the pure long range Ising model in $d-2$ dimensions to $O(\epsilon^2)$. This is consistent with the Parisi-Sourlas conjecture of dimensional reduction from $d$ to $d-2$ for the long range disorder with $\rho=2-\sigma$.
}
\usepackage[compat=1.1.0]{tikz-feynman}
\tikzfeynmanset{warn luatex=false}   

\makeatletter
\def\tikzfeynman@luatex@required@path{}
\def\tikzfeynman@luatex@required@key{}
\makeatother
\begin{document}

\maketitle

\section{Introduction}
Long-range interactions, decaying as a power law of distance, arise naturally in many physical systems: from dipolar magnets \cite{Aharony:1973} and spin glasses \cite{Kotliar:1983} to systems with Coulomb-like interactions \cite{Levin_2014}.
The long range Ising model (LRIM)  provides a simple setting in which one can study  such interactions which decay with distance $r$ as $\sim r^{-d-\s}$   in $d$ dimensions.  
 The long range interaction is parameterised by the decay exponent $\s$ which acts as a continuously tunable parameter, playing a role similar to the spatial dimension in short range models where only nearest neighbours interact. Varying $\s$ at fixed dimension takes the system from a Gaussian regime, through a nontrivial long range regime, to a crossover into short range Ising model (SRIM) \cite{Fisher:1972zz,Sak:1973oqx,PhysRevLett.89.025703,leuzzi2013, Behan:2017emf}. The presence of long range interactions can induce critical behavior in one dimensional systems where it is otherwise absent.
 This makes the LRIM an ideal laboratory for testing the renormalization group (RG) ideas in a controlled way,  
using both field theoretic and numerical methods \cite{Dyson:1969,Thouless:1969,Frohlich:1982,Honkonen1990CriticalBO,Defenu:2014bea,Angelini:2014koy,Behan:2017dwr, Benedetti:2020rrq, Zheng:2026eti,Antunes:2026kvg}.
The LRIM  was shown to be conformally invariant \cite{Paulos:2015jfa} and described by a non local conformal field theory (CFT) without any conserved stress tensor. Hence its CFT data can also be constrained using conformal bootstrap methods \cite{Behan:2018hfx, Behan:2023ile}.

Randomly distributed disorder coupled to LRIM adds a layer of richness in the phase diagram, driving the system to a new universality class controlled by a zero temperature fixed point which is a function of disorder strength \cite{Villain, Bray1985,Fisher1986}. The presence of quenched disorder in physical systems is related to impurities and could be realised in experiments, for instance in diluted antiferromagnets in a uniform field  \cite{Fishman_1979,belanger}. Impurities that are time independent or frozen or without dynamics are called quenched. Recent developments in random field Ising model (RFIM) have  renewed interest in the study of disorder systems. 
Historically, the RFIM has been studied extensively, most notably in connection with dimensional reduction and its breakdown \cite{Grinstein_76, Imry_Ma, Aharony_Imry_Ma, A_P_Young_1977, parisi1979, nattermann,Br_zin_1998,Hikami_2019}. Dimensional reduction is the claim that the random field system in $d$ dimensions behaves critically like the pure system in $d-2$ dimensions, known as the Parisi-Sourlas (PS) conjecture. This prediction holds to all orders in perturbation theory  and is related to the presence of an underlying supersymmetric CFT in $d$ dimensions: the Parisi-Sourlas supersymmetric CFT (SCFT$_d$). See \cite{Rychkov:2023rgq} for a review and \cite{Kaviraj:2024cwf, LeFloch:2025qjc} for recent developments.{ It was shown to fail in $d=3$ \cite{Imbrie1984,Bricmont1987}}.  In a series of papers, the authors of \cite{Kaviraj:2019tbg,Kaviraj:2020pwv,Kaviraj:2022bvd,Trevisani:2024djr} revisited the perturbative RG of the RFIM to understand when and why dimensional reduction fails. They reformulate the theory using  Cardy’s replica method \cite{cardy_1996} and study the perturbative RG in terms of Cardy fields. They show that the CFT describing the PS supersymmetric fixed point of the RFIM in $d$ dimensions reduces to an ordinary non-supersymmetric CFT in $d-2$ dimensions, putting dimensional reduction on a firm footing. 
These two different models have the same critical exponents. 
They show that the PS fixed point is stable  near the upper critical dimension $d_{uc}=6$ and dimensional reduction holds there. As $d$ decreases, the fixed point  becomes unstable  near $d\sim 4.6$ and the dimensional reduction breaks down due to the presence of relevant perturbations that were previously irrelevant. 

The RFIM has been studied  using non perturbative functional renormalisation (NP-FRG) as well as numerical methods \cite{Tarjus:2004wyx, Tissier:2011zz, Tissier:2011mv, tissier2012,Fytas_2013,Fytas2016,Fytas:2016itl}. In the NP-FRG framework, the breakdown of dimensional reduction is related to a strong cusp-like non analyticity in the fixed point cumulants of the random field. 
The RFIM with short range correlated disorder in one dimension has been studied in \cite{Balog:2014pja}, where there is a critical value $\s_c=0.379$ above and below which there the system shows different critical behavior. The breakdown of PS SUSY and the dimensional reduction in the RFIM as a function of $d$ and the number of global symmetry components $N$ for $O(N)$ models was observed in \cite{Baczyk:2013uda, Tarjus:2024mop}. 
The breakdown of dimensional reduction in the long range random field Ising (LRRFIM) model for $d=3$  has been shown in \cite{Baczyk:2013ula}. 
This approach was later extended to the three dimensional LRRFIM with long range correlated random fields \cite{Baczyk_2013} where they showed that there is a critical value of $\s >0.71$ beyond which the dimensional reduction breaks down.  The NP-FRG results are shown to be in good agreement with large-scale lattice simulations of the RFIM in $d=5$ \cite{Balog:2020sre}.

 In this work we take a different approach to study LRRFIM. We follow the idea of \cite{Kaviraj:2020pwv} and revisit the model using the tools of perturbative quantum field theory and RG. Specifically, we use the replica method and Cardy transforms to understand the PS conjecture and the stability of the fixed point associated to LRRFIM. We focus on two types of correlations in the random fields $h(x)$ in $d$ dimensions: short range correlated with $\overline{ h(x) h(x')}\sim \d^d(x-x')$ and long range correlated with $\overline{h(x)h(x')} \sim |x-x'|^{-d+\rho}$. We study how the different disorders lead to different fixed points. We show that the long range disorder fixed point admits a SUSY description for $\rho=2-\s$, given by PS CFT, as mentioned in \cite{Baczyk_2013}. For other values of $\rho$ as well as for the short range disorder we do not find any supersymmetric PS CFT.

\begin{figure}[!htbp]
\centering
\begin{tikzpicture}[>=Stealth,
    flow/.style={thick, gray!70,
      decoration={markings, mark=at position 0.55 with {\arrow{Stealth}}},
      postaction={decorate}},
    fp/.style={circle, fill=black, inner sep=1.6pt},
    susy/.style={star, star points=5, star point ratio=2.3,
      fill=red!80!black, draw=red!50!black, inner sep=1.6pt}
  ]

  \draw[->, thick] (0,0) -- (8.4,0) node[below] {$\rho$};
  \draw[->, thick] (0,0) -- (0,4.6) node[left] {$\lambda^{(\rho)}_*$};

  \draw[dashed, gray] (0.6,0.25) -- (7.6,0.25)
    node[right, font=\small, teal] {Gaussian};

 \draw[very thick, blue!70!black]
   plot[domain=0.6:7.6, samples=60, smooth] (\x, {0.8 + 0.15*(exp(0.45*(7.6-\x))-1)});

  \coordinate (S) at (4.6,1.290);
  \draw[flow] (4.6,0.25) -- (4.6,1.447);
  \draw[densely dotted] (4.6,0) -- (4.6,0.25);
  \node[below] at (4.6,0) {$\rho=2-\s$};
  \node[susy] at (S) {};
  \node[above right=4pt and -2pt, align=center, font=\small, red!60!black] at (S)
    {SUSY fixed point\\(Parisi--Sourlas CFT)};
    \end{tikzpicture}
\caption{Schematic diagram of the fixed point $\lambda^{(\rho)}_*$ as a function of $\rho$ for a fixed $\s$. For $\rho=2-\s$ the fixed point, denoted by the red star, has a supersymmetric description in terms of a Parisi Sourlas CFT. The $\lambda^{(\rho)}_*=0$ corresponds to the free theory, described by a Gaussian Lagrangian.}
\label{fig:fixedPoint_with_rho}
\end{figure}
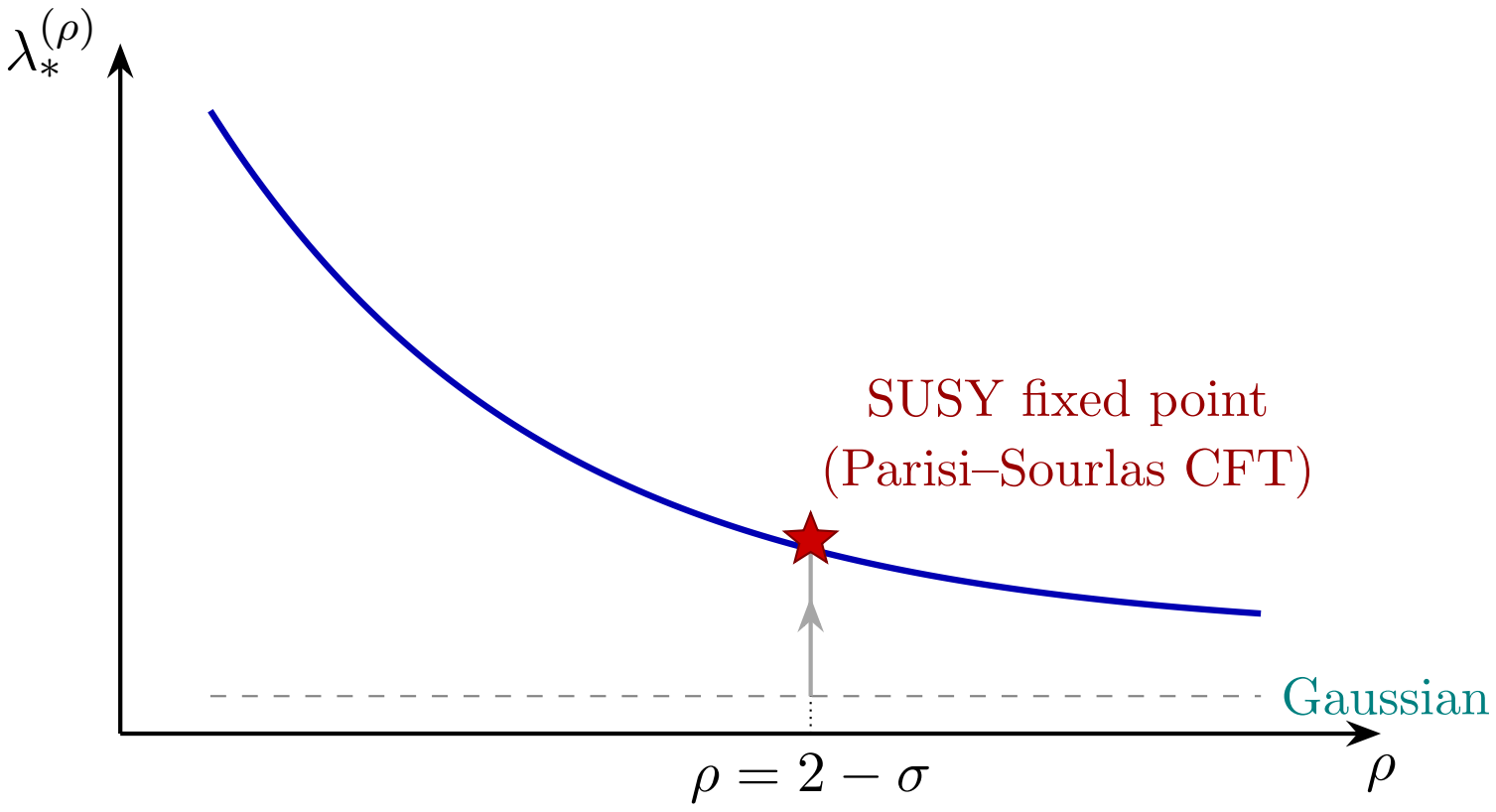

Below we summarise the main results of this paper. 
\begin{itemize}[leftmargin=0pt]
    \item We show that the LRRFIM flows to a non-trivial fixed point which depends on the nature of disorder. For long range correlated disorder, described by the Lagrangian \eqref{eqn:action0rho}, the RG flow admits a family of fixed points \eqref{eqn:fp_rho}, labeled by $\rho$ and $\s$, each describing a distinct CFT. We schematically show the behavior of the fixed point $\lambda^{(\rho)}_*$ as a function of $\rho$ and the emergence of a supersymmetry for $\rho=2-\s$ in Fig.\ref{fig:fixedPoint_with_rho}. The actual figure is given in the main text in Fig. \ref{fig:fixedpoint}.
\end{itemize}
We find the anomalous dimensions of a set of operators in the following models to be the same upto $O(\epsilon^2)$.
    \begin{itemize}[leftmargin=0pt]
     \item The anomalous dimensions of $\f^n$ in LRIM without disorder in $d=2\s-\epsilon$ \eqref{eqn:gphin}. 
     \item The anomalous dimensions of $\vf^n$  in RFLRIM with long range disorder with  $\rho=2-\s$ in  $d=2\s+2-\epsilon$ \eqref{eqn:gphin_lrn}.
\end{itemize}
We find a relation between the fixed points of the following models upto $O(\epsilon^2)$.
    \begin{itemize}[leftmargin=0pt]
    \item The fixed point \eqref{eqn:fp_lri} of a pure LRIM, described by the Lagrangian \eqref{eqn:lri_rychkov} in $d=2\s-\epsilon $. 
    \item The fixed point of a LRRFIM  with long range disorder \eqref{eqn:fp_rho}, described by the Lagrangian  \eqref{eqn:action0rho} with exponent $\rho=2-\s$ in $d=2+2\s-\epsilon$.
    \item The fixed point \eqref{eqn:susy_fp} of a non-local supersymmetric field theory, described by the Lagrangian \eqref{eqn:susy}  in $d=2+2\s-\epsilon$.
\end{itemize}
We find a stability condition for the fixed points of the following models.
\begin{itemize}[leftmargin=0pt]
 \item The fixed point of a LRRFIM in $d=3\s-\epsilon$ with short range correlated disorder, given by \eqref{eqn:disorder_fp}, becomes unstable  as we lower the value to $d_c$ given in \eqref {eqn:d_sigma}.
    \item The fixed point of a LRRFIM  in $d=2+2\s-\epsilon$  with long range disorder with exponent $\rho=2-\s$, given by \eqref{eqn:fp_rho}, becomes unstable near $d^{\text{LR}}_c$ given in \eqref{eqn:dc_lrn}.
    \end{itemize}
    
The rest of the paper is organised as follows. In Section \ref{sec:lrim_review} we discuss the LRI model using the framework of RG. In Section \ref{sec:rflrim} and \ref{sec:rflrim_lrn}, we study the disordered LRI model with a short range and long range correlated disorder respectively. Using the replica method and Cardy transform, we compute the beta function and the correlation functions in both these models. We conclude with a discussion and future directions in Section \ref{sec:summary}. The computational details are presented in several Appendices.

\section{Long range Ising model}\label{sec:lrim_review}
In this section we briefly discuss  the pure long range Ising model which has been extensively studied earlier in \cite{Fisher:1972zz, Sak:1973oqx, Honkonen1990CriticalBO, Picco:2012ak, Blanchard:2012xv, Angelini:2014koy, Defenu:2014bea}. 
The LRIM is described by the lattice Hamiltonian with a set of $N$ spins interacting via  a power law potential 
\begin{align}
    H_{\text{LRI}}=-J\sum_{i,j=1}^N\frac{s_i s_j}{x^{d+\sigma}_{ij}}\,,
\end{align}
where $d$ is the spatial dimension and $\s >0$ is a free parameter. The sum is over all pairs of spins $s_i=\pm 1$ on the lattice sites and $x_{ij}$ is the distance between them. The interaction strength is given by $J$. The parameter $\sigma$ controls the interaction range. For large values of $\sigma$, the interaction decays rapidly and the model behaves like the short range nearest neighbor interacting Ising model, whereas for small values of $\s$ the distant spins on the lattice sites interact strongly. This model undergoes a second order phase transition at a critical temperature. Depending on the value of the parameter $\s$ one can have different critical points, which is supported by the observations in \cite{Fisher:1972zz, Sak:1973oqx,Honkonen:1988fq,Honkonen1990CriticalBO, PhysRevLett.89.025703}.
We are interested in the continuum limit of this model which can be described by a non local conformal field theory without a conserved stress tensor \cite{Paulos:2015jfa}. Depending on the value of $\s$ there could be three possible description of the critical point of the theory.

\underline{$\boldsymbol{\s<d/2}$}:~\\
For $\s<d/2$ it is described by a Gaussian non local action of a scalar field $\f(x)$ involving the fractional Laplacian $\ls\equiv (-\partial^2)^{\s/2}$
\begin{align}
  S_{0}= \int d^dx \ \f(x) \ls \f(x)\sim  \int d^dx d^dy \frac{{}\f(x)\f(y)}{|x-y|^{d+\s}}\,.
\end{align}

\underline{$\boldsymbol{\s>\s_*}$}:~\\
For $\s>\s_*$ the critical point becomes identical to the short range Ising (SRI) model and is independent of $\s$. The value of $\s_*$ is given by
\begin{align}
    \s_*=d-2\D^{\text{SRI}}_\f\,.
\end{align}

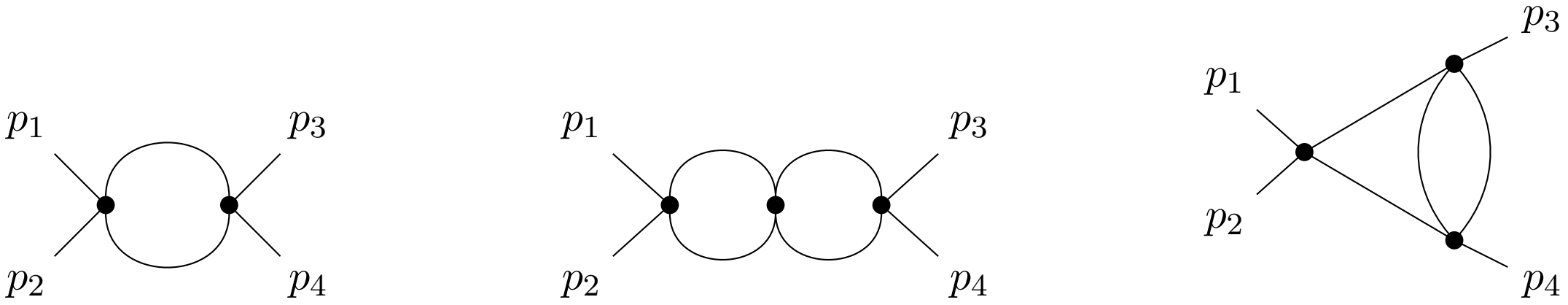
\begin{figure}[t]
\centering
\begin{subfigure}[b]{0.29\textwidth}
\centering
\begin{tikzpicture}[scale=0.8]
\begin{feynman}
  \vertex (p1) at (-1.6, 0.9) {$p_1$};
  \vertex (p2) at (-1.6,-0.9) {$p_2$};
  \vertex[dot] (a) at (-0.7,0) {};
  \vertex[dot] (b) at ( 0.7,0) {};
  \vertex (p3) at ( 1.6, 0.9) {$p_3$};
  \vertex (p4) at ( 1.6,-0.9) {$p_4$};
  \diagram*{
    (p1) -- (a), (p2) -- (a),
    (a) -- [half left]  (b),
    (a) -- [half right] (b),
    (b) -- (p3), (b) -- (p4),
  };
\end{feynman}
\end{tikzpicture}
\caption{One-loop bubble}
\label{fig:lri-bubble}
\end{subfigure}
\hfill
\begin{subfigure}[b]{0.38\textwidth}
\centering
\begin{tikzpicture}[scale=0.8]
\begin{feynman}
  \vertex (p1) at (-2.2, 0.9) {$p_1$};
  \vertex (p2) at (-2.2,-0.9) {$p_2$};
  \vertex[dot] (a) at (-1.2,0) {};
  \vertex[dot] (b) at ( 0.0,0) {};
  \vertex[dot] (c) at ( 1.2,0) {};
  \vertex (p3) at ( 2.2, 0.9) {$p_3$};
  \vertex (p4) at ( 2.2,-0.9) {$p_4$};
  \diagram*{
    (p1) -- (a), (p2) -- (a),
    (a) -- [half left]  (b),
    (a) -- [half right] (b),
    (b) -- [half left]  (c),
    (b) -- [half right] (c),
    (c) -- (p3), (c) -- (p4),
  };
\end{feynman}
\end{tikzpicture}
\caption{Two-loop chain}
\label{fig:lri-chain}
\end{subfigure}
\hfill
\begin{subfigure}[b]{0.29\textwidth}
\centering
\begin{tikzpicture}[scale=0.8]
\begin{feynman}
  \vertex (p1) at (-2.0, 0.8) {$p_1$};
  \vertex (p2) at (-2.0,-0.8) {$p_2$};
  \vertex[dot] (x) at (-1.1, 0)   {};
  \vertex[dot] (y) at ( 0.6, 1.0) {};
  \vertex[dot] (z) at ( 0.6,-1.0) {};
  \vertex (p3) at ( 1.6, 1.5) {$p_3$};
  \vertex (p4) at ( 1.6,-1.5) {$p_4$};
  \diagram*{
    (p1) -- (x), (p2) -- (x),
    (x) -- (y),
    (x) -- (z),
    (y) -- [bend left=40]  (z),
    (y) -- [bend right=40] (z),
    (y) -- (p3), (z) -- (p4),
  };
\end{feynman}
\end{tikzpicture}
\caption{Two-loop eye}
\label{fig:lri-eye}
\end{subfigure}
\caption{Diagrams contributing to the renormalisation of the quartic coupling in the pure
long-range Ising model up to two loops.}
\label{fig:lri-Zlambda}
\end{figure}

\underline{$\boldsymbol{\frac{d}{2}< \c< \c*}$}:~\\
For $ \frac{d}{2}< \c< \c*$ there is a non-trivial critical point corresponding to the long range Ising model governed by the action 
\begin{align}\label{eqn:lri_rychkov}
    S_{\text{LRI}}=S_0+\frac{g_0}{4!}\int d^dx \ \f^4(x)\,.
\end{align}
 This model can be studied perturbatively in the parameter $\epsilon$ using analytic regularisation method  \cite{Honkonen:1988fq, Honkonen1990CriticalBO, Benedetti:2020rrq,Paulos:2015jfa} near the upper critical dimension ${d_{uc}}={2}\s$ where
\begin{align}
    d=2\s-\epsilon
    \,,\quad 0<\epsilon\ll 1\,.
\end{align}
The scaling dimension of the field $\f$ is given by
\begin{align}
    \D_\f=\frac{d-\s}{2}\,.
\end{align}
The non-locality of the Gaussian term in the action \eqref{eqn:lri_rychkov} implies the vanishing  of anomalous dimension
\begin{align}\label{eqn:gamma_lri}
    \g^{\text{LRI}}_\f=0\,,
\end{align}
to all orders in perturbation theory. However, the coupling, being a local term, can be renormalised. The bare and the renormalised couplings are related via
\begin{align}
 g_0&= Z_g(g, \epsilon) g \ \mu^{\epsilon}\,,
\end{align}
where $\mu$ is a renormalisation scale. The renormalisation constant $Z_g$ can be computed using the Feynman diagrams in Fig.\ref{fig:lri-Zlambda}. The finiteness of $Z_g$ as $\epsilon \rightarrow 0$ gives us the following expression up to two loops in $g$ 
\tikzfeynmanset{warn luatex=false}
\makeatletter
\def\tikzfeynman@luatex@required@path{}
\def\tikzfeynman@luatex@required@key{}
\makeatother
\begin{align}
    Z_g&=1+\frac{3A}{2}\frac{g}{\epsilon}+\frac{9 \, A^2}{4}\frac{g^2}{\epsilon^2}-\frac{3\,F_d\,A^2}{4}\frac{g^2}{\epsilon}+O(g^3)\,,
\end{align}
where 
\begin{align}
 A&=\frac{2^{1-d}}{\Gamma(\frac{d}{2})\pi^{\frac{d}{2}}},\label{eqn:adef}\\
 F_d&=\psi\left(\frac{d}{2}\right)-2\psi\left(\frac{d}{4}\right)-\g_E\,.
\end{align}
Here $\psi(x)\equiv \frac{\G'(x)}{\G(x)}$ denotes the digamma function and $\g_E$ is the Euler Gamma function.
The $\beta$-function of  \eqref{eqn:lri_rychkov} is then given by
\begin{align}
    \beta(g)=-\epsilon g+ \frac{3 A}{2}g^2-\frac{3}{2}F_d\ A^2\, g^3+O(g^4)\,.
\end{align} 
The zero of this beta function corresponds to the LRI critical point which is given by
\begin{align}\label{eqn:fp_lri}
    g=g_*=\frac{2 \epsilon}{3 A}\bigg(1+\frac{2\, F_d}{3}\epsilon\bigg)+O(\epsilon^3)\,.
\end{align}
The fixed point has been computed in \cite{Benedetti:2020rrq} upto three loops in $\epsilon$ which differs from ours due to a different  convention. However, as we will see below, the physical quantities like the anomalous dimensions are in agreement with \cite{Benedetti:2020rrq}.

We now compute the correlation functions of the theory \eqref{eqn:lri_rychkov} at the fixed point \eqref{eqn:fp_lri}. We are interested in the scaling dimension of the composite operators $\f^n$.  The renormalised and the bare operators are related by
\begin{align}
    \f^n=Z_n(g,\epsilon)\f^n_R\,.
\end{align}
The Feynman diagrams associated with this renormalisation are given in Appendix \ref{appendix:zphi}.  The diagrams have the same topology as \ref{dig:D1}, \ref{dig:b1}, \ref{dig:T3a}, \ref{dig:chain} and \ref{dig:disjoint} in Fig.\ref{fig:Zn-delta} where all the correlators now take the same form: $\frac{1}{|p|^\s}$.
The renormalisation constant $Z_n$  upto two loop reads 
\begin{align}
   Z_n=1-\frac{n(n-1)}{4\epsilon}Ag+ \frac{n(n-1)(n-3)(n+2)}{32\epsilon^2}\,{A^2g^2}+\frac{n(n-1)^2}{16\epsilon}F_{2\s}\ {A^2g^2}+O(g^3)\,,
\end{align} 
which results in the following scaling dimension of $\f^n$ 
\begin{align}
    \D_{\f^n}&= n\frac{d-\s}{2}+\g^{\text{LRI}}_n\,.
    \end{align}
    Here $\g^{\text{LRI}}_n$ refers to the anomalous dimensions which is given by
    \begin{align}\label{eqn:gphin}
    \g^{\text{LRI}}_n&\equiv \frac{1}{Z_n}\frac{\partial Z_n}{\partial \log \mu}\bigg|_{g_*}\nn
    &=\frac{n(n-1)}{6}\epsilon-\frac{n(n-1)(n-3)}{18}F_{2\s} \ \epsilon^2+O(\epsilon^3)\,.
\end{align}
The anomalous dimension vanishes for $n=1$  which is consistent with \eqref{eqn:gamma_lri}. Note that at $O(\epsilon)$ the anomalous dimension is the same as the Wilson-Fisher (W-F) fixed point \cite{Kleinert:1991rg}. This is because of the fact that at this order the result is only due to the combinatorial factors of the Wick contractions in the UV fixed point, which is the same for LRIM and W-F theory. The difference starts appearing at $O(\epsilon^2)$. The scaling dimensions $\g_{\f^4}$ and $\g_{\f^2}$ has been computed upto $O(\epsilon^3)$ in \cite{Benedetti:2020rrq} which can be read off from the critical exponents $\omega$ and $\nu$ given in eqn (3.9) and (3.10) respectively. These results are in agreement with $n=4$ and $2$ in \eqref{eqn:gphin} which serves as a cross check. The generic expression \eqref{eqn:gphin} for all other values of $n$ is a new result to the best of our knowledge. This completes the discussion on the pure LRIM and we will now discuss the effects of having a disorder in the LRIM.

\section{Long range Ising  with short range disorder}\label{sec:rflrim}
In this section  we discuss the long range Ising model with a short range correlated disorder. 
We study this model using the replica method and Cardy transforms in Sec. \ref{sec:setup}. In Sec. \ref{sec:rg_delta}, using the tools of perturbative RG and Feynman diagrams, we  that the theory flows to a non-trivial fixed point. We compute the correlation functions of some composite operators at this fixed point in Sec. \ref{sec:corrtn}. The stability of the RG flow is analysed in Sec. \ref{sec:validity}.

\subsection{Replica method}\label{sec:setup}
We begin by describing the long range Ising model in a random magnetic field $h_i$. This can be thought of as random magnetic impurity at each lattice site $i$ with the lattice Hamiltonian
\begin{align}\label{eqn:lrihamiltonian}
    H_{\text{RFLRI}}=H_{\text{LRI}}+\sum_{i=1}^{N}h_i s_i\,.
\end{align}
The random magnetic field $h_i$ is assumed to be drawn from a Gaussian distribution with mean zero and variance $H$  
\begin{align}
    \overline{h}_i=0\,,\quad \overline{h_i h_j}=H\d_{ij}\,.
\end{align}
At the critical point,  the theory \eqref{eqn:lrihamiltonian} is described by a non local scalar field $\f(x)$  with an interaction potential $V(\f)$ and a disorder 
\begin{align}\label{eqn:lriaction}
    S[\f,h]=\int d^dx \bigg(\f(x) \ls \f(x) +V(\f)+h(x) \f(x)\bigg)\,.
\end{align}
We focus on a potential with quartic interactions 
\begin{align}\label{eqn:pot}
V(\f)=\frac{\lambda_0}{4!} \f^4\,.
\end{align}
The scalar field $\f(x)$ is coupled to a random quenched magnetic field $h(x)$ drawn form a  distribution $P(h)$ with zero mean and no spatial correlation 
\begin{align}\label{eqn:short_range_disorder}
    \overline{h(x)}&=\int \mathcal{D}h\ P(h)\ h(x)=0\,,\nn
    \overline{h(x) h(y)}&=\int \mathcal{D}h \ P(h)\ h(x) h(y)=H\d^d(x-y)\,.
\end{align}
A Gaussian white noise is an example of such distribution 
\begin{align}\label{eqn:gaussian_white}
    P(h) &\sim e^{-\frac{1}{2H}\int d^dx\ h^2(x)}\,.
\end{align}
The partition function for a fixed value of disorder $h(x)$ is given by
\begin{align}
    Z_h=\int \mathcal{D}\f \ e^{-S[\f,h]}\,.
\end{align}
The correlation functions of the theory are computed by averaging over the disorder field $h(x)$
\begin{align}\label{eqn:avg}
    \overline{\langle A(\f)\ra}=\int \mathcal{D}h P(h)\frac{\int \mathcal{D}\f A(\f) e^{-S[\f,h]}}{Z_h}\,,
\end{align}
where $\la A(\f)\ra$ denotes correlation function built out of the $\f$'s i.e.
\begin{align}
\la A(\f)\ra =\la \f(x_1)\f(x_2)\cdots  \ra    \,.
\end{align}
The presence of the factor $Z_h$ in the denominator of \eqref{eqn:avg} makes the computation difficult. However, one can use the method of replicas following \cite{cardy_1996, Castellani:2005fkd} and simplify the computation. We use $n$ copies of the disorder theory with partition function $Z^n_h$ and then insert identity  $1=\frac{Z^{n-1}_h}{Z^{n-1}_h}$ inside the $h$-integral in \eqref{eqn:avg} which gives
\begin{align}\label{eqn:replica_n}
    \overline{\langle A(\f)\ra}=\int \mathcal{D}h P(h)\frac{\int \mathcal{D}\Vec{\f} A(\f_1) e^{-\sum_{i=1}^nS[\f_i,h]}}{Z^n_h}\,, 
\end{align}
where $\Vec{\f}\equiv \f_i\,, i=1,2,\cdots n$ denote the $n$-numbers of replica fields. Although \eqref{eqn:replica_n} is valid for positive integer values of $n$, we assume that it can be analytically continued to non-integer values of $n$ and we can take the limit $n\rightarrow 0$ for which $Z^n_h\rightarrow1$. In the limit $n \rightarrow 0$, commuting the limit and the $h$ integral we get
\begin{align}\label{eqn:corrl}
   \overline{\langle A(\f)\ra}=\lim_{n \rightarrow 0}\int \mathcal{D}h P(h){\int \mathcal{D}{\vec\f} A(\f_1) e^{-\sum_{i=1}^nS[\f_i,h]}}\,.  
\end{align}
This results in a simplified version of \eqref{eqn:avg}. The next step would be to do the integral over $h$. The path integral over $h$  can be done for the distribution \eqref{eqn:gaussian_white} resulting in 
\begin{align}\label{eqn:corr2}
    \overline{\langle A(\f)\ra}=\lim_{n \rightarrow 0}{\int \mathcal{D}{\vec\f} \ A(\f_1) \ e^{-S_n[\vec{\f}]}}\,,
\end{align}
where
\begin{align}\label{eqn:action}
   S_n[\vec{\f}] &= \int d^dx\bigg[\sum_{i=1}^{n} \phi_i \mathcal{L}_{\s}\phi_i+\sum_{i=1}^{n}V(\phi_i)-H\bigg(\sum_{i=1}^{n}\phi_i\bigg)^2 \bigg]\,.
\end{align}
Note that the action in \eqref{eqn:action} does not have any disorder and can be referred to as the long range replica theory. The  disordered averaged correlation function is now mapped to a correlation function in a long range replica theory containing $n \rightarrow 0$ copies of replicas. The action is invariant under the permutation of the $n$ replica fields $\f_i$, a property we refer to as $S_n$ invariance. 

We now compute the propagators in momentum space from \eqref{eqn:action} which gives 
\begin{align}\label{eqn:prop_inv}
    \mathbf{G}^{-1}=p^{\s}\mathbb{1}-H \mathbb{M}\,,
\end{align}
where $\mathbb{M}$ is an $n \times n$ matrix whose entries are all equal to unity. Inverting  \eqref{eqn:prop_inv} gives  
\begin{align}\label{eqn:propagator}
    \mathbf{G} =\frac{\mathbb{1}}{p^\s}+\frac{H \mathbb{M}}{p^\s(p^\s-n H)}\,.
\end{align}
Note that the two terms in \eqref{eqn:propagator} have different scaling with $p$. While computing the correlation functions we we will be looking for the Feynman diagrams that are most singular in the long distance limit $p \rightarrow 0$. Hence we have to focus on the second term which is $\sim p^{-2\s}$. At this point we introduce a linear transformation in the space of the fields $\f_i$  so that all terms in the propagator have the same scaling dimension. It is convenient to redefine the replica fields $\{\f_1,\f_i,i=2,\cdots n\}$ in terms of the Cardy fields $\{\varphi, \omega,\chi_i,\,i=2,\cdots n\}$ using the following transformations \cite{Cardy:1983aa, Cardy:1985ap} 
\begin{align}\label{eqn:chi_constraint}
    \f_1 &=\varphi+\frac{1}{2}\omega \,,\nn \f_i & =\varphi-\frac{1}{2}\omega+\chi_i\,,\quad   \text{with}  \ \sum_{i=2}^{n}\chi_i=0\,.
\end{align}
We can rewrite \eqref{eqn:action} in terms of the Cardy fields as follows
\begin{align}\label{eqn:sncardy}
   S_n[\vec{\f}] &= \int d^dx\bigg(\varphi\mathcal{L}_{\s}\omega+\sum_{i=2}^{n}\chi_i\mathcal{L}_{\s}\chi_i-\frac{H}{2}\omega^2+V\left(\vf+\frac{\o}{2}\right)+\sum_{i=2}^{n}V(\vf-\frac{\o}{2}+\chi_i)\bigg)\,.
\end{align}
It turns out that now all the fields have well-defined scaling dimensions and the propagators are given by
\begin{align}\label{eqn:proplr}
    \la\vf(p)\vf(-p)\ra & =\frac{H}{p^{2\s}} ,\,\quad \la\vf(p)\omega(-p)\ra=\frac{1}{p^{\s}},\nn 
    \la\omega(p)\omega(-p)\ra&=0 ,\quad \la\chi_i(p)\chi_j(-p)\ra=\frac{K_{ij}}{p^{\s}}\,,
\end{align}
where 
\begin{align}\label{eqn:kdef}
    K_{ij}=\delta_{ij}\mathbb{1}-\frac{1}{n-1}\mathbb{\Pi}_{ij}\,,
\end{align}
and $\mathbb{\Pi}_{ij}$ is a $(n-1)\times(n-1)$ matrix with all entries equal to one. The terms $p^\s$ and $p^{2\s}$ in the propagators are now disentangled. We list the following propagators in position space 
\begin{align}\label{eqn:position_proplr}
  \la\vf(x)\vf(0)\ra & =\frac{H \ \G(\frac{d}{2}-\s)}{\pi^{\frac{d}{2}}2^{2\s}\G(\s)|x|^{d-2\s}}  ,\nn \la\vf(x)\omega(0)\ra &=\frac{\G(\frac{d-\s}{2})}{\pi^{\frac{d}{2}}2^{\s}\G(\frac{\s}{2})|x|^{d-\s}},\nn {\la\chi_i(x)\chi_j(0)\ra} & ={K_{ij}\frac{\G(\frac{d-\s}{2})}{\pi^{\frac{d}{2}}2^{\s}\G(\frac{\s}{2})|x|^{d-\s}}}\,.
\end{align}
We can redefine the fields $\vf \rightarrow {\vf}{\sqrt{H}},\ \o \rightarrow \frac{\o}{\sqrt{H}}$ such that the effective coupling in \eqref{eqn:sncardy} can be thought of as $\lambda_0 H$ instead of $\lambda_0$. Here, we treat $H$ as a parameter, but not as a coupling. Since $H$ has mass dimension $\s$, $\lambda_0 H$ will have mass dimension $3\s$. The scaling dimensions of the Cardy fields read
\begin{align}\label{eqn:dim}
    [\varphi]=\frac{d}{2}-\s\,,\quad[\chi_i]=\frac{d-\s}{2}\,,\quad [\omega]=\frac{d}{2}\,.
\end{align} 
Note that the dimension in \eqref{eqn:dim} is below the unitarity bound for $1<\s\leq 2$. This implies that \eqref{eqn:sncardy} is a long range non-unitary theory.

Now let us focus on the potential in \eqref{eqn:sncardy}. We will Taylor expand the potential following \cite{Kaviraj:2020pwv}. Since $\vf$ has the lowest scaling dimension among the Cardy fields, we expand the potential keeping $\vf$ in the argument. Keeping the terms up to second derivative in $V(\vf)$ we get
\begin{align}\label{eqn:potential_exp}
 & V\left(\vf+\frac{\o}{2}\right)+\sum_{i=2}^{n}V(\vf-\frac{\o}{2}+\chi_i) \nn
 &=nV(\vf) +\left(1 -\frac{n}{2}\right)\o V'(\vf)+\frac{V''(\vf)}{2}\left(\frac{n\o^2}{4}+\sum_{i=2}^n \chi^2_i\right)+O(V'''(\vf))\,,
\end{align}
where we have used \eqref{eqn:chi_constraint}. As we will be taking the limit $n \rightarrow 0$, we can discard some of the terms in \eqref{eqn:potential_exp}. The remaining terms have the scaling dimension $\D(V(\vf))+\s$. We define the leading Lagrangian as the non-local terms in \eqref{eqn:sncardy} together with the most relevant terms in \eqref{eqn:potential_exp}
\begin{align}\label{eqn:action0}
    L_{0} & =\varphi\mathcal{L}_{\s}\omega+\sum_{i=2}^{n}\chi_i\mathcal{L}_{\s}\chi_i-\frac{H}{2}\omega^2+\o V'(\vf) +\frac{V''(\vf)}{2}\sum_{i=2}^n \chi^2_i\,.
\end{align}
Using the potential \eqref{eqn:pot} we can write the above as
\begin{align}\label{eqn:ell0}    
   L_{0}  & = \varphi\mathcal{L}_{\s}\omega+\sum_{i=2}^{n}\chi_i\mathcal{L}_{\s}\chi_i-\frac{H}{2}\omega^2+\frac{\lambda_0}{4!}\bigg(4\vf^3\omega+6\sum_{i=2}^{n}\vf^2\chi_i^2\bigg)\,.
\end{align}
The quartic interaction terms have dimension $2d-3\s$ and become marginal at $d=d_{uc}=3\s$. So the disorder coupling shifts the upper critical dimension from $2\s$ to $3\s$.

Now we focus on the cubic and higher derivative terms in \eqref{eqn:potential_exp} which survive the $n \rightarrow 0$ limit, but subleading in scaling dimensions. These terms are accommodated in the subleading Lagrangian $L_1$. Such terms include
\begin{align}\label{eqn:ell1}
    L_1 \supset V'''(\vf) \times \bigg\{\sum_{i=2}^n \chi^3_i, \o \sum_{i=2}^n \chi^2_i ,\o^3\bigg\}\,.
\end{align}
These terms have scaling dimensions $\D(V(\vf))+\frac{3}{2}\s,\D(V(\vf))+2\s,\D(V(\vf))+3\s$ respectively. Hence these terms are irrelevant at $d=3\s$. The higher derivative terms are even more irrelevant and we can drop those terms.

Finally, we collect all the terms that vanish in the limit $n \rightarrow 0$ in a part of the Lagrangian we define as $L_2$. Such terms include
\begin{align}\label{eqn:ell2}
    L_2 \supset n\bigg\{\vf\ls\vf, \ \o\ls\o,\ V(\vf),\cdots\bigg\}\,.
\end{align}
We can now write the action in \eqref{eqn:action} in terms of \eqref{eqn:ell0},\eqref{eqn:ell1} and \eqref{eqn:ell2} as
\begin{align}\label{eqn:ell_all}
    S_n[\vec{\f}]&= \int d^dx\bigg[ L_0+L_1+L_2\bigg]\,.
\end{align}
Assuming that $L_1$ is irrelevant and $L_2$ can be dropped, we will study the IR physics using $L_0$ in what follows. We will discuss some evidence supporting this assumption later in Sec. \ref{sec:validity}.

\subsection{Renormalisation}\label{sec:rg_delta}
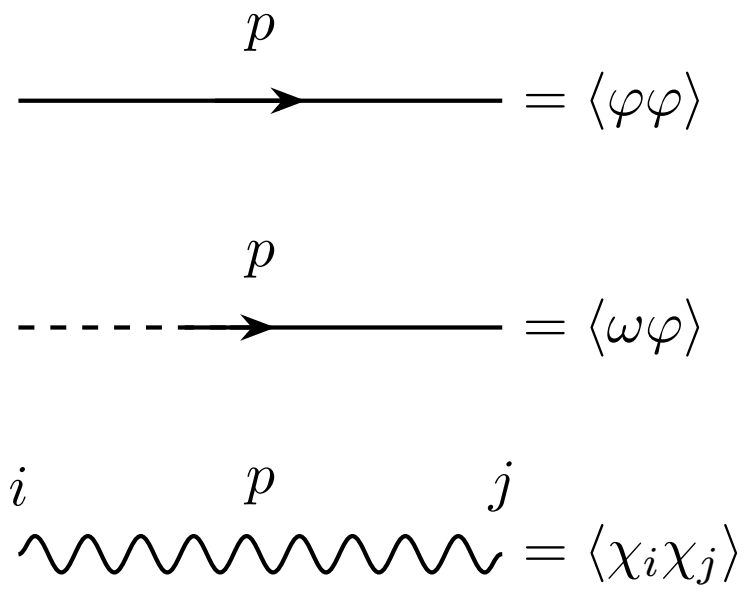
\begin{figure}[!htbp]
\centering
\begin{tikzpicture}[>=Stealth]
\draw[thick] (0,0) -- (3.2,0);
\draw[->,thick] (1.3,0) -- (1.9,0);
\node at (1.6,0.45) {$p$};
\node[right] at (3.2,0) {$=\langle \vf \vf \rangle$};

\draw[thick,dashed] (0,-1.5) -- (1.4,-1.5);
\draw[thick] (1.4,-1.5) -- (3.2,-1.5);
\draw[->,thick] (1.1,-1.5) -- (1.7,-1.5);
\node at (1.6,-1.05) {$p$};
\node[right] at (3.2,-1.5) {$=\langle \omega \vf \rangle$};

\draw[
    thick,
    decorate,
    decoration={snake, amplitude=0.12cm, segment length=0.35cm}
] (0,-3) -- (3.2,-3);
\node at (1.6,-2.55) {$p$};
\node at (0,-2.55) {$i$};
\node at (3.2,-2.55) {$j$};
\node[right] at (3.2,-3) {$ =\langle \chi_i \chi_j\rangle$};
\end{tikzpicture}
\caption{Feynman diagrams  for the propagators of the Cardy fields $\vf,\o,\chi_i$}
\label{fig:prop}
\end{figure}

In this section we will focus on the $L_0$ term in \eqref{eqn:ell_all} to study the renormalisation group flows. We consider the theory near the upper critical dimension
\begin{align}
    d=3\s-\epsilon\,, \quad\Rightarrow
    \s=\frac{d+\epsilon}{3}\,,\quad 0<\epsilon\ll 1\,.
\end{align}
The UV dimension of the Cardy fields are given by
\begin{align}\label{eqn:uvdim}
    [\varphi]=\frac{d-2\epsilon}{6}\,,\quad[\chi_i]=\frac{2d-\epsilon}{6}\,,\quad [\omega]=\frac{d}{2}\,.
\end{align}
The IR fixed point can be studied perturbatively in the parameter $\epsilon$ using the framework of quantum field theory and Feynman diagrams.  We denote the propagators using the  Feynman diagrams in Fig. \ref{fig:prop}.

Now we renormalise the theory and compute the renormalisation constants. We define  the  renormalised fields  by
\begin{align}
    \vf_B &= Z_\vf \vf\,, \quad \o_B= Z_\o \o\,,\quad \chi_{i B}= Z_{\chi_i} \chi_i\,,
\end{align}
where the subscript $B$ stands for the bare quantities. The Gaussian terms in \eqref{eqn:ell0} associated with $\chi_i$ are not renormalised, as they are non local. This implies that the theory will not have any wavefunction renormalisation $Z_{\chi_i}$ and the anomalous dimensions of  $\chi_i$ vanish to all orders in perturbation theory
\begin{align}\label{eqn:anmdimchi}
Z_{\chi_i}=1\,,\quad 
  \g_{\chi_i}=0\,.
\end{align}
The non locality also implies 
\begin{align}\label{eqn:zphio}
    Z_{\varphi}Z_{\omega}=1\,.
\end{align}
We calculate $Z_{\varphi}$ up to two loops in the coupling. The computational details can be found in Appendix \ref{appendix:zphi} and the Feynman diagrams  in Fig.\ref{fig:wavenorm}. This results in
\begin{align}\label{eq:zphi_srn}
   Z_{\varphi}=Z^{-1}_{\omega} =1+\frac{N_\s}{48\epsilon} H^2\lambda^2 A_{(0)}^2+O(\lambda^3)\,,
\end{align}
where
\begin{align}\label{eqn:const}
    N_\s & =\pi^{\frac{3}{2}}8^{1-\s}\frac{\G(\frac{3\s}{2})}{\G^3(\frac{1+\s}{2})}\,,
    \end{align}
and $A_{(0)}$ is defined in \eqref{notation}. The anomalous dimensions of $\o$ and $\vf$  are given by
\begin{align}\label{eqn:phi_o_anmdim_srn}
    \g_\vf=-\g_\o=\bigg[\frac{\partial\log Z_{\vf}}{\partial\log \mu}\bigg]_{\lambda=\lambda_*}=-\frac{N_\s}{216}\epsilon^2+O(\epsilon^3)\,.
\end{align}
The anomalous dimension of $\vf$ can be read off from the exponents computed in \cite{Bray1985}, which is in agreement with \eqref{eqn:phi_o_anmdim_srn} and serves as a cross-check. In appendix~\ref{appendix:bray} we give the details of this computation. 
The scaling dimensions of $\o$ and $\vf$ satisfy the following relations to all orders in perturbation theory
\begin{align}
     \D_{\o}+\D_\vf &=d-\s\,,\label{eqn:shadow_non_pert}
\end{align}
which implies a shadow relation between $\o$ and $\vf$ in $d-\s$ dimensions.

We now calculate the coupling constant renormalisation. The bare coupling $\lambda$ is related to the renormalised coupling $\lambda$ as
\begin{align}\label{eqn:renorm}
    \lambda_0&= Z_\lambda \lambda \ \mu^{\epsilon}\,,
\end{align}
where $\mu$ is a renormalization scale and $Z_\lambda$ is the renormalisation constant that admits the following expansion in $\epsilon$ in the minimal subtraction scheme
\begin{align}
    Z_\lambda=1+\sum_{i=1}^{\infty}\frac{f_i(\lambda)}{\epsilon^i}\,.
\end{align}
The coefficients $f_i(\lambda)$ can be expanded in powers of $\lambda$.  
We consider  $\la\vf(p_1)\vf(p_2)\vf(p_3)\vf(p_4)\ra$ upto two loops. The Feynman diagrams needed to compute this correlator are shown in Fig. \ref{fig:Zlambda-delta} of Appendix \ref{appendix:zphi}.  
The finiteness of the correlator as $\epsilon \rightarrow 0$ results in the following value of $Z_\lambda$ 
\begin{align}\label{eqn:zlambda}
 Z_\lambda&=   1+\frac{3 H\lambda A_{(0)}}{ \epsilon}+\frac{9 H^2 A_{(0)}^2\lambda^2}{\epsilon^2}-\frac{H^2 A_{(0)}^2 \lambda^2}{\epsilon} \left( \frac{19 N_{\s}}{24}+3 P_\s\right)+O(\lambda^3)\,,
\end{align}
where
\begin{align}
    P_\s &=c_1-c_0=\psi\left(\frac{3\s}{2}\right)-\psi\left(\frac{\s}{2}\right)-\psi\left(\s\right)-\gamma_E \,.
\end{align}
The constants $c_0$ and $c_1$ are defined in \eqref{eqn:coc1}. We can now compute the $\beta$ function for the coupling $\lambda$ as
\begin{align}
    \beta(\lambda)&\equiv \mu\frac{\partial\lambda}{\partial \mu}= -\epsilon \,\lambda+3HA_{(0)}\lambda^2-\bigg(\frac{19\,N_\s}{12}+6P_\s\bigg)H^2A_{(0)}^2\lambda^2+O(\lambda^3)\,.
\end{align}
This beta function has an IR fixed point at
\begin{align}\label{eqn:disorder_fp}
    \lambda_*=\frac{\epsilon}{3 H A_{(0)}}+\frac{\epsilon^2}{27H A_{(0)}}\left(\frac{19 N_\s}{12}+6P_\s\right)+O(\epsilon^3)\,.
    \end{align}
This fixed point corresponds to the LRI disordered critical point of \eqref{eqn:ell0}.

\subsection{Anomalous  dimensions}\label{sec:corrtn}
In this section we compute the anomalous dimensions of the composite operators built out of the Cardy fields at the fixed point \eqref{eqn:disorder_fp}. For a composite operator $\mathcal{O}$ we define the renormalised operator $[\mathcal{O}]\equiv[\mathcal{O}]_{\lambda,\mu}$ which remains finite in the limit $\epsilon \rightarrow 0$. The bare operator $\mathcal{O}$ is related to the renormalised operator as
\begin{align}
    \mathcal{O}=Z_\mathcal{O} [\mathcal{O}]\,.
\end{align}
The anomalous dimension of $[\mathcal{O}]$ can be obtained from $Z_\mathcal{O}$ as
\begin{align}
    \gamma_\mathcal{O}=\frac{1}{Z_\mathcal{O}}\frac{\partial Z_\mathcal{O}}{\partial \log \mu} \Bigg|_{\lambda*}\,.
\end{align}
We use the Feynman diagrams  to compute the anomalous dimensions in what follows. The details can be found in Appendix \ref{sec:anm_dim}.

\paragraph{\underline{\textbf{Anomalous dimension of }$\vf^n$:}}~\\
Let us compute the anomalous dimension of the operator $\vf^n, \ n \in \mathbb{Z}$ using the Feynman diagrams in Fig.\ref {fig:Zn-delta}.
This gives the following renormalisation constant $Z_{\vf^n}$
\begin{align}\label{eqn:zphin}
     Z_{\vf^n}&=1-\frac{n(n-1)}{2}\frac{HA_{(0)}\lambda}{\epsilon}+n(n-1)^2\bigg(\frac{N_\s}{16}+\frac{P_\s}{4}\bigg)\frac{H^2A_{(0)}^2\lambda^2}{\epsilon}\nn 
     &+\frac{n(n-1)(n-3)(n+2)}{8}\frac{H^2A_{(0)}^2\lambda^2}{\epsilon^2}+\O(\lambda^3)\,.
\end{align}
Hence we obtain the following anomalous dimension at the fixed point \eqref{eqn:disorder_fp}
\begin{align}\label{eqn:gamma_n_delta}
 \D_{\vf^n} &= n\bigg(\frac{d}{2}-\s\bigg)+ \g^{\text{RFLRI}}_n\,,\nn
  \g^{\text{RFLRI}}_n&  =\frac{n(n-1)}{6}\epsilon-\bigg[\frac{n N_\s (9n^2-37n+31)}{648}+\frac{n(n-1)(n-3)P_\s}{18}\bigg]\epsilon^2+O(\epsilon^3)    
\end{align}
These anomalous dimensions at $O(\epsilon)$ are  same as the long range Ising operator $\f^n$ without disorder \eqref{eqn:gphin} which was computed before in \cite{Paulos:2015jfa}. However, they are different at $O(\epsilon^2)$. This is consistent with the observation that the dimensional reduction from $d\rightarrow d-\s$  fails at $O(\epsilon^2)$ as observed previously in \cite{A_P_Young_1977,bray1986long}. We hope to report more on this in \cite{Dey_Dhar_Kaviraj}. 

\paragraph{\underline{\textbf{Anomalous dimension of }$\vf\o$:}}~\\
Now we compute the anomalous dimension of the operator $\vf\o$. Let us consider the following OPE
\begin{align}\label{eqn:phiomega}
    \vf\o(0)\times 4\vf^3\o(x) \supset 24 \la\vf\vf\ra_0 \la\vf\o\ra_0\, \vf\o(0) \,,
\end{align}
where the subscript $0$ in the rhs denotes the free theory propagator given in \eqref{eqn:position_proplr}. The divergent piece coming from the rhs of \eqref{eqn:phiomega} gives the following renormalisation constant 
\begin{align}
    Z_{\vf \o}&=1-\frac{2^{1-d}\lambda H }{\pi^{d/2}\G(\frac{d}{2})\epsilon}+O(\lambda^2)\,.
\end{align}
Hence the anomalous dimension of $\vf\o$ is given by
\begin{align}
    \g_{\vf\o}=\frac{\partial \log Z_{\vf \o}}{\partial \log \mu}=\frac{\epsilon}{3}+O(\epsilon^2)\,.
\end{align}

\subsection{Stability of RG flow}\label{sec:validity}
\begin{figure*}[htbp]
   \centering      
   \includegraphics[width=0.55\textwidth]{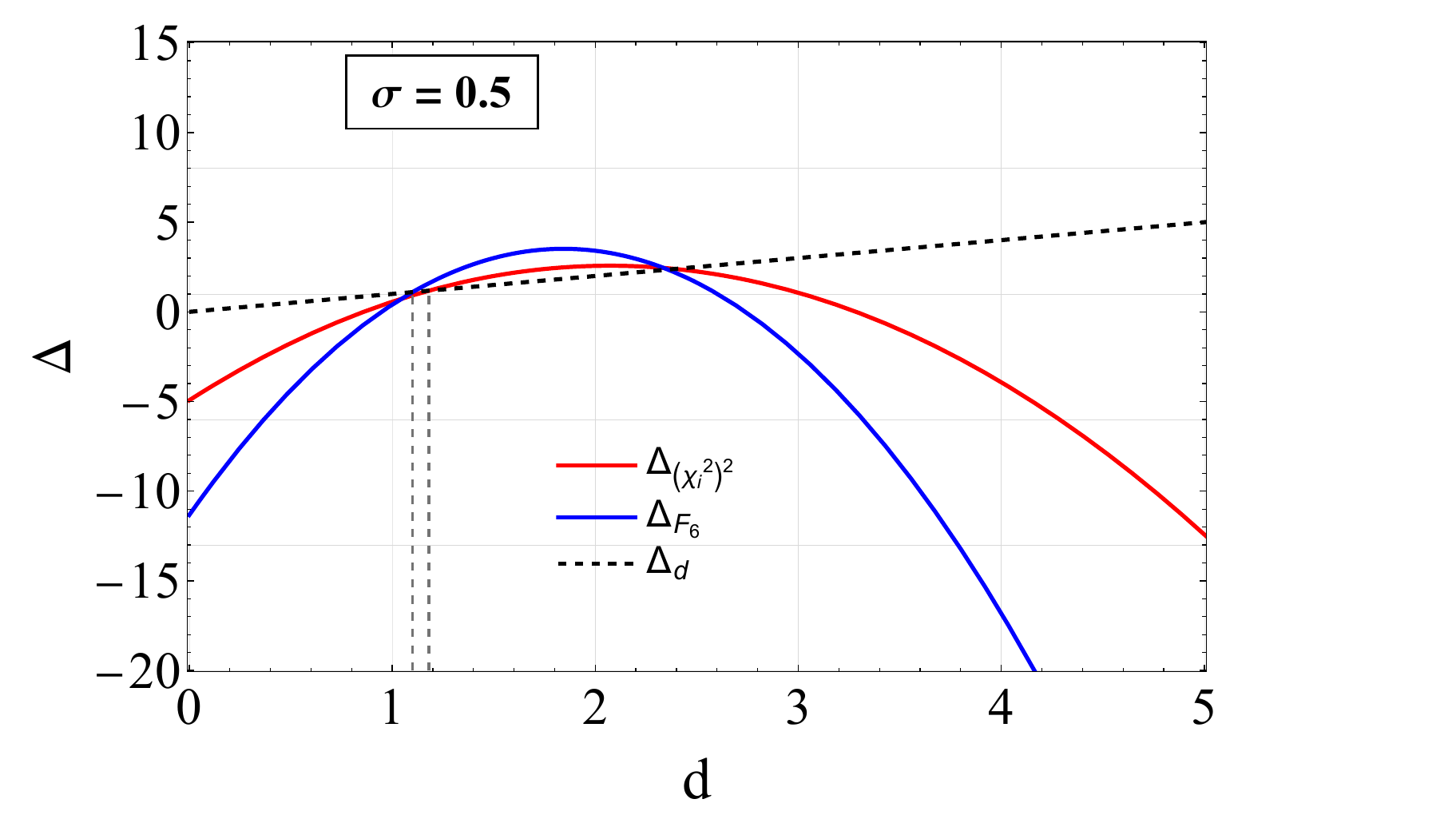}\includegraphics[width=0.55\textwidth]{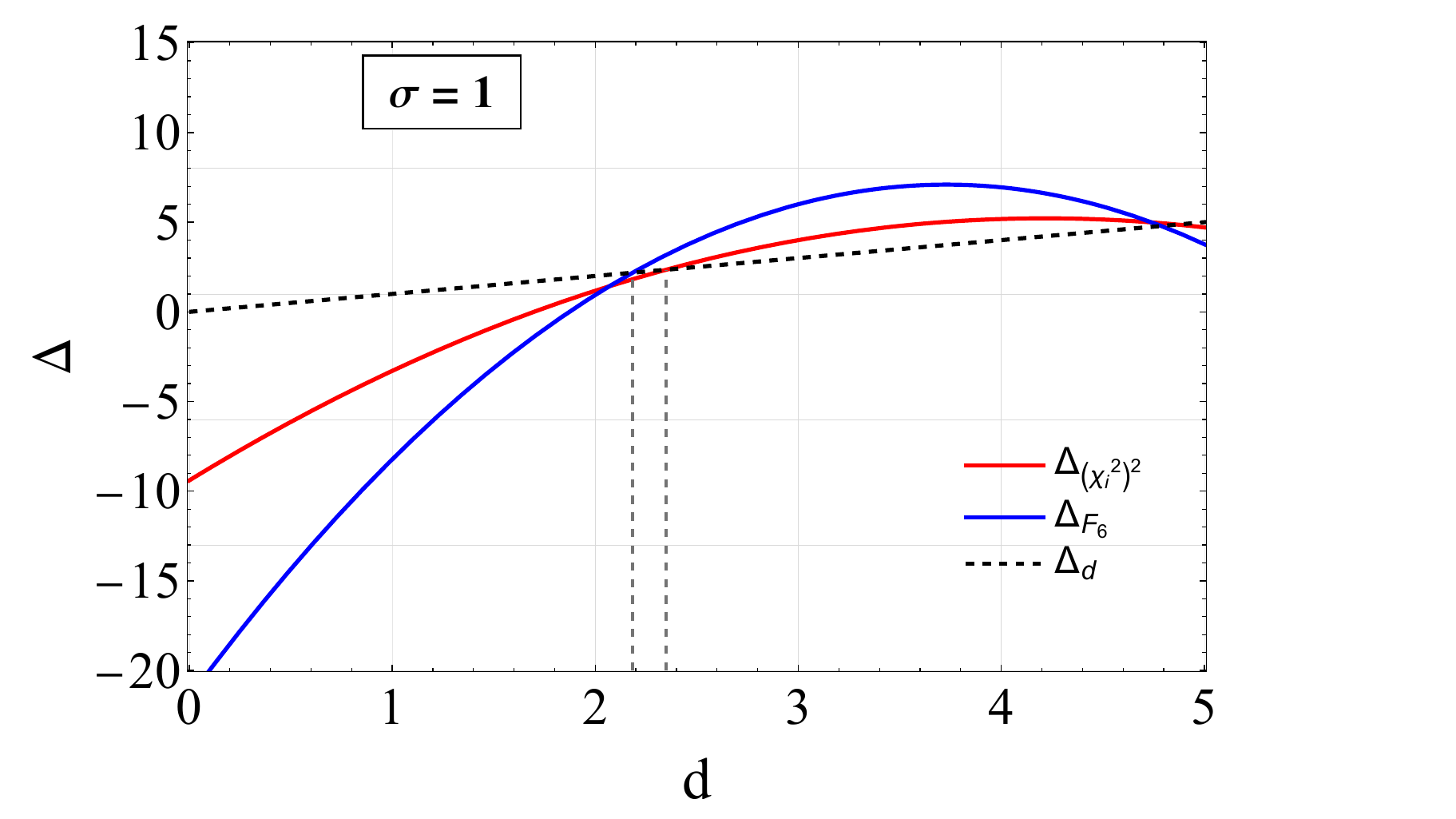}  
   \includegraphics[width=0.55\textwidth]{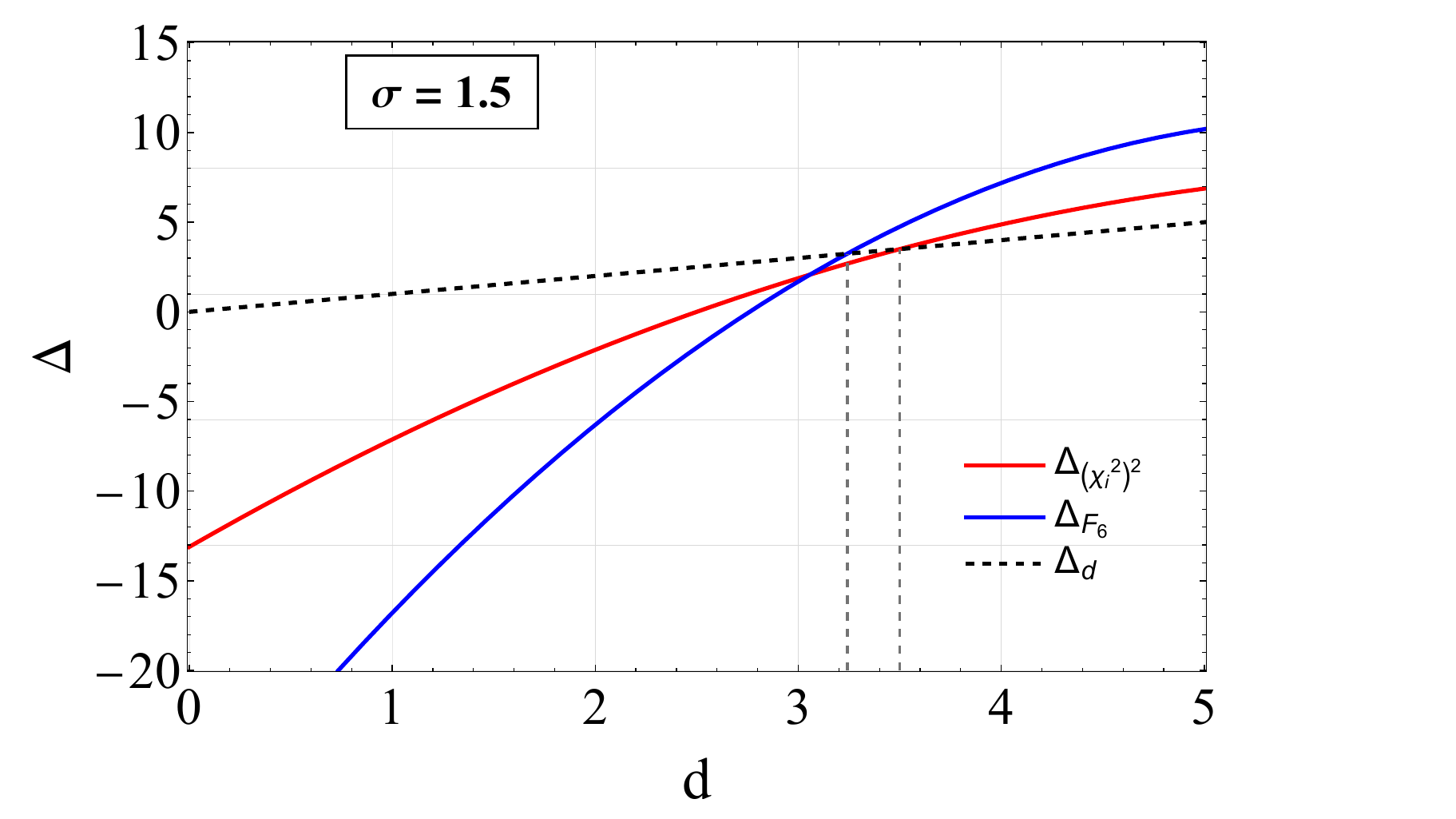}\includegraphics[width=0.55\textwidth]{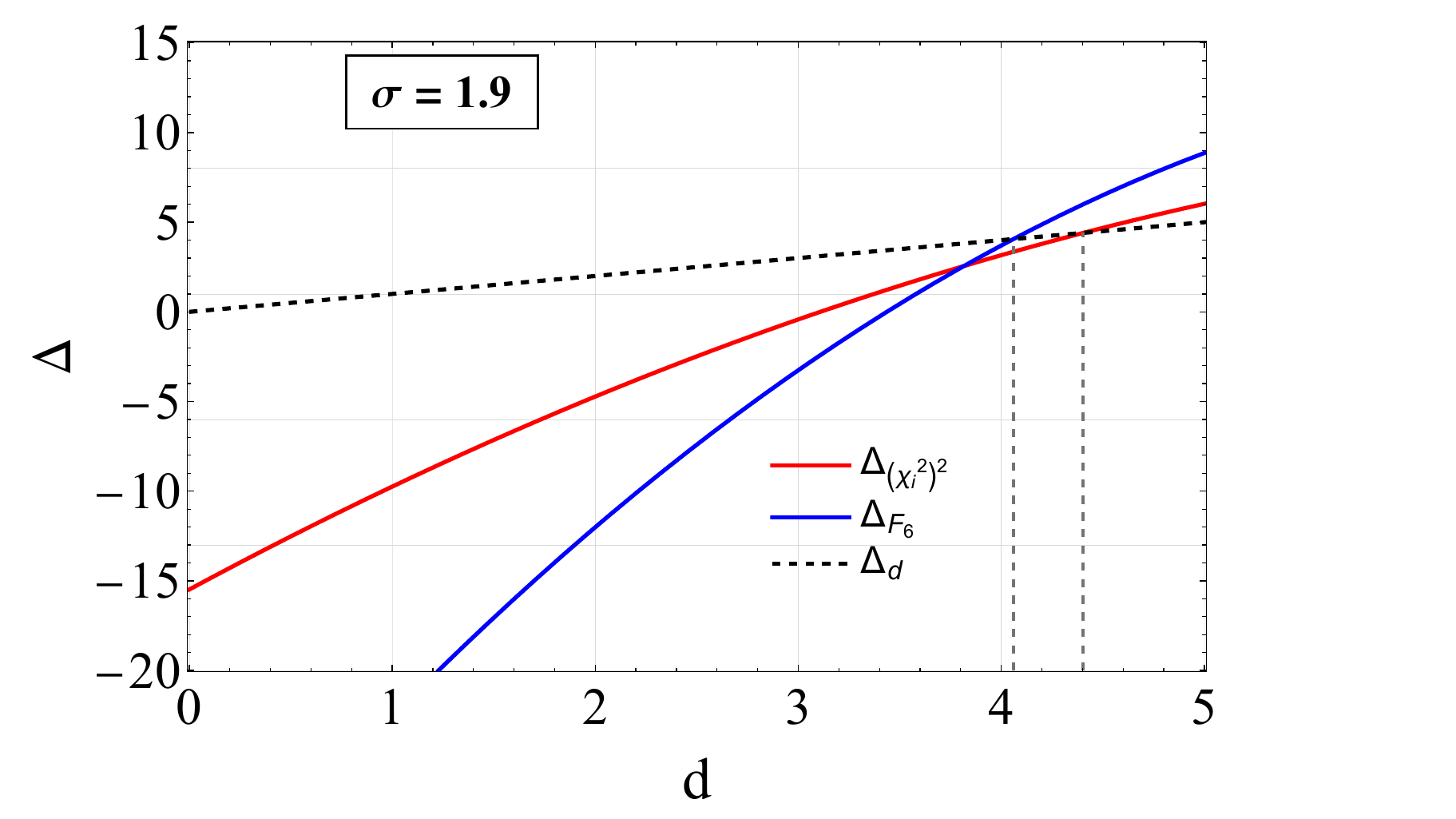}  
   \caption{Scaling dimensions of operators listed in Table \ref{table:leader_delta_noise} as a function of $d$ for $\s=0.5,1.0,1.5$ and $ 1.9$. The operators $(\chi_i^2)^2$ and $ \mathcal{F}_6 $ become relevant as we lower the value of $d$. The vertical grey dotted lines denote the values where the operators intersect the $\D=d$ black dotted line.}
   \label{fig:leader_delta_noise}
   \end{figure*}

\begin{figure*}[htbp]   
   \includegraphics[width=0.5\textwidth]{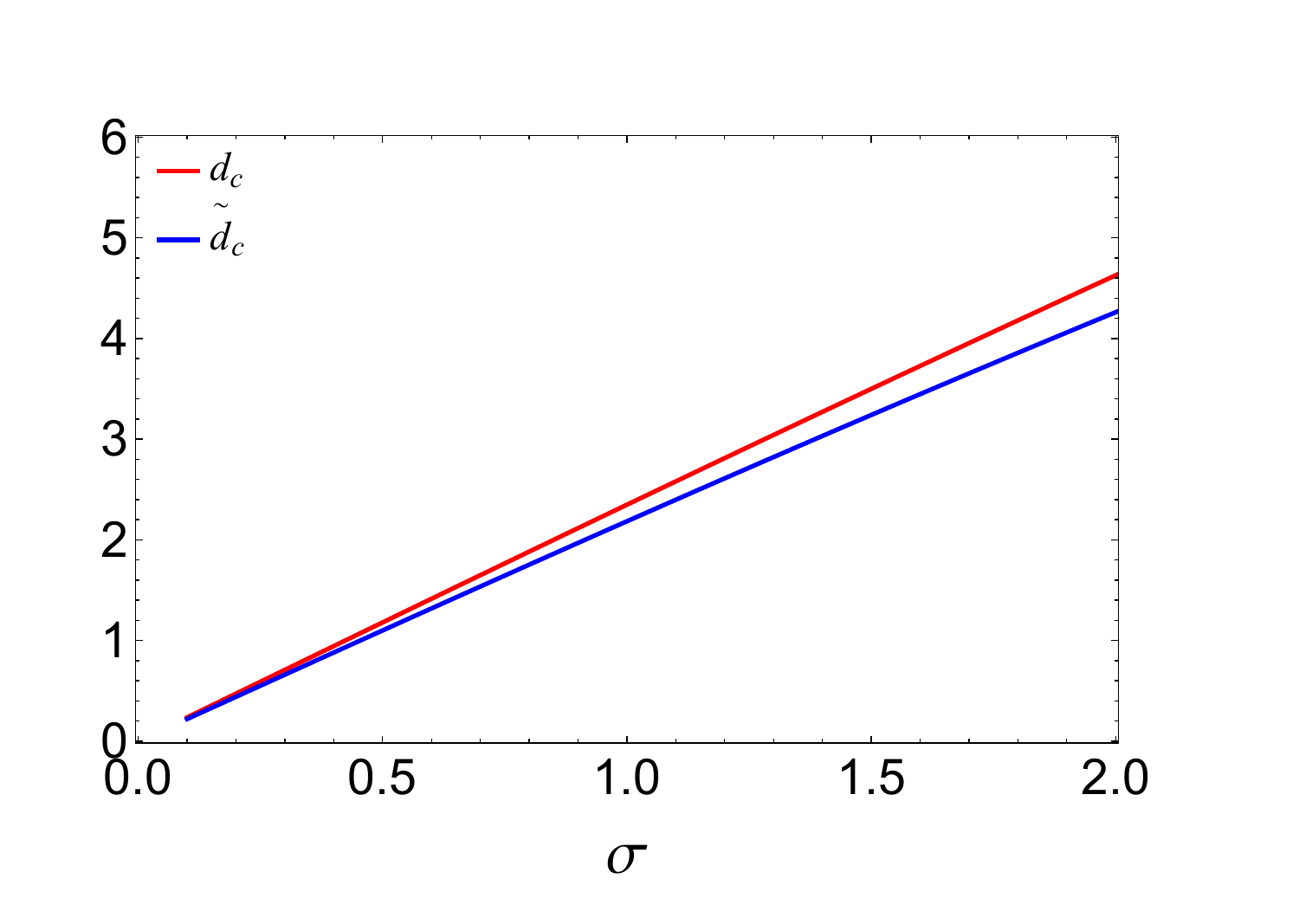}
   \includegraphics[width=0.5\textwidth]{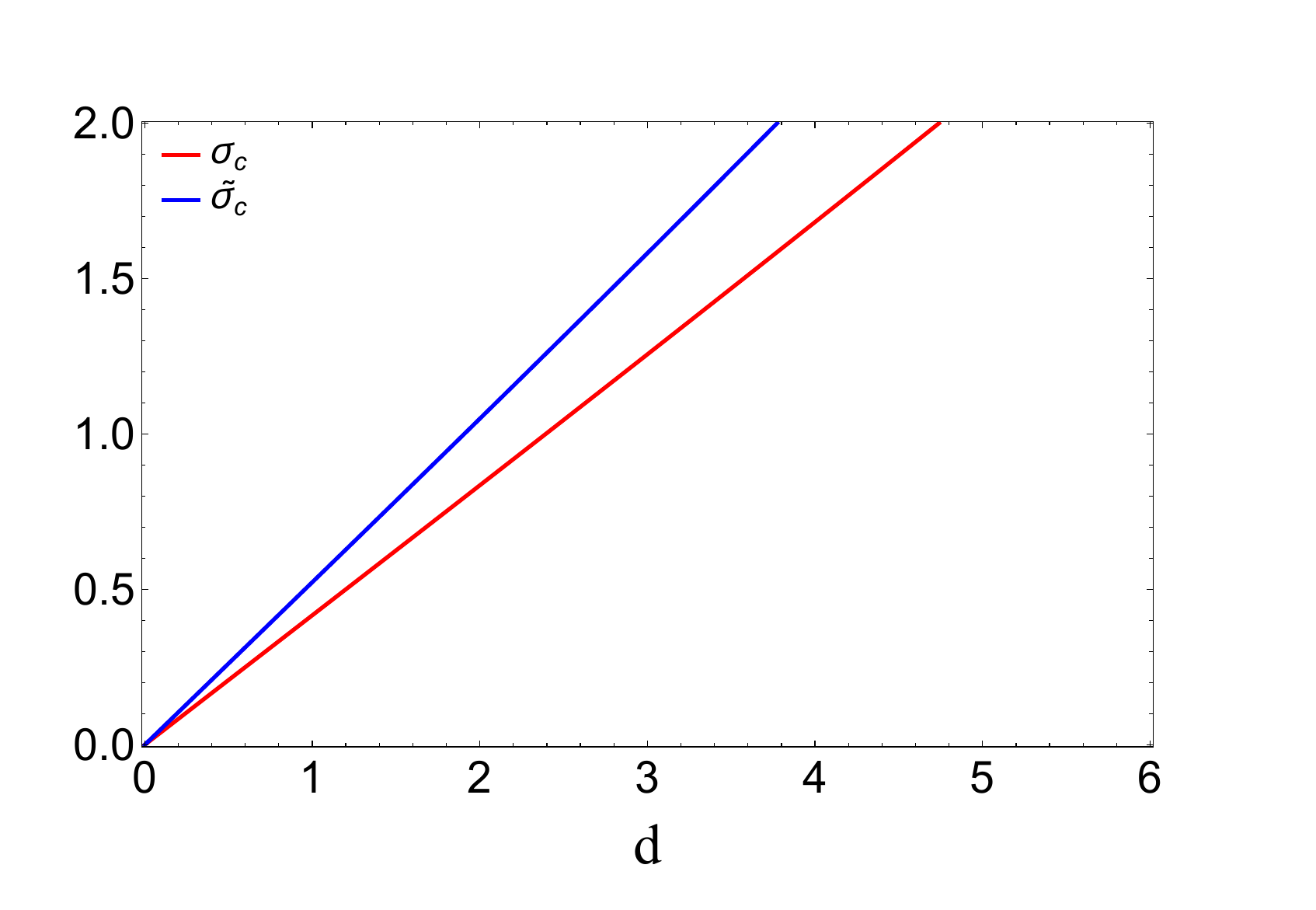}
   \caption{{\it{Left}}: $d_c$ and $\tilde{d}_c$ as a function of $\s$ given in \eqref{eqn:d_sigma}. For $\s=2$ the fixed point becomes unstable below  $d_c=4.63\,$. {\it Right }: $\s_c$ and $\tilde{\s}_c$ as a function of $d$ given in \eqref{eqn:s_sigma}. For $d=3$,  $\s_c=1.28\,$.}
\label{fig:d_sigma}
   \end{figure*}

\begin{figure}[!htbp]
  \centering
  \includegraphics[width=0.53\textwidth]{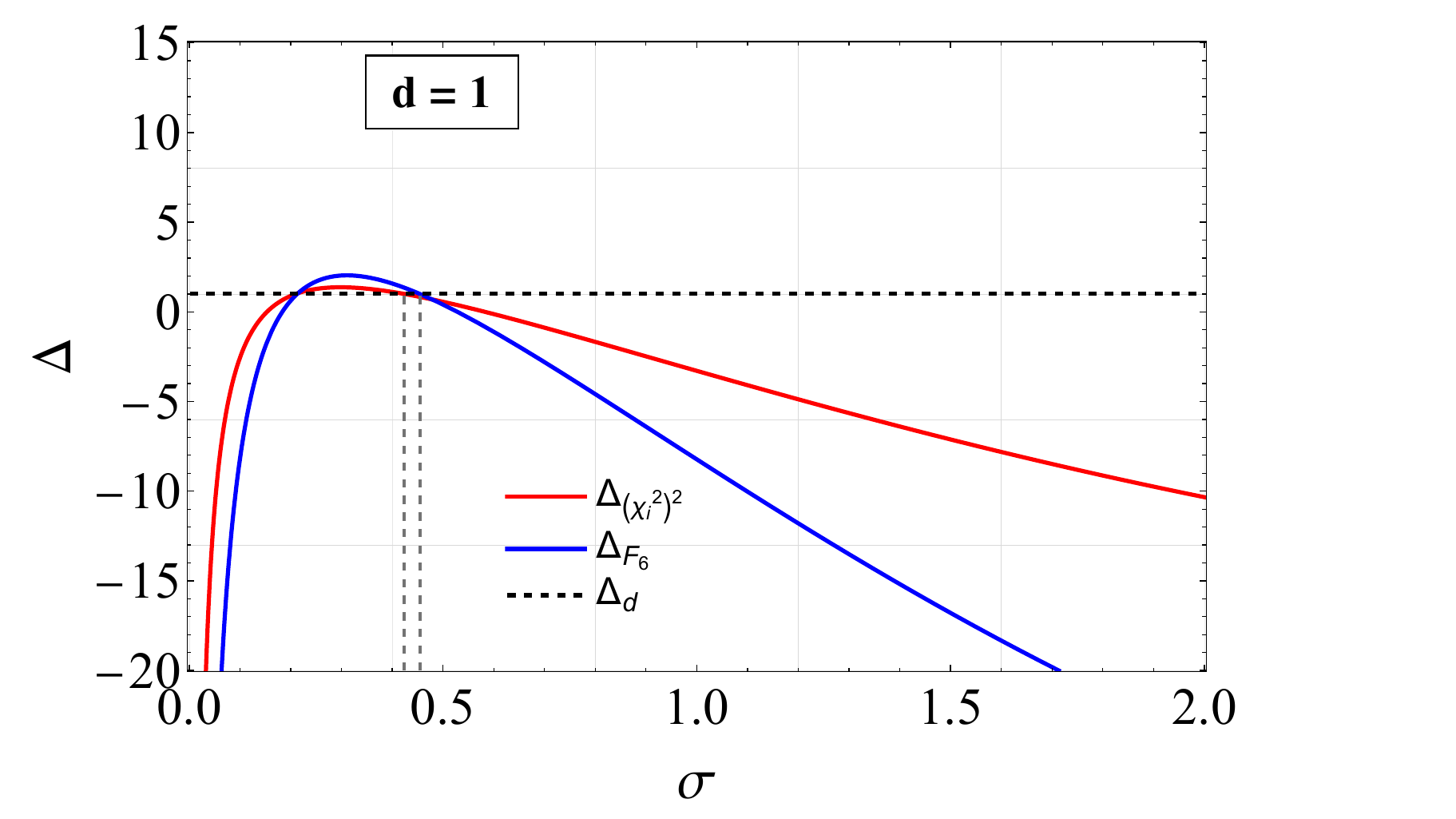}\includegraphics[width=0.53\textwidth]{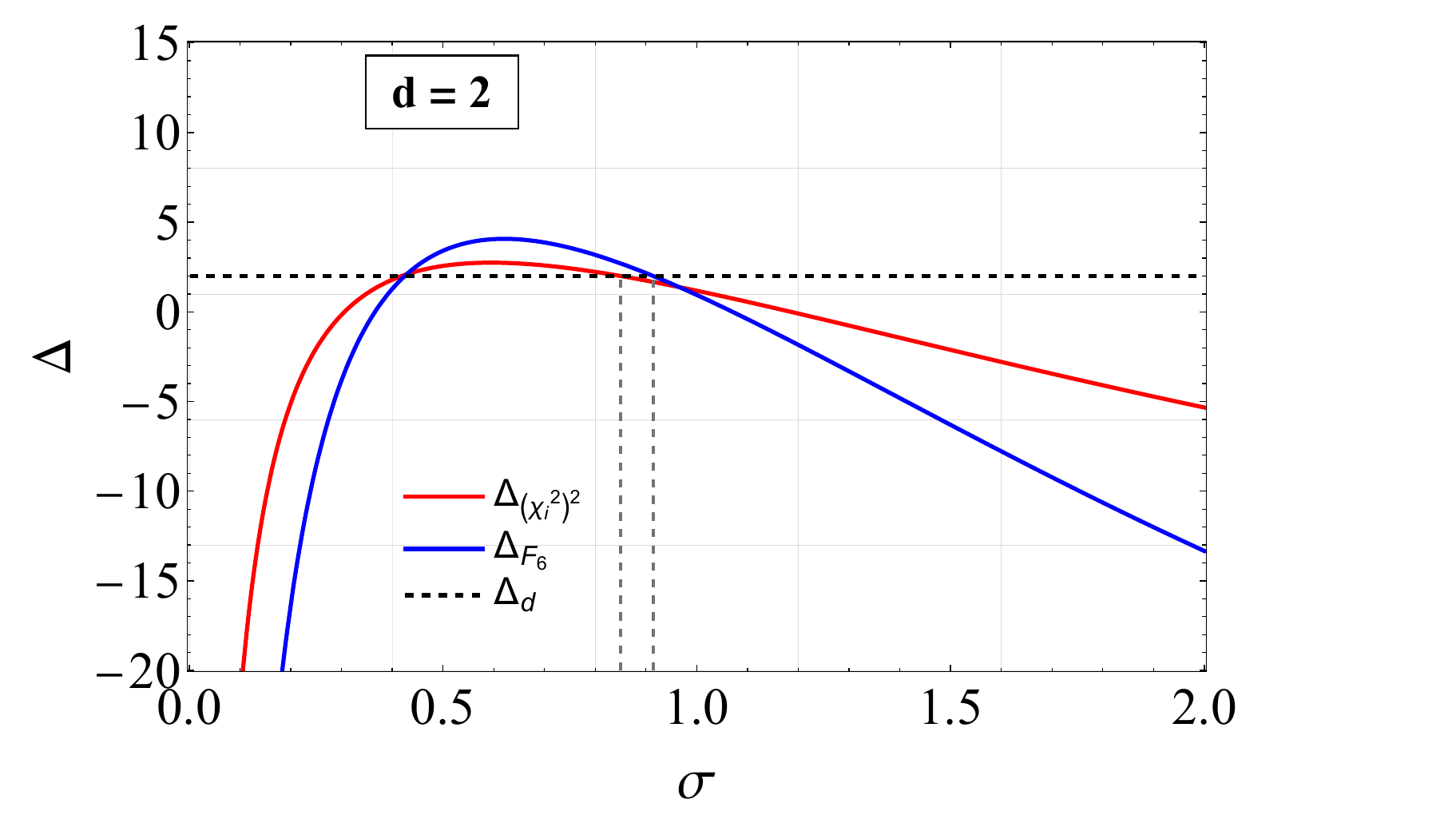}\\
  \includegraphics[width=0.53\textwidth]{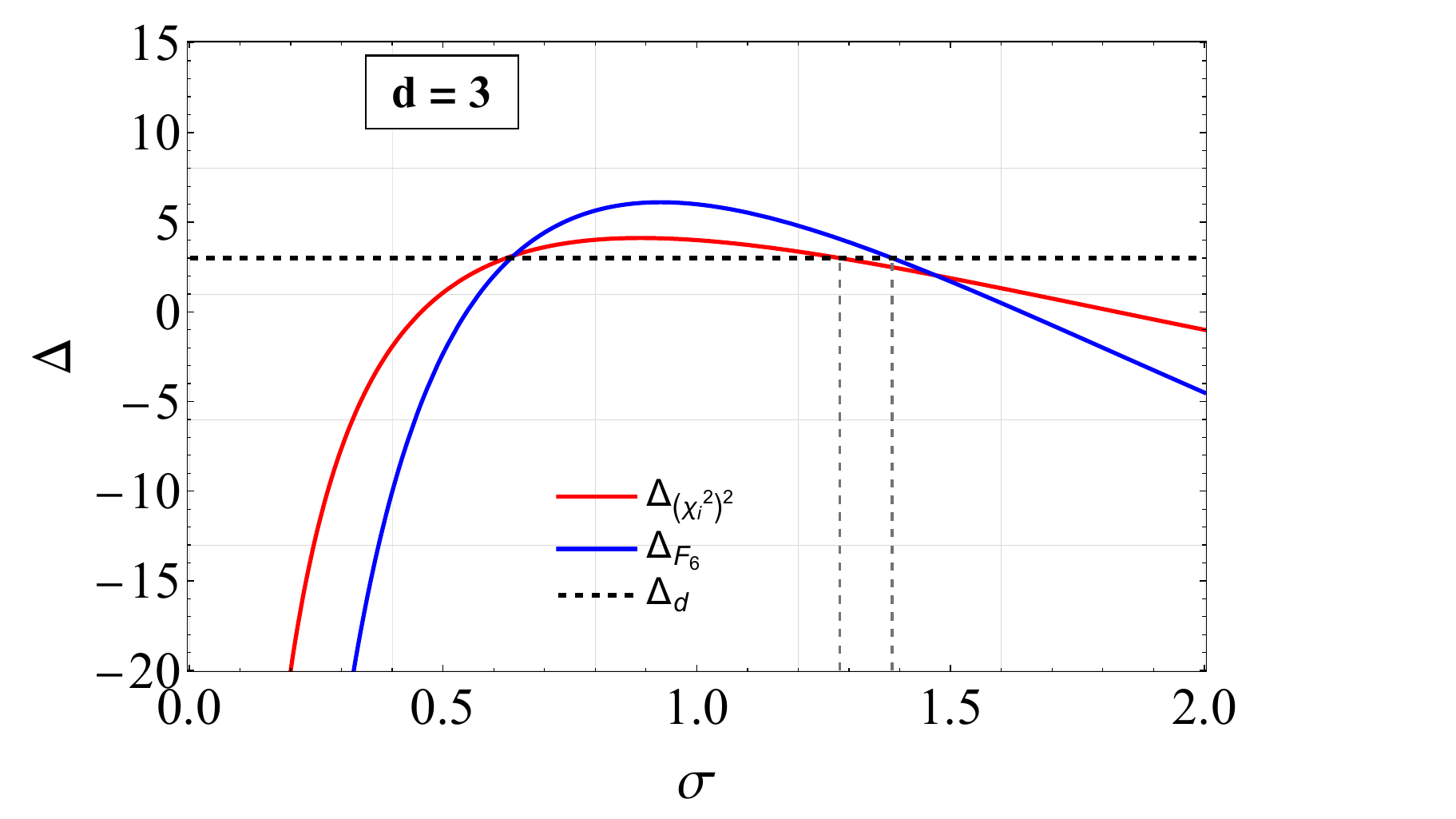}\includegraphics[width=0.53\textwidth]{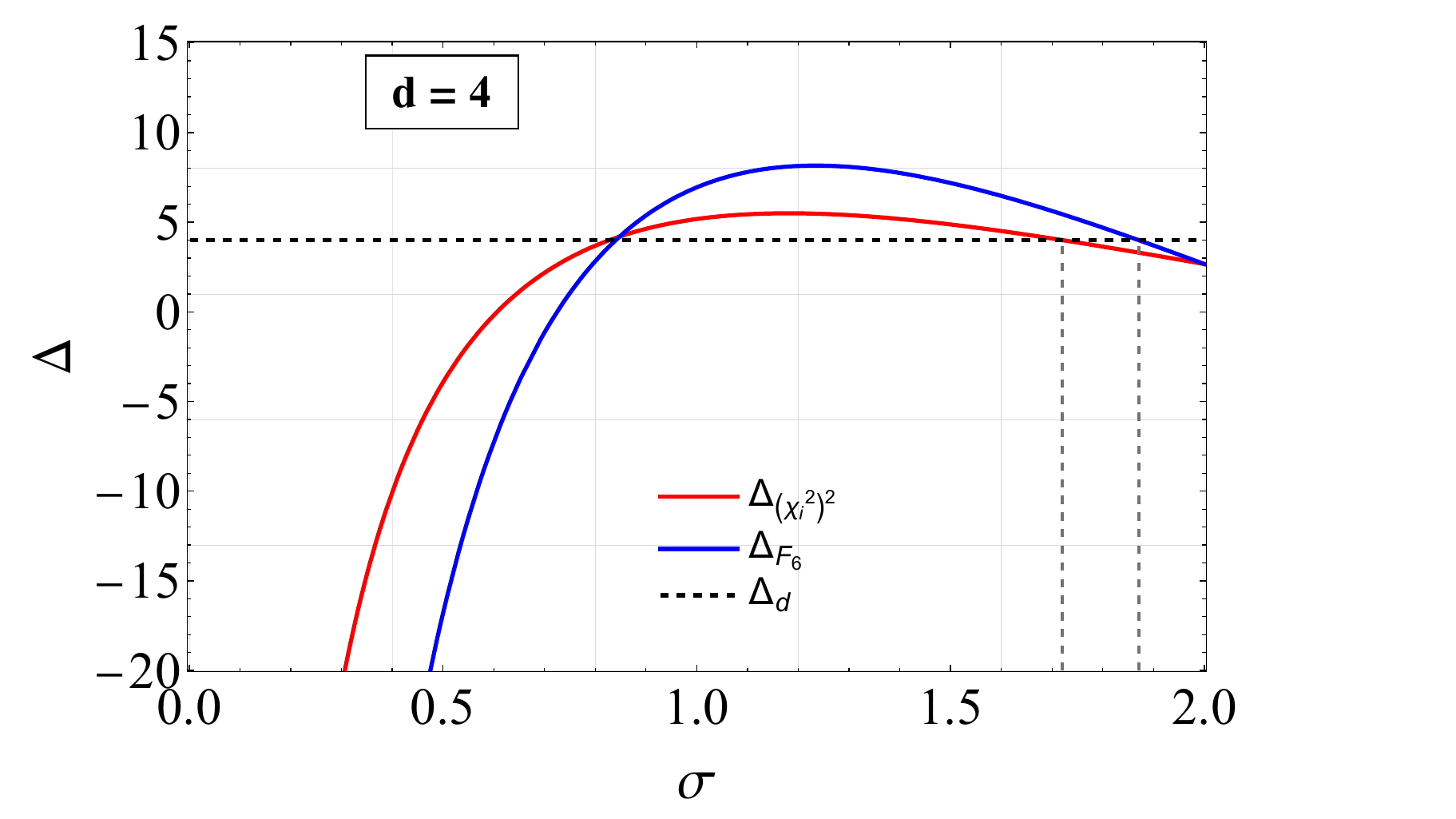}
  \caption{Scaling dimensions of operators listed in Table \ref{table:leader_delta_noise}  as a function of $\s$ for $d=1,2,3,4$. The operators $(\chi_i^2)^2$ and $\mathcal{F}_6$  become relevant as we increase the value of $\s$. The vertical grey dotted lines denote the value of $\s$ where these operators intersect the $\D=d$ line.}
  \label{fig:leader_delta_noise_plot2}
\end{figure}

In Sec.\ref{sec:rg_delta} we have studied the RG flow of the Lagrangian $L_0$ and showed that this flows to a non-trivial fixed point in the IR \eqref{eqn:disorder_fp}. Now we will discuss the RG flow in the theory described by $L_0+L_1$ in the $n \rightarrow 0$ limit. We follow the approach of \cite{Kaviraj:2020pwv}, carrying out the same steps and checking whether, and under what conditions, those arguments apply to our model. Let us remind the readers that we have defined $L_1$ to be the bare Lagrangian containing terms that are irrelevant at $d_{uc}=3\s$. We need to check whether these terms are still irrelevant below $d_{uc}$ at $d=d_{uc}-\epsilon$. If (some of) these terms become relevant as we lower the dimension, then the RG flow generated by $L_0$ may become unstable and the theory will flow to a different fixed point. In order to check the stability of the fixed point, we have to consider all the terms in $L_1$ and check if they get a large positive anomalous dimension at $d=d_{uc}-\epsilon$. As of now we included only the terms coming from the replica action with quartic potential. Let us now consider a generic $L_1$ which consists of all possible $\mathbb{Z}_2$ symmetric  $S_n$ invariant singlet operators. Althogh these terms were absent in \eqref{eqn:ell1} it is possible that these terms are generated under the RG flow. The $S_n$ singlet operators can be generated from the following building blocks \cite{Br_zin_1998} 
\begin{align}\label{eqn:singlets}
\sigma_k &= \sum_{i=1}^n \phi_i^k\,, \quad
\sigma_{k(\mu)} = \sum_{i=1}^n \phi_i^{k-1}\,\partial_\mu \phi_i\,, \quad
\sigma_{k(\mu\nu)} = \sum_{i=1}^n \phi_i^{k-1}\,\partial_\mu \partial_\nu \phi_i\,, 
\qquad \text{etc.}
\end{align}
It is possible to construct more singlets by taking the product of the basic blocks. We can write the quartic potential in \eqref{eqn:action} in this basis as $\s_4$ that can be written in terms of the Cardy fields as 
\begin{align}\label{eqn:sigma4}
    \s_4&=
\bigg[
4\omega\varphi^3
+ 6 \sum_{i=2}^n \chi_i^2 \varphi^2
\bigg]_{\Delta=2d-3\s}\nn &+\bigg[4\varphi \sum_{i=2}^n \chi_i^3\bigg]_{\Delta=2d-\frac{5\s}{2}}
+
\bigg[
\sum_{i=2}^n \chi_i^4
- 6\varphi\omega \sum_{i=2}^n \chi_i^2
\bigg]_{\Delta=2d-2\s} \nn
&-
\bigg[
2\omega \sum_{i=2}^n \chi_i^3
\bigg]_{\Delta=2d-\frac{3\s}{2}}
+
\bigg[
\frac{3}{2}\omega^2 \sum_{i=2}^n \chi_i^2
+ \varphi\omega^3
\bigg]_{\Delta=2d-\s}\,.
\end{align}
Here we have grouped the operators according to the ascending order of their bare dimensions. We refer to the lowest scaling dimension part of $\s_4$ as the {\it{leader}} and the higher scaling dimension parts as its {\it{followers}}. In $d=3\s-\epsilon$ the first line in \eqref{eqn:sigma4} contains the relevant operators, assigned to the $L_0$ whereas the next lines contain the irrelevant operators accommodated in $L_1$. As mentioned in \cite{Kaviraj:2020pwv} it is important to distinguish the operators as leaders and followers. The scaling dimensions of the leaders are sufficient to determine whether a $S_n$ singlet perturbation is relevant or not. The followers become more and more suppressed as we go to the deep IR and we are only left with the leaders. We compute the anomalous dimensions of the few low lying leader operators  upto bare dimension $\D=6\s$.  We also include the Feldman operators \cite{feldman} which played a major role in the breakdown of dimensional reduction \cite{Kaviraj:2020pwv}
\begin{align}\label{eqn:feldman}
   \mathcal{F}_k=\sum_{i,j=1}^{n}(\f_i-\f_j)^k=\sum_{l=1}^{k-l}(-1)^l \binom{k}{l} \s_l\s_{k-l}\,.
\end{align}
The scaling dimensions of these operators are given in Table \ref{table:leader_delta_noise}. The computational details can be found in Appendix \ref{sec:anm_dim}. 
\begin{table}[ht]
\centering
\renewcommand{\arraystretch}{1.4}
\begin{tabular}{|c|c|c|}
\hline
\textbf{Operators }
&
\textbf{$S_n$-singlet perturbation }
&
\textbf{IR dimensions $\D$}
\\
\hline

$(\chi_i^2)^2$
&
$\sigma_3\sigma_1+\dfrac34\sigma_2^2$
&
$4\s-2\epsilon-\frac{2^{2-3\s} \,\pi^{3/2}\Gamma(3\s/2)}{3\,\Gamma^3\big(\frac{1+\s}{2}\big)}\epsilon^2+\mathcal{O}(\epsilon^3)$
\\

$\varphi^2(\chi_i^2)^2$
&
$\sigma_2\sigma_4-\dfrac85\sigma_1\sigma_5$
&
$5\s+\mathcal{O}(\epsilon^2)$
\\

$\varphi\omega(\chi_i^2)^2$
&
$\sigma_1\sigma_2\sigma_3-\dfrac32\sigma_1^2\sigma_4$
&
$
6\s-\frac{4\epsilon}{3}+\mathcal{O}(\epsilon^2)
$\\

$(\chi_i^2)^3$
&
$\sigma_2^3-2\s_1\s_2\s_3+\s_1^2\s_4$
&
$6\s-3\epsilon+\O(\epsilon^2)$
\\
$\mathcal{F}_k$
&
$\s_l\s_{k-l}$
&
$k(\frac{d-\s}{2})-\frac{k(k-1)}{9}\frac{2^{-3\s} \,\pi^{3/2}\Gamma(3\s/2)}{\Gamma^3\big(\frac{1+\s}{2}\big)}\epsilon^2+\mathcal{O}(\epsilon^3)$
\\
\hline
\end{tabular}
\caption{List of the  scaling dimensions of 
leader operators up to bare dimension $\Delta=6\s$ and the Feldman operator $\mathcal{F}_k$. The first column lists these operators in terms of the Cardy fields, while the second column gives them in the notation of \eqref{eqn:singlets}.}
\label{table:leader_delta_noise}
\end{table}
The operators with IR scaling dimensions $\D$ can become relevant when $\D<d$ . We plot $\D$ as a function of $d$ for a given $\s$  in Fig. \ref{fig:leader_delta_noise}. The marginal line is denoted by $\D=d$. It turns out that as we decrease the value of $d$,  the operators $(\chi_i^2)^2$ and $ \mathcal{F}_6 $  become relevant when
\begin{align}
    \D_{(\chi_i^2)^2}=d\,,\label{eqn:f4}\\
    \D_{\mathcal{F}_6}=d\,\label{eqn:f6}\,.
\end{align} 
The equations \eqref{eqn:f4} and \eqref{eqn:f6} can be solved which give the following values for the critical dimension and critical value of $\sigma$
\begin{align}\label{eqn:d_sigma}
    d_c &=3\s-\frac{8^{\sigma -1}\Gamma \left(\frac{\sigma +1}{2}\right)^3}{\pi ^{3/2} \Gamma \left(\frac{3 \sigma }{2}\right)} \left(\sqrt{9+\frac{3 \pi ^{3/2} 2^{4-3 \sigma } \sigma  \Gamma \left(\frac{3 \sigma }{2}\right)}{\Gamma^3 \left(\frac{\sigma +1}{2}\right)}}-3\right) \,,\nn
    \tilde{d}_c &=3 \sigma -\frac{3\times 2^{3 \sigma -1}  \Gamma \left(\frac{\sigma +1}{2}\right)^3}{5 \pi ^{3/2} \Gamma \left(\frac{3 \sigma }{2}\right)}\left(\sqrt{1+\frac{5 \pi ^{3/2} 2^{1-3 \sigma } \sigma  \Gamma \left(\frac{3 \sigma }{2}\right)}{\Gamma^3 \left(\frac{\sigma +1}{2}\right)}}-1\right)\,,
\end{align}
\begin{align}\label{eqn:s_sigma}
        \s_c &=\frac{1}{3} d \left(\left({1+\sqrt{\frac{\pi ^{3/2} 2^{2-d} d \Gamma \left(\frac{d}{2}\right)}{\Gamma \left(\frac{d+3}{6}\right)^3}+1}}\right)^{-1}+1\right),\nn\,
    \tilde{\s}_c&=\frac{d}{3}+\frac{2^{d-2} \left(\sqrt{\frac{3 \pi ^{3/2} 2^{3-d} d \Gamma \left(\frac{d}{2}\right)}{\Gamma \left(\frac{d+3}{6}\right)^3}+9}-3\right) \Gamma \left(\frac{d+3}{6}\right)^3}{3 \pi ^{3/2} \Gamma \left(\frac{d}{2}\right)}.
\end{align}
This indicates that when the dimension is below $d_c$ or above $\s_c$, the perturbations in $L_1$ can become relevant and the fixed point of ${L}_0$ becomes unstable.  We plot \eqref{eqn:d_sigma} and \eqref{eqn:s_sigma} in Fig.\ref{fig:d_sigma}. We can compare our predictions of $d_c$ with those of the RFIM. For  $\s=2$,\, $d_c=4.63$ and $\tilde{d}_c=4.26$, which implies the loss of stability of RG flow for the RFIM below $d\sim 4.63$. This is in agreement with the value previously predicted in \cite{Kaviraj:2020pwv}. This is a perturbative statement at $O(\epsilon^2)$ and higher loop computations of anomalous dimensions can improve these results. 
To summarise our findings, we observe that the stability of the RG flow described by the $L_0+L_1$ theory depends on $d$ and $\s$. As we lower the dimension, keeping $\s$ fixed, the theory is described by the fixed point \eqref{eqn:disorder_fp} when $d>d_c$. If we lower $d$ below that value, the stability of RG flow is lost and the fixed point \eqref{eqn:disorder_fp} becomes unstable. Similarly, one can study the stability in a given $d$ by changing the values of $\s$.  The behavior of $\D$ with $\s$ is shown in Fig. \ref{fig:leader_delta_noise_plot2}. It indicates that the fixed point becomes unstable when $\s > \s_c$.
\section{Long range Ising with long range disorder}\label{sec:rflrim_lrn}
In this section we study the RFLRIM with a long-range disorder. 
Here we study this model using perturbative RG. In Sec. \ref{sec:lrn_replica} we discuss the LRRFIM with long range disorder using replica method and Cardy transforms. We study the RG in Sec \ref{sec:rg_lrn} and compute the anomalous dimensions of operators in Sec \ref{sec:anmdim_lrn}. In Sec. \ref{sec:lrn_susy} we show that this theory, in the $n\rightarrow 0$ limit, can be described in terms of a supersymmetric Parisi-Sourlas CFT for a specific value of the long range disorder exponent. We show how the dimensional reduction takes place in these models and study  the fixed point of this SUSY theory. In Sec. \ref{sec:stability_lrn} we study the stability of this fixed point.

\subsection{Replica method}\label{sec:lrn_replica}
We study \eqref{eqn:lriaction} where the scalar field $\f(x)$ is now coupled to a random magnetic field $h(x)$ drawn form a  distribution $P(h)$ with zero mean and long range correlation
\begin{align}\label{eqn:gaussian_longrange}
    P(h) &\sim e^{-\frac{1}{2H}\int d^dx\  h(x)(-\partial^2)^{-\rho/2}h(x)}\,,\nn
    \overline{h(x)}&=0\,,\quad \overline{h(x)h(x')}=\frac{H }{|x-x'|^{d-\rho}}\,.
\end{align}
Now we have two long range parameters $\s$ and $\rho > 0$ \footnote{$\rho=0$ is related to the short range disorder. We discuss this as a limiting case separately in Appendix \ref{appendix:interpolate}.} in the theory, corresponding to the kinetic term and the disorder respectively. We  apply the replica method to \eqref{eqn:lriaction} with \eqref{eqn:gaussian_longrange} which results in the following replica action
\begin{align}\label{eqn:long_rangeaction}
   S^{(\rho)}_n[\vec{\f}] &= \int d^dx\bigg[\sum_{i=1}^{n} \phi_i \mathcal{L}_{\s}\phi_i+\sum_{i=1}^{n}V(\phi_i)-H\sum_{i,j=1}^{n}\phi_i \mathcal{L}_{-\rho}\f_j\bigg]\,.
\end{align}
We have used the superscript $(\rho)$ to label the replica action associated to the long range noise. 
Rewriting \eqref{eqn:long_rangeaction} in terms of the Cardy fields \eqref{eqn:chi_constraint} give 
\begin{align}\label{eqn:action_rho_n}
   S^{(\rho)}_n[\vec{\f}] 
   &= \int d^dx\bigg[{L}^{(\rho)}_0+ {L}^{(\rho)}_1+ {L}^{(\rho)}_2\bigg]\,,
\end{align}
where we have separated the Lagrangian in three parts, based on their role in the RG flow as discussed in Sec. \ref{sec:setup}. The leading part of the Lagrangian, ${L}^{(\rho)}_0$, contains the non-local kinetic terms and the relevant terms in the limit $n\rightarrow 0$.  This is given by
\begin{align}\label{eqn:action0rho}
    L^{(\rho)}_{0}&=\varphi\mathcal{L}_{\s}\omega+\sum_{i=2}^{n}\chi_i\mathcal{L}_{\s}\chi_i-\frac{H}{2}\omega\mathcal{L}_{-\rho}\o+\o V'(\vf)+\frac{V''(\vf)}{2 }\sum_{i=2}^{n} \chi^2_i\,\\
    &=\varphi\mathcal{L}_{\s}\omega+\sum_{i=2}^{n}\chi_i\mathcal{L}_{\s}\chi_i-\frac{H}{2}\omega\mathcal{L}_{-\rho}\o+\frac{\lambda_0}{4!}\bigg(4\vf^3\omega+6\sum_{i=2}^{n}\vf^2\chi_i^2\bigg)\,.
\end{align}
Note that we now have a non local kinetic term for $\o$  due to the long range property of the random field as opposed to \eqref{eqn:action0}.
We keep the following terms that survive the $n \rightarrow 0$ limit and irrelevant in the $L^{(\rho)}_1$ part of the Lagrangian, given by \eqref{eqn:ell1}.
Finally, the terms suppressed by powers of $n$ are kept in $L^{(\rho)}_2$, which do not contribute in the limit $n \rightarrow 0$. These will be of the  form given in \eqref{eqn:ell2}.

Let us first focus on the $L^{(\rho)}_{0}$ term. 
The propagators for the Cardy fields read
\begin{align}
    \la\vf(p)\vf({-p})\ra&=\frac{H}{p^{2\s+\rho}} , \,\quad \la\vf(p) \o({-p})\ra=\frac{1}{p^\s} , \,\nn 
 \la \chi_i (p) \chi_j(-p) \ra &=\frac{K_{ij}}{p^\s}   \,,\quad\la\o(p)\o(-p)\ra=0\,,
\end{align}
where $K_{ij}$ is defined in \eqref{eqn:kdef}.
In position space  the propagators take the following form 
\begin{align}\label{eqn:rho_position_proplr}
    \la\vf(x)\vf(0)\ra&=\frac{H\, \Gamma(\frac{d-\rho-2\s}{2})}{2^{\rho+2\s}\, \pi^{d/2}\, \G(\frac{2\s+\rho}{2})| x|^{d-\rho-2\s}} \,, \nn\la\vf(x)\o(0)\ra &=\frac{\Gamma(\frac{d-\s}{2})}{\pi^{d/2} \, 2^\s \,\Gamma(\s/2)\, |x|^{d-\s}} \, , \nn \la\chi_i(x)\chi_j(0)\ra &=K_{ij}\la\vf(x)\o(0)\ra\,.
\end{align}
 Rescaling the fields as before $\vf \rightarrow {\vf}{\sqrt{H}}, \o \rightarrow \frac{\o}{\sqrt{H}}$ we have the effective coupling $\lambda_0 H$ instead of $\lambda_0$.  The bare dimensions of the Cardy fields read
\begin{align}
\D^{(\rho)}_\vf&=\frac{d-\rho-2\s}{2}\, , \quad \D^{(\rho)}_\o=\frac{d+\rho}{2}\, ,\quad \D^{(\rho)}_{\chi_i}=\frac{d-\s}{2}\,.
\end{align}
Here $H$ has dimension $\rho+\s$. The interaction term becomes marginal when $d=d_{uc}=3\s+\rho$. The long range disorder changes the upper critical dimension from $2\s$ to $3\s+\rho$. This has been observed in the earlier work by \cite{bray1986long}.

\subsection{Renormalisation}\label{sec:rg_lrn}
\begin{figure}[!htbp]
    \centering
    \includegraphics[width=0.6\linewidth]{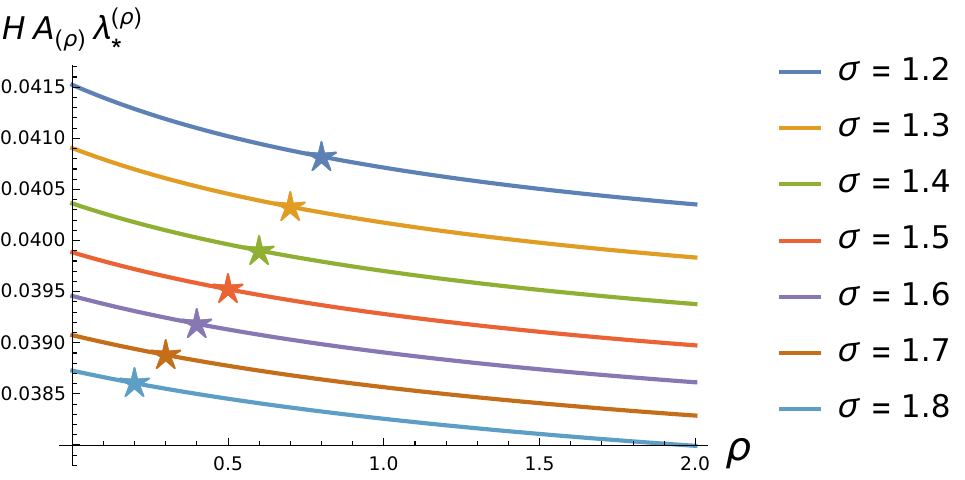}
    \caption{The fixed point \eqref{eqn:fp_rho} as a function of $\rho$ for different values of $0<\s <2$ and $\epsilon=0.1$. The star on each curve corresponds to the point $\rho=2-\s$ where the fixed point has a supersymmetric description in terms of  a Parisi-Sourlas CFT as discussed in Sec. \ref{sec:lrn_susy}.}
    \label{fig:fixedpoint}
\end{figure}

Now we renormalise the theory described by \eqref{eqn:action0rho} and compute the renormalisation constants perturbatively near $d_{uc}$ at $d=\rho+3\s-\epsilon$. We define  the  renormalised fields  by 
\begin{align}
    \vf_B &= Z^{(\rho)}_\vf \vf\,, \quad \o_B= Z^{(\rho)}_\o \o\,,\quad \chi_{i B}= Z^{(\rho)}_{\chi_i} \chi_i\,,
\end{align}
where the subscript $B$ stands for the bare quantities. The Gaussian terms in \eqref{eqn:action0rho} are not renormalised. Hence the anomalous dimensions of $\varphi, \omega$ and $\chi_i$ vanish to all orders in perturbation theory 
\begin{align}\label{eqn:anmdim0_lr}
Z^{(\rho)}_{\varphi}&=Z^{(\rho)}_{\omega}=Z^{(\rho)}_{\chi_i}=1\,,\quad \nn
    \g^{(\rho)}_{\varphi}&=\g^{(\rho)}_{\omega}=\g^{(\rho)}_{\chi_i}=0\,.
\end{align}
Note that as opposed to the short range disorder \eqref{eqn:phi_o_anmdim_srn}, the fields $\vf, \o$ does not acquire quantum corrections. This is because of the non local  $\mathcal{L}_{-\rho}$ term in \eqref{eqn:action0rho}. The scaling dimensions of $\o$ and $\vf$ satisfy the following relations  to all order in perturbation theory
\begin{align}
    \D^{(\rho)}_{\o}-\D^{(\rho)}_\vf&=\rho+\s\,,\label{eqn:fielddiff_non_pert_lr}\\
     \D^{(\rho)}_{\o}+\D^{(\rho)}_\vf &=d-\s\,.\label{eqn:shadow_non_pert_lr}
\end{align}
In addition to the shadow relation between $\o$ and $\vf$ in $d-\s$ dimensions \eqref{eqn:shadow_non_pert}, there is another relation between these fields \eqref{eqn:fielddiff_non_pert_lr} due to the long range disorder.
Now we renormalise the coupling constant. It can be computed by evaluating the diagrams in Fig.\ref{fig:Zlambda-delta} as
\begin{align}
  Z^{(\rho)}_\lambda =1+\frac{3\lambda H A_{(\rho)}}{\epsilon }+3\bigg(\frac{3}{\epsilon^2}-\frac{N^{(\rho)}_\s}{4 \epsilon}-\frac{P^{(\rho)}_\s}{\epsilon}\bigg){A^2_{(\rho)}}\lambda^2 H^2+O(\lambda^3)\,,
\end{align}
where
\begin{align}\label{notation}
A_{(\rho)} &=\frac{2^{1-3\s-\rho}}{\pi^{(3\s+\rho)/2}\,\G(\frac{3\s+\rho}{2})}\,,\\
N^{(\rho)}_\s &= \frac{\G^2(\frac{\s}{2})\,\G(\frac{\s+\rho}{2})\,\G(\frac{3\s+\rho}{2})}{\G(\s)\, \G^2(\s+\frac{\rho}{2})}\,,\\
    P^{(\rho)}_\s &= \psi\left(\frac{3\s+\rho}{2}\right)-\psi\left(\s+\frac{\rho}{2}\right)-\psi\left(\frac{\s}{2}\right)-\g_E\,.
\end{align}
We compute the $\beta$-function for the coupling which gives
\begin{align}
    \beta=-\epsilon HA_{(\rho)}\lambda+3(HA_{(\rho)}\lambda)^2-\bigg(\frac{3N^{(\rho)}_\sigma}{2}+6P^{(\rho)}_\sigma
\bigg)(HA_{(\rho)}\lambda)^3+O(\lambda^4)\, .
\end{align}
There is a non-trivial fixed point given by
\begin{align}\label{eqn:fp_rho}
   H A_{(\rho)}  \lambda^{(\rho)}_*=\frac{\epsilon}{3}+\bigg(\frac{3N^{(\rho)}_\s}{2}+6P^{(\rho)}_\s\bigg)\frac{\epsilon^2}{27}+O(\epsilon^3)\,.
\end{align}
This corresponds to the fixed point of  RFLRIM with a long range disorder given by \eqref{eqn:action0rho}. There exists  a one parameter family of fixed points, parametrized by the disorder exponent $\rho$. Each of these fixed points corresponds to a CFT. We plot these family of fixed points in Fig. \ref{fig:fixedpoint}.

\subsection{Anomalous dimensions}\label{sec:anmdim_lrn}
Next we compute the anomalous dimensions  of the operators $\vf^n$ at the fixed point \eqref{eqn:fp_rho}. The renormalisation constant for these operators are given by
\begin{align}
   Z_n^{(\rho)}&=1-\frac{n(n-1)}{2\epsilon}{\lambda H A_{(\rho)}}+\frac{n(n-1)(n-3)(n+2)}{8\epsilon^2}{\lambda^2 H^2 A^2_{(\rho)}}\nn & +\frac{n(n-1)^2}{4\epsilon}\bigg(\frac{N^{(\rho)}_\s }{4}+{ P^{(\rho)}_\s }\bigg){\lambda^2 H^2 A^2_{(\rho)}}+O(\lambda^3)\,.
\end{align}
This results in the following scaling dimension of the operators $\vf^n$
\begin{align}
    \D^{(\rho)}_{\vf^n}&=n\left(\frac{d-\rho-2\s}{2}\right)+\g^{(\rho)}_n\nn
    \g^{(\rho)}_n &= \frac{1}{ Z_n^{(\rho)}}\frac{\partial Z_n^{(\rho)}}{\partial \log \mu} \Bigg|_{\lambda^{(\rho)}_*}\nn
    &=\frac{n(n-1)}{6}\epsilon-\frac{n(n-1)(n-3)}{18}\bigg(\frac{N^{(\rho)}_\s}{4}+P^{(\rho)}_\s\bigg)\epsilon^2+O(\epsilon^3)\,.\label{eqn:gphin_lrn}
\end{align}
The anomalous dimension vanishes for $n=1$ as expected from \eqref{eqn:anmdim0_lr}. Note that the anomalous dimensions in \eqref{eqn:gphin_lrn} match with those of the pure LRIM in \eqref{eqn:gphin} when $\rho=2-\s$. This indicates the possibility of a dimensional reduction from $d \rightarrow d-2$ for $\rho=2-\s$. This motivates the choice of the disorder exponent $\rho$ from the perspective of Cardy transforms and perturbative RG, previously explored in \cite{Baczyk_2013} using NP-FRG. It also indicates a supersymmetric description of the theory \eqref{eqn:action0rho} which we will explore in the next subsection. 

\subsection{Supersymmetry and dimensional reduction}\label{sec:lrn_susy}
In this subsection, we show how the replicated action \eqref{eqn:action0rho} can have a supersymmetric description for  $\rho=2-\s$. In order to have a supersymmetric description one needs to have fermionic degrees of freedom in the theory. This can be achieved by replacing the $n-2$ fileds $\chi_i$ by two anticommuting scalar fields $\psi$ and $\bar\psi$ as follows 
\begin{align}\label{eqn:chipsi}
    \frac{1}{2 }\sum_{i=2}^{n} \chi_i\left[ \ls +V''(\vf)\right] \chi_i \overset{n\rightarrow 0}\longrightarrow\psi\left[\ls+V''(\vf)\right] \bar \psi\,.
\end{align}
This can be proved using the functional integrals of $\chi_i,\psi,\bar\psi$ as sketched below. The
$n$-dependence enters only through the number $n-2$  fields
$\chi_i$, whose kinetic term is Gaussian, so they can be integrated out
exactly. Coupling a bilocal source $f(x,y)$ to the bilinear
$\chi_i(x)\chi_i(y)$, we obtain
\begin{align}\label{eq:Zchi}
   \mathcal{Z}_\chi\big(f(x,y)\big)&= \int D\chi_i \exp\bigg[-\frac{1}{2}\int\chi_i\mathcal{L}_\s\chi_i+\frac{1}{2}\int\chi_i(x)\chi_i(y)f(x,y)\bigg]\nn
   &=\mathcal{N}_\chi \big(\det\big[\mathcal{L}_{\s}+f\big]\big)^{-\frac{n-2}{2}}\,,
\end{align}
where $\mathcal{N}_\chi$ is the normalisation constant. The same source $f(x,y)$ coupled to a single pair of Grassmann fields $\psi,\bar\psi$ gives
\begin{align}\label{eq:Zpsi}
\mathcal{Z}_\psi\big(f(x,y)\big)&=\int D\psi\,D\bar\psi\,
\exp\!\left[-\int \bar\psi\mathcal{L}_\sigma\psi
+\frac12\int\big(\psi(x)\bar\psi(y)+\psi(y)\bar\psi(x)\big)f(x,y)\right]\nn
&=\mathcal{N}_\psi\,\det[\mathcal{L}_\sigma+f]\,,
\end{align}
with the normalisation constant $\mathcal{N}_\psi$. At $n=0$ the exponent in \eqref{eq:Zchi} is $1$, so the two
generating functionals \eqref{eq:Zchi} and \eqref{eq:Zpsi} agree up to the normalisations
$\mathcal{N}_\chi,\mathcal{N}_\psi$, which cancel in any correlator. Differentiating with respect to $f(x,y)$ then shows that all correlation functions of $\chi_i(x)\chi_i(y)$ coincide with those of
$\psi(x)\bar\psi(y)+\psi(y)\bar\psi(x)$. Hence at $n=0$ the $\chi_i$'s may be traded for a single Grassmann pair $\psi,\bar\psi$. Setting
$f(x,y)=V''(\varphi)\,\delta(x-y)$ recovers the local determinant
$\det[\mathcal{L}_\sigma+V''(\varphi)]$ as shown in \eqref{eqn:chipsi}. This results in the following $n \rightarrow 0$ expression for \eqref{eqn:action0rho}
\begin{align}\label{eqn:action0rho2}
    L^{(\rho)}_{0}&=\varphi\mathcal{L}_{\s}\omega-\frac{H}{2}\omega\mathcal{L}_{-\rho}\o+\psi\ls\bar\psi +\psi \bar\psi V''(\vf)\,.
\end{align}
We will now show that \eqref{eqn:action0rho2} reduces to the Parisi-Sourlas  Lagrangian for 
\begin{align}\label{eqn:rho_sigma_reln}
\rho=2-\s\,.
\end{align}
Let us write down a non-local supersymmetric action in $d$-dimensions as
\begin{align}\label{eqn:susy}
    S_{SUSY}&=\int d^dx \ d\overline{\theta} \ d\theta  \bigg[\frac{1}{2}\Phi (- D^2 )^\frac{\s}{2} \Phi+V(\Phi)\bigg]\,,\nn
    V(\Phi)&=\Lambda \Phi^4\,,
\end{align}
where $\theta, \overline{\theta}$ are two real Grassmann coordinates that satisfy
\begin{align}
    \theta^2=\bar\theta^2=\theta \bar\theta+\bar\theta \theta=0\,.
\end{align}
The  superfield $\Phi(x,\theta,\bar{\theta})$ can be written in the following form by combining the Cardy fields $\vf(x), \o(x)$ and the fermionic d.o.f. $\psi(x)$
\begin{align}\label{eqn:superfield_decompose}
    \Phi(x,\theta, \bar{\theta})=\vf(x)+\theta \overline{\psi}(x)+\overline{\theta} \psi(x)+ \theta\overline{\theta} \o(x)\,.
\end{align}
We define the  super-Laplacian $D$ as derivative in super space $\{x^\mu,\theta,\bar\theta\}$
\begin{align}\label{eqn:lsusy}
   D^2 := \partial^\mu\partial_\mu-\frac{4}{\hat{c}}\partial_\theta\partial_{\overline{\theta}}\,,
\end{align}
where $\hat{c}$ is a constant that will be fixed later.
Hence we can write
\begin{align}\label{eqn:susyderivative}
 (  D^2)^\frac{\s}{2} := (\partial^2)^\frac{\s}{2}-\frac{2\s}{\hat{c}}\partial_\theta\partial_{\overline{\theta}}(\partial^2)^{\frac{\s}{2}-1}+\cdots\,,
\end{align}
where the $\cdots$ denote the non-linear terms  in derivatives of $\theta,\bar{\theta}$. These terms do not  contribute as
\begin{align}
    \bigg(\partial_\theta\partial_{\overline{\theta}}\bigg)^i(\theta \bar{\theta})=0\,,i\geq 2\,.
\end{align}
We now substitute \eqref{eqn:susyderivative} in \eqref{eqn:susy} and integrate out $\theta,\bar{\theta}$. It turns out that only the terms proportional to $\theta,\bar{\theta}$ will contribute
because of the following property of Grassmann integral
\begin{align}
 \int   d\bar\theta\ d\theta\,  {\theta\bar\theta}=1\,.
\end{align}
This results in the following kinetic term
\begin{align} 
 &\int d^dx \, d\bar\theta \ d\theta\,  \frac{1}{2}\Phi (- D^2 )^\frac{\s}{2} \Phi \nn 
 &{=\int d^dx \bigg[\vf(x)\mathcal{L}_{\s}\o(x)+\bar\psi(x)\mathcal{L}_{\s}\psi(x)-\frac{\s}{\hat{c}}\o(x) \mathcal{L}_{\s-2} \o(x)\bigg]} \,,
\end{align}
where we have used the following properties of the fractional Laplace operator \cite{Kwa_nicki_2017}
\begin{align}
    \int d^dx \, f(x) \mathcal{L}_\s g(x) &=\int d^dx \, g(x) \mathcal{L}_\s f(x) \,,\nn
    \int d^dx \, \psi(x) \mathcal{L}_\s \,\bar\psi(x)&=-\int d^dx \, \bar\psi(x) \mathcal{L}_\s \psi(x) \,.
\end{align}
Now we look at the super potential term
\begin{align}
    V(\Phi)=V(\vf+\theta \bar\psi+\bar\theta \psi+\theta\bar\theta\o)\,.
\end{align}
After Taylor expanding in $\theta,\bar\theta$ and keeping the terms which are proportional to $\theta \bar\theta$, only two terms $\o V'(\vf)\, ,\psi\bar\psi V''(\vf)$ survive
\begin{align}
    \int d^dx \ d\bar\theta \ d\theta\,  \ V(\Phi)= \int d^dx \bigg[\o \, V'(\vf)+\psi \bar\psi \, V''(\vf)\bigg]\,.
\end{align}
Hence we obtain 
\begin{align}
    S_{SUSY}&=\int d^dx  \bigg[ \vf\ls\o+ \bar\psi\ls\psi -\frac{\s}{\hat{c}}\, \o\mathcal{L}_{\s-2}\ \o +\o \, V'(\vf)+\psi \bar\psi \, V''(\vf)\bigg]\,,\label{eqn:aftsus_1}\\ &
    ={\int d^dx  \bigg[ \vf\ls\o+ \bar\psi\ls\psi -\frac{\s}{\hat{c}}\, \o\mathcal{L}_{\s-2}\ \o +
    \frac{\Lambda}{4!}\big(4\o \,\vf^3+12 \psi \bar\psi \, \vf^2\big)\bigg]}\,.\label{eqn:aftsus}
\end{align}
Using \eqref{eqn:chipsi}, one can check that \eqref{eqn:aftsus} reduces to \eqref{eqn:action0rho} when
\begin{align}\label{eqn:rho_sig}
    \rho=2-\s\,\quad \text{and}\ \hat{c}=\frac{2\s}{H}\,.
\end{align}
This implies that the non-local SUSY theory \eqref{eqn:susy} (without disorder) in $d$ dimensions can be mapped to a LRRFIM with a longe range disorder in $d$ dimensions.  With the identification \eqref{eqn:rho_sig} we now have the following leading Lagrangian
\begin{align}\label{eqn:action0rho_new}
    L^{(\rho)}_{0} &=\varphi\mathcal{L}_{\s}\omega+\sum_{i=2}^{n}\chi_i\mathcal{L}_{\s}\chi_i-\frac{H}{2}\omega\mathcal{L}_{\s-2}\o+ +
    \frac{\Lambda}{4!}\big(4\o \,\vf^3+6  \sum_{i=2}^{n}  \vf^2\chi^2_i\big)\,.
\end{align}
The bare dimensions for the Cardy fields now read
\begin{align}\label{eqn:dimrho}
    [\vf]=\frac{d-\s-2}{2}\,,\quad [\o]=\frac{d-\s+2}{2} \,,\quad [\chi]=\frac{d-\s}{2} \,.
\end{align}
The coupling  has dimension $[\Lambda]=2\s+2-d$ and hence  the interaction becomes marginal when $d=d_{uc}=2+2\s$. The long range disorder coupling shifts the upper critical dimension from $2\s$ to $2\s+2$. Let us remind the readers that the short range correlated disorder coupling shifts the upper critical dimension from $2\s$ to $3\s$ as stated below  \eqref{eqn:ell0} .

Let us rewrite the Lagrangian in \eqref{eqn:aftsus_1} using \eqref{eqn:rho_sig}
\begin{align}\label{eqn:ps_susy}
    L_{\text{SUSY}}= \vf\ls\o+ \bar\psi\ls\psi -\frac{H}{2}\, \o\mathcal{L}_{\s-2}\ \o +\o \, V'(\vf)+\psi \bar\psi \, V''(\vf)\,.
\end{align}
This is the non-local version of the Parisi-Sourlas Lagrangian. This is invariant under the super-Poincaré transformations which we discuss in Appendix \ref{appendix:ps_invariance}.

We now calculate the fixed point of the SUSY action \eqref{eqn:susy}. It is convenient to work in momentum space where the superfield $ \F$ has the following representation \cite{82b2}
\begin{align}
    \Phi(x,\theta,\bar\theta)=\int d^dp \,d\bar\eta \, d\eta   \,\exp[ipx+\theta\bar\eta+\bar\theta\eta] \tilde{\Phi}(p,\eta,\bar\eta)\,.
\end{align}
Here $\eta, \bar\eta$ are the momentum conjugate of the Grassmann coordinates $\theta, \bar\theta$. The superspace propagator in momentum space reads
\begin{align}\label{eqn:Phip}
    \la\Phi(p,\eta,\bar\eta)\Phi(-p,-\eta,-\bar\eta)\ra&=\frac{1}{(p^2-\frac{4}{\hat{c}}\eta\bar\eta)^{\s/2}}\nn
    &=\frac{1}{(p^2)^{\s/2}}+\frac{2\s}{\hat{c}}\eta\bar\eta \frac{1}{(p^2)^{\s/2+1}}\nn
    &=\frac{1}{(p^2)^{\s/2}}+H\eta\bar\eta \frac{1}{(p^2)^{\s/2+1}}\,.
\end{align}
To keep the notation compact, we denote $\hat{p}_i\equiv(p_i,\eta_i,\bar\eta_i)$ in what follows. Let us renormalise the theory using the Feynman diagrams in superspace. In order to renormalise the coupling constant $\Lambda$, 
we need to calculate the four-point function $\la\Phi(\hat{p}_1)\Phi(\hat{p}_2)\Phi(\hat{p}_3)\Phi(\hat{p}_4)\ra$.
The coupling constant renormalisation constant $Z_{\Lambda}$ can be written in terms of the bare and renormalised couplings as 
\begin{align}
    \Lambda=\mu^\epsilon \tilde\Lambda Z_{\Lambda}\,, 
\end{align}
where $\tilde\Lambda$ is the renormalised coupling. The one-loop amputated correlator is given by the tree-level correlator times the correction
\begin{align}\label{eqn:susy_z}
    \la\Phi(\hat{p}_1)\Phi(\hat{p}_2)\Phi(\hat{p}_3)\Phi(\hat{p}_4)\ra=\mu^\epsilon \tilde\Lambda Z_{\Lambda}\big(1-\mu^\epsilon \tilde\Lambda Z_{\Lambda}\,I^{(1)}_{\Phi^4}+(\mu^\epsilon \tilde\Lambda Z_{\Lambda})^2I^{(2)}_{\Phi^4}\big) \la\Phi(\hat{p}_1)\Phi(\hat{p}_2)\Phi(\hat{p}_3)\Phi(\hat{p}_4)\ra_0
\end{align}
 where 
\begin{align}
   I^{(1)}_{\F^4}&=\frac{1}{2\,(2\pi)^d}\int d^dp \,d\bar\eta\,d\eta\,\la\Phi\Phi\ra_p \,\la\Phi\Phi\ra_{l+p}+(\text{t,u channels})\nn & =\frac{1}{2}\big(B_{12}+B_{13}+B_{14}\big)+\O(\epsilon^0)\,,
\end{align}
and
\begin{align}
    B_{ij}=HA_{(2-\s)}\bigg(\frac{2}{\epsilon}-\ln(4\pi)+2\psi(\s/2)-2\psi(\s)+\g_E+\ln(p^2_{ij})\bigg)\,.
\end{align}
$A_{(2-\s)}$ is defined in \eqref{notation} and $p_{ij}$ are the external momentum scale. $I^{(2)}_{\Phi^4}$ contains all the divergent diagrams up to two loops
\begin{align}
    I^{(2)}_{\Phi^4}=\frac{1}{4}\big(B_{12}^2+B_{13}^2+B_{14}^2\big)
+\frac{1}{2}\sum_{i,j}E_{ij}\,,
\end{align}
where $E_{ij}$ are the two-loop super-eye diagrams
\begin{align}
    E_{ij}=(HA_{(2-\s)})^2\bigg[\frac{2}{\epsilon^2}+\frac{2\ln(4\pi)-6\psi(\s/2)+5\psi(\s)-3\g_E+2\ln(p_{ij}^2)}{\epsilon}\bigg].
\end{align}
The cancellation of pole in \eqref{eqn:susy_z} as $\epsilon \rightarrow 0$ gives
\begin{align}
    Z_\Lambda=1+\frac{3H A_{(2-\s)}\tilde\Lambda}{\epsilon}+\frac{9H^2 A^2_{(2-\s)}\tilde\Lambda^2}{\epsilon^2}-3\bigg(\frac{N_\s^{(2-\s)}}{4}+P_\s^{(2-\s)}\bigg)\frac{H^2 A^2_{(2-\s)}\tilde\Lambda^2}{\epsilon} +O(\tilde\Lambda^3) ,
\end{align}
where $N_\s^{(2-\s)},P_\s^{(2-\s)}$ are given in \eqref{notation}.
Hence we have the following SUSY fixed point
\begin{align}\label{eqn:susy_fp}
     H A_{(2-\s)}  \tilde\Lambda_*=\frac{\epsilon}{3}+\bigg(\frac{3N^{(2-\s)}_\s}{2}+6P^{(2-\s)}_\s\bigg)\frac{\epsilon^2}{27}+O(\epsilon^3)\,.
\end{align}
This shows that out of these one-parameter family of fixed points \eqref{eqn:fp_rho}, only one has a supersymmetric description. 
Note that the SUSY fixed point and the fixed point of pure long-range Ising  is related by the following
\begin{align}
    \tilde\Lambda_*=\frac{2\pi\s}{H}g_*\,,
\end{align}
where $g_*$ is given in \eqref{eqn:fp_lri}.

\textbf{\underline{Correlation functions}}:~\\
We can compute the two point correlation  function of the superfield $\F$ by expanding in   \eqref{eqn:superfield_decompose} as follows
\begin{align}\label{eqn:two_pnt_susy}
\la\Phi(x,\theta_1,\bar\theta_1)\Phi(0,\theta_2,\bar\theta_2)\ra=&\la\vf(x)\vf(0)\ra+\theta_1\bar\theta_1\la\o(x)\vf(0)\ra+\theta_2\bar\theta_2\la\vf(x)\o(0)\ra\nn &+\bar\theta_1\theta_2\la\psi(x)\bar\psi(0)\ra+\theta_1\bar\theta_1\theta_2\bar\theta_2\la\o(x)\o(0)\ra+\cdots\,.
\end{align}
This two-point function depends on the superspace-invariant distance $X=x^2-\frac{4}{H}(\theta_1-\theta_2)(\bar\theta_1-\bar\theta_2)$ because of conformal invariance \cite{Kaviraj:2019tbg}. Hence we have
\begin{align}\label{eqn:2pt_susy_2}
    \la\Phi(x,\theta_1,\bar\theta_1)\Phi(0,\theta_2,\bar\theta_2)\ra \propto f(X^{\frac{\s}{2}})\,.
\end{align}
Comparing the components of \eqref{eqn:two_pnt_susy} and \eqref{eqn:2pt_susy_2} we obtain
\begin{align}\label{sns}
    \la\vf(x)\o(0)\ra&=\la\bar\psi(x)\psi(0)\ra=-\frac{2\s}{H}\frac{d}{dx^2}\la\vf(x)\vf(0)\ra\, ,\nn
    \la\o(x)\o(0)\ra &=0. 
\end{align}
We now show that the SUSY theory \eqref{eqn:susy} can be reduced to a $d-2$ dimensional pure LRIM without disorder. Let us start with the following non local action in $d-2$ dimensions
\begin{align}
    S_{red}=\frac{2\pi\s}{H}\int d^{d-2}\hat{x} \,\bigg[\frac{1}{2}\hat{\phi}(-\partial^2)^{\frac{\s}{2}}\hat{\phi}+V(\hat{\phi})\bigg]
\end{align}
where the potential $V$ takes the same form as in \eqref{eqn:susy}. The reduction is in the sense that the correlation functions of the SUSY theory in $d$ dimensions are the same as the correlation functions of the non-SUSY theory in $d-2$ dimensions,
\begin{align}
    \la\Phi({x}_1)\Phi({x}_2)...\Phi({x}_n)\ra\bigg|_{x^{d-1}=x^d=\theta=\bar\theta=0}=\la\hat{\phi}(\hat{x}_1)\hat{\phi}(\hat{x}_2)...\hat{\phi}(\hat{x}_n)\ra\,.
\end{align}
This can be proved  perturbatively by using Feynman integrals as shown in \cite{Kaviraj:2019tbg}.
that the equality holds . Hence every Feynman diagram of the long-range Parisi--Sourlas theory in $d$ dimensions,
restricted to $x^\perp=\theta=\bar\theta=0$, equals the corresponding diagram of the pure
long-range model with the same $\sigma$ in $d-2$ dimensions, with identical vertex factors
$(2\pi\sigma/H)^{p_{\max}}$. Here $p_{\max}$ is the total number of internal points or vertices of the diagrams.

\subsection{Stability of RG flow}\label{sec:stability_lrn}
\begin{figure*}[!htbp]
   \centering      
   \includegraphics[width=0.53\textwidth]{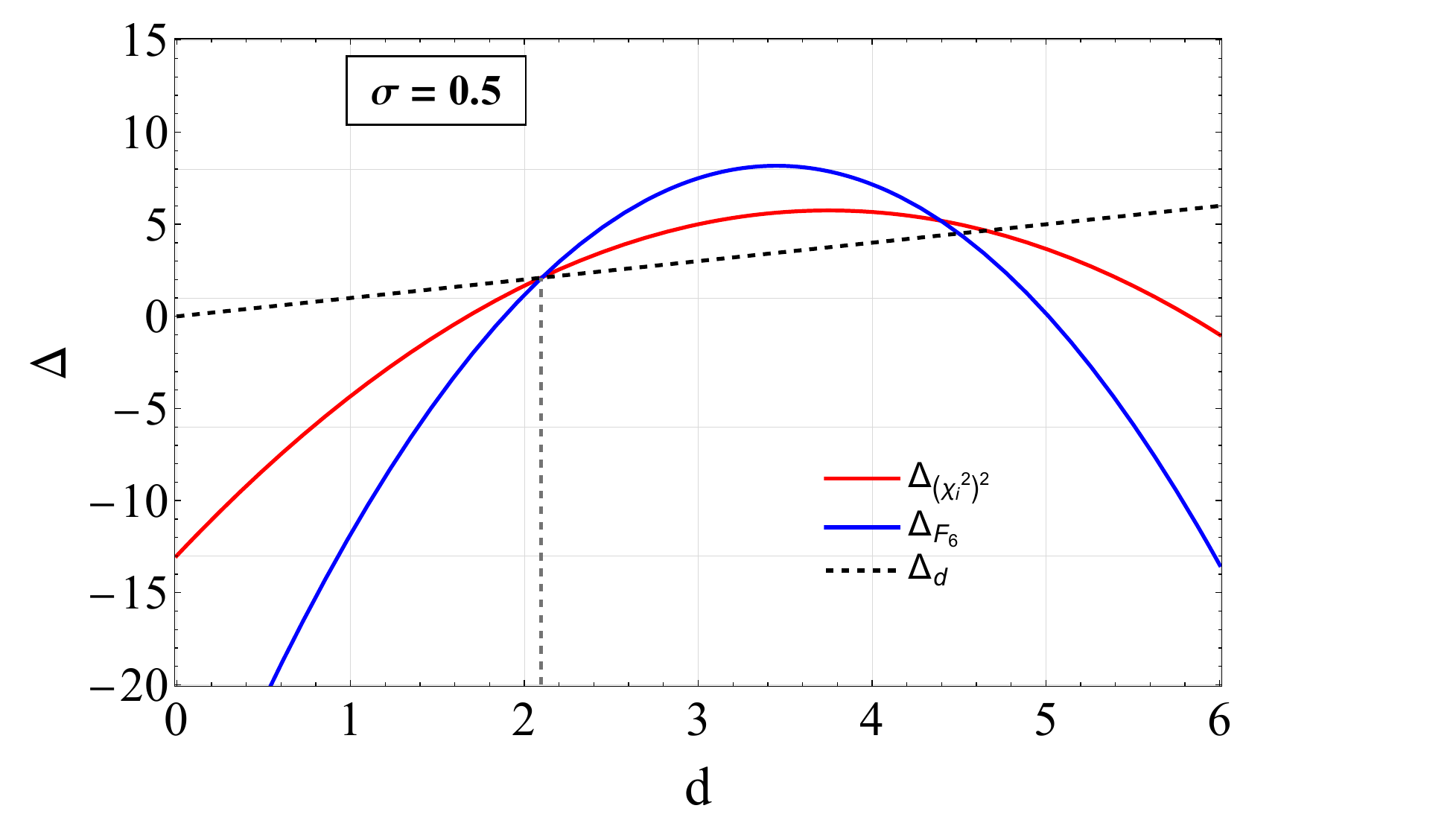}\includegraphics[width=0.53\textwidth]{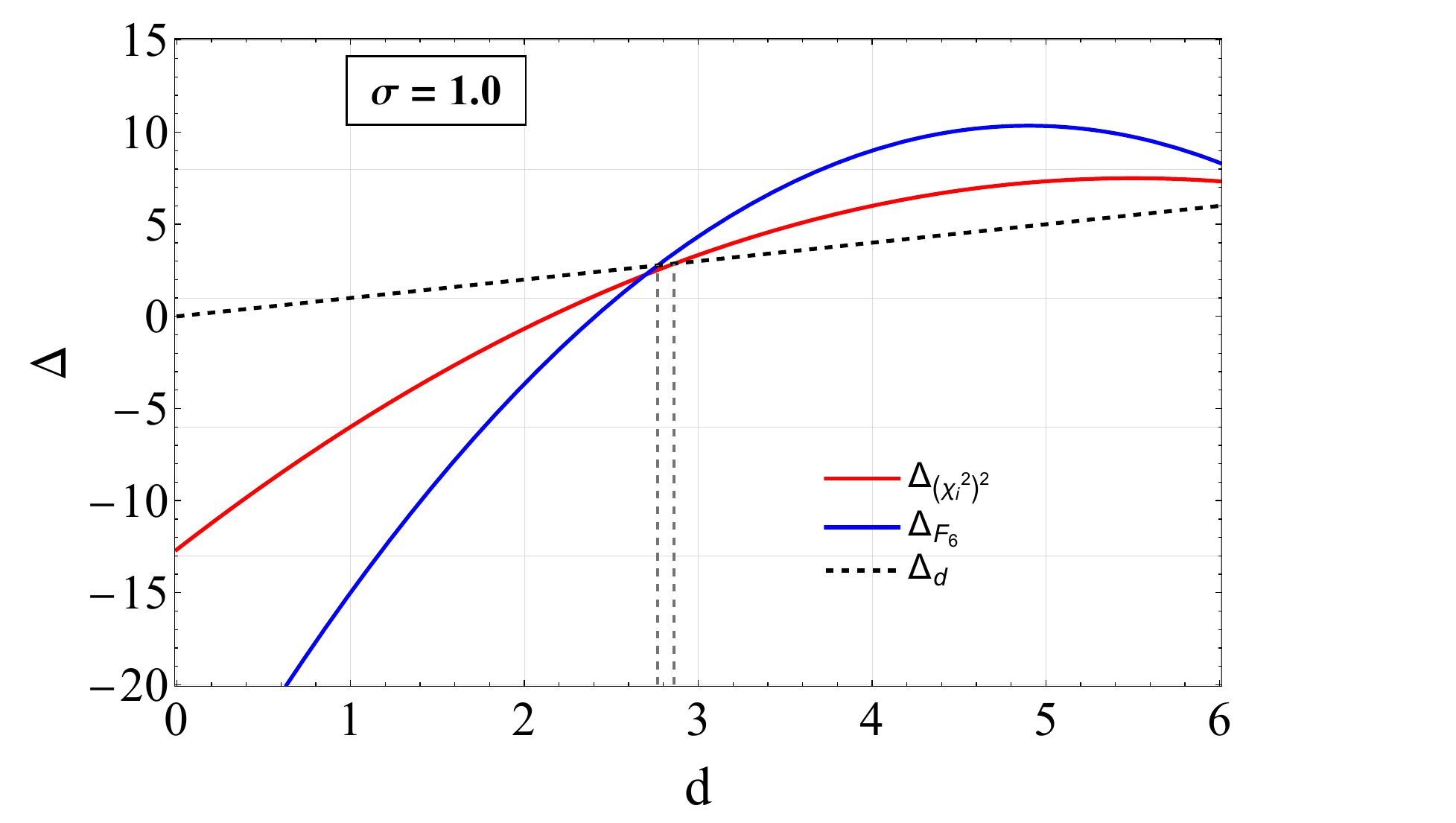}  
   \includegraphics[width=0.53\textwidth]{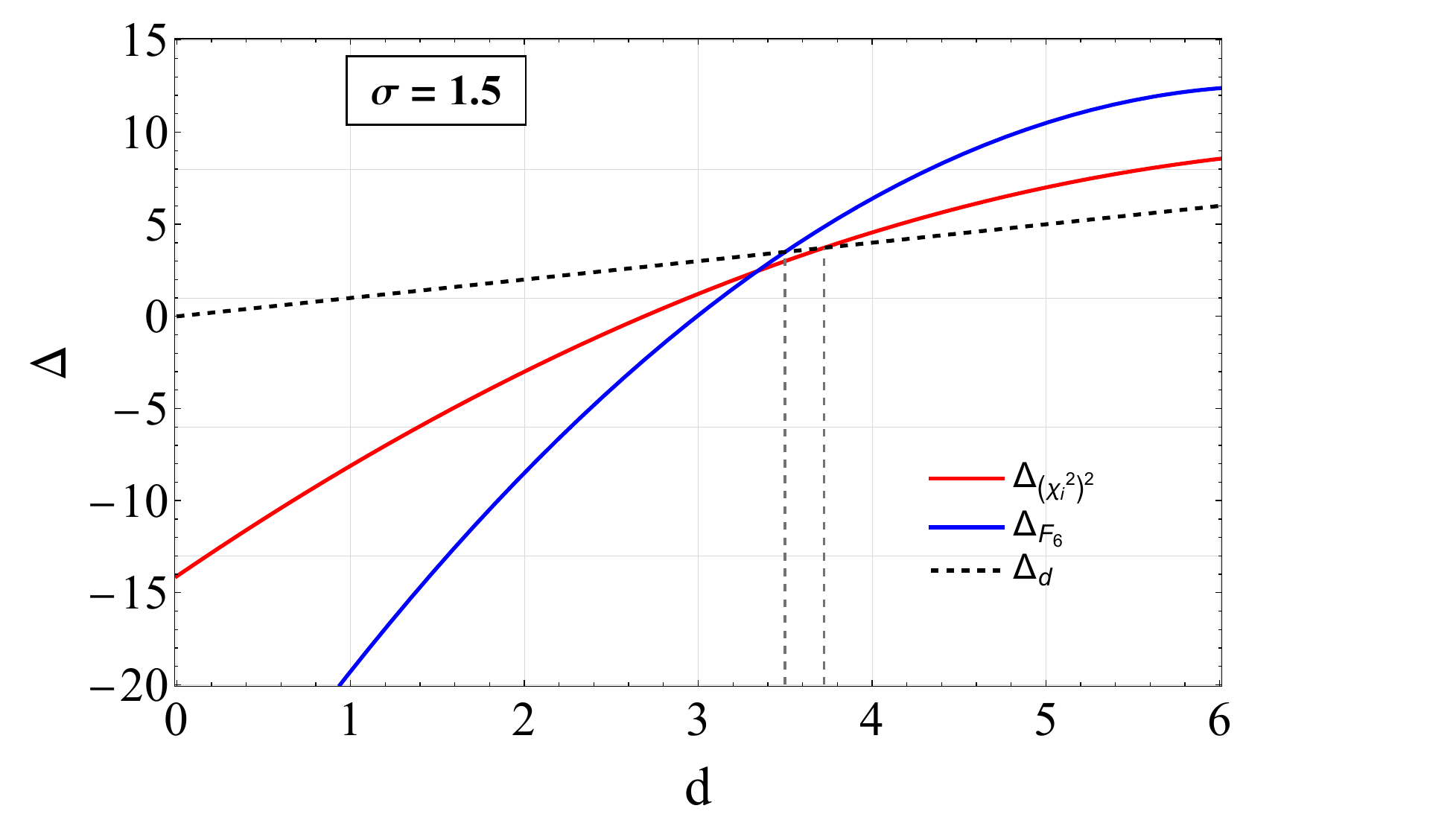}\includegraphics[width=0.53\textwidth]{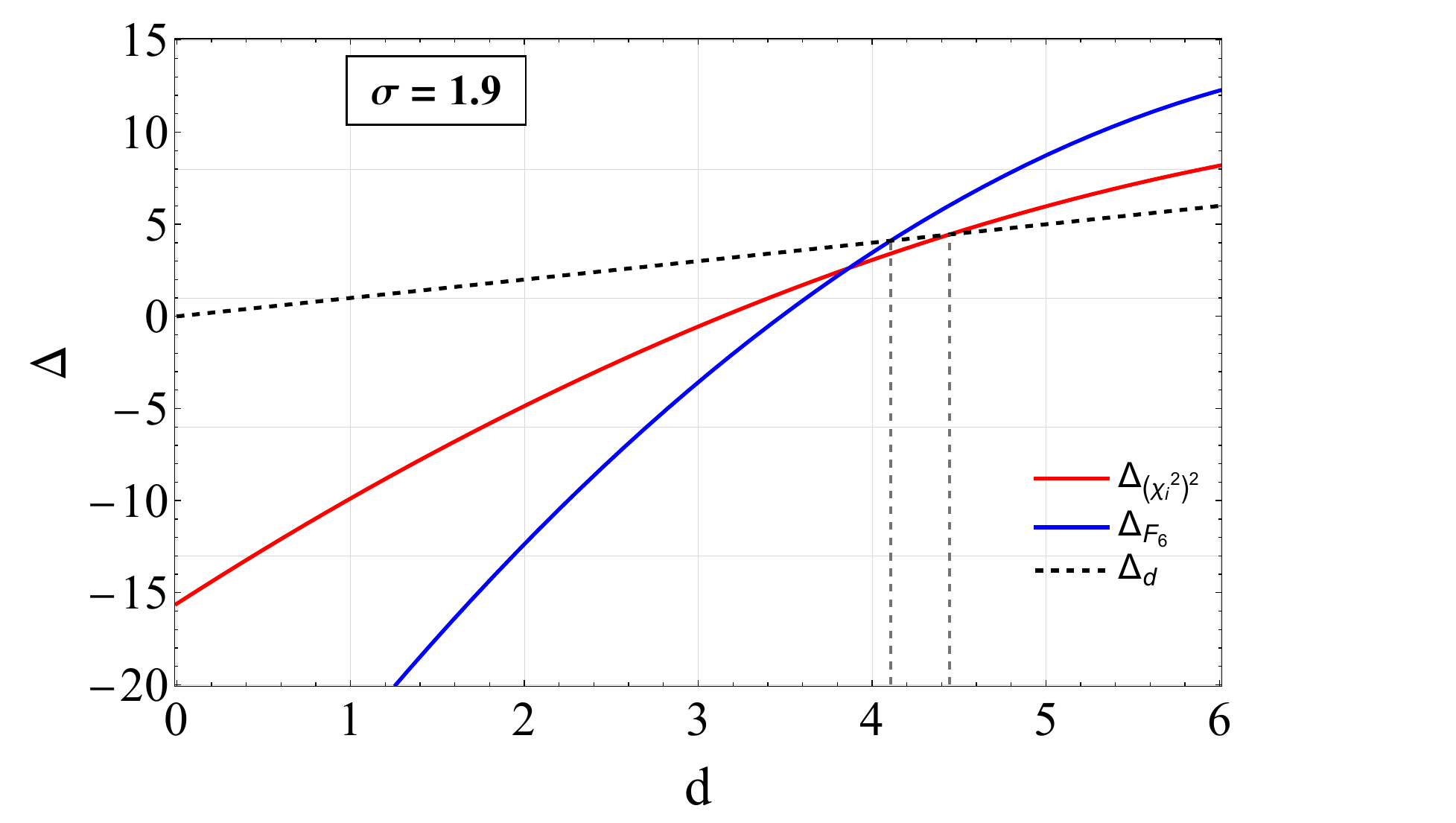}  
   \caption{Scaling dimensions of  $(\chi_i^2)^2$ and $\mathcal{F}_6$ as listed in Table \ref{table:long_range_noise} \ as a function of $d$ for $\s=0.5,1.0,1.5, 1.9$. The vertical grey dotted lines denote the value of $d$ where these operators intersect the $\D=d$ line.}
   \label{fig:leader_longrange_noise}
   \end{figure*}

In this section we discuss the stability of the RG flow of the theory described by the Lagrangian $ L^{(\rho)}_0+ L^{(\rho)}_1$ in \eqref{eqn:action_rho_n} in the limit $n \rightarrow 0$. This is based on the idea already discussed in Sec. \ref{sec:validity}. We have shown that the theory described only by $ L^{(\rho)}_0$ has a non-trivial fixed IR point \eqref{eqn:susy_fp}. Now we will discuss if this RG flow is stable under perturbations generated by $L^{(\rho)}_1$. We include all possible $\mathbb{Z}_2$ symmetric $S_n$ singlet terms in $L^{(\rho)}_1$, even though such terms were absent in the original definition of $L^{(\rho)}_1$.
Let us write the $S_n$ singlet quartic interaction term in \eqref{eqn:long_rangeaction} in terms of the Cardy fields in the limit $n \rightarrow 0$ as
\begin{align}\label{eqn:operators}
    \s_4&=
\bigg[
4\omega\varphi^3
+ 6 \sum_{i=2}^n \chi_i^2 \varphi^2
\bigg]_{\Delta=2d-2\s-2}\nn &+\bigg[4\varphi \sum_{i=2}^n \chi_i^3\bigg]_{\Delta=2d-2\s-1}
+
\bigg[
\sum_{i=2}^n \chi_i^4
- 6\varphi\omega \sum_{i=2}^n \chi_i^2
\bigg]_{\Delta=2d-2\s} \nn
&-
\bigg[
2\omega \sum_{i=2}^n \chi_i^3
\bigg]_{\Delta=2d-2\s+1}
+
\bigg[
\frac{3}{2}\omega^2 \sum_{i=2}^n \chi_i^2
+ \varphi\omega^3
\bigg]_{\Delta=2d-2\s+2},
\end{align}
where the first line in \eqref{eqn:operators} contains the leader operators whereas the next lines contain the followers. The relevant part has been assigned to the $L^{(\rho)}_0$ part of the Lagrangian whereas the irrelevant operators are accommodated in $L^{(\rho)}_1$.  We have to check that $L^{(\rho)}_1$ terms, that are irrelevant at $d_{uc}=2\s+2$ can become relevant for some values of $d, \s$ as we lower the value of $d=d_{uc}-\epsilon$. We list the anomalous dimensions of the leaders up to $\D=3\s+6$ in Table \ref{table:long_range_noise}. We plot these dimensions as a function of $d$ for a fixed $\s$ in Fig. \ref{fig:leader_longrange_noise}. 
\begin{table}[!htbp]
\centering
\renewcommand{\arraystretch}{1.4}
\begin{tabular}{|c|c|c|}
\hline
\textbf{Leaders $\mathcal{O}$}
&

\textbf{IR dimension $\Delta_{\mathcal{O}}$}
\\
\hline

$(\chi_i^2)^2$
&

$2d-2\s-\frac{2}{3\, \s}\epsilon^2+\O(\epsilon^3)$
\\

$\varphi^2(\chi_i^2)^2$
&

$4+3\s+\mathcal{O}(\epsilon^2)$
\\

$\varphi\omega(\chi_i^2)^2$
&

$3d-3\s+\mathcal{O}(\epsilon)$
\\

$(\chi_i^2)^3$
&
$3d-3\s+\mathcal{O}(\epsilon)$
\\
$\mathcal{F}_k$
&
$k(\frac{d-\s}{2})-\frac{k(k-1)}{18\,\s}\epsilon^2+\mathcal{O}(\epsilon^3)$
\\

$\varphi^4(\chi_i^2)^2$
&

$4+4\s+\frac{10}{3}\epsilon+\O(\epsilon^2)$

\\
\hline
\end{tabular}
\caption{Scaling dimensions of 
leader operators up to bare dimension $\Delta=3\s+6$ and the Feldman operators $\mathcal{F}_k$. 
}
\label{table:long_range_noise}
\end{table}
\begin{figure*}[htbp]   
   \includegraphics[width=0.53\textwidth]{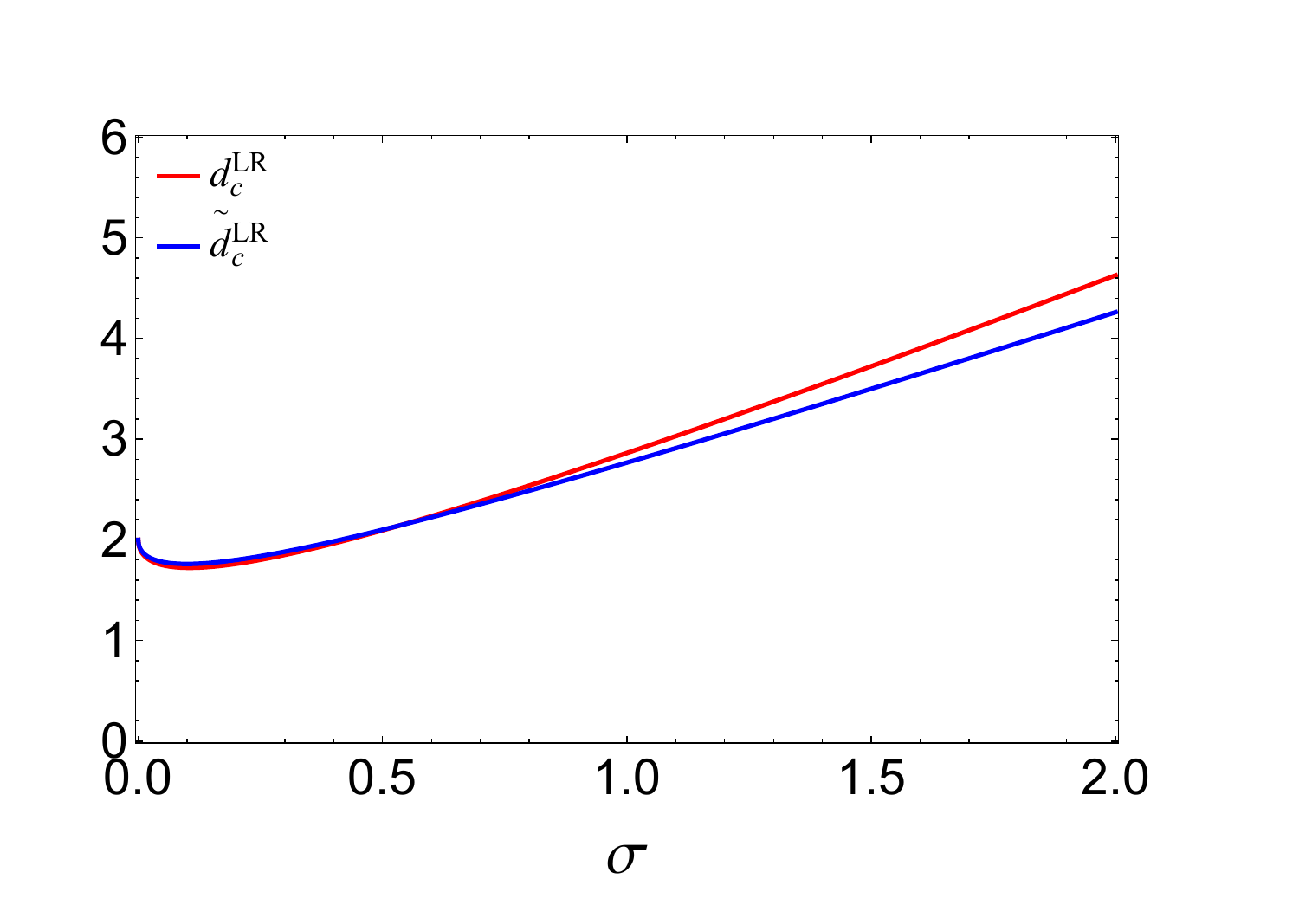}\includegraphics[width=0.53\textwidth]{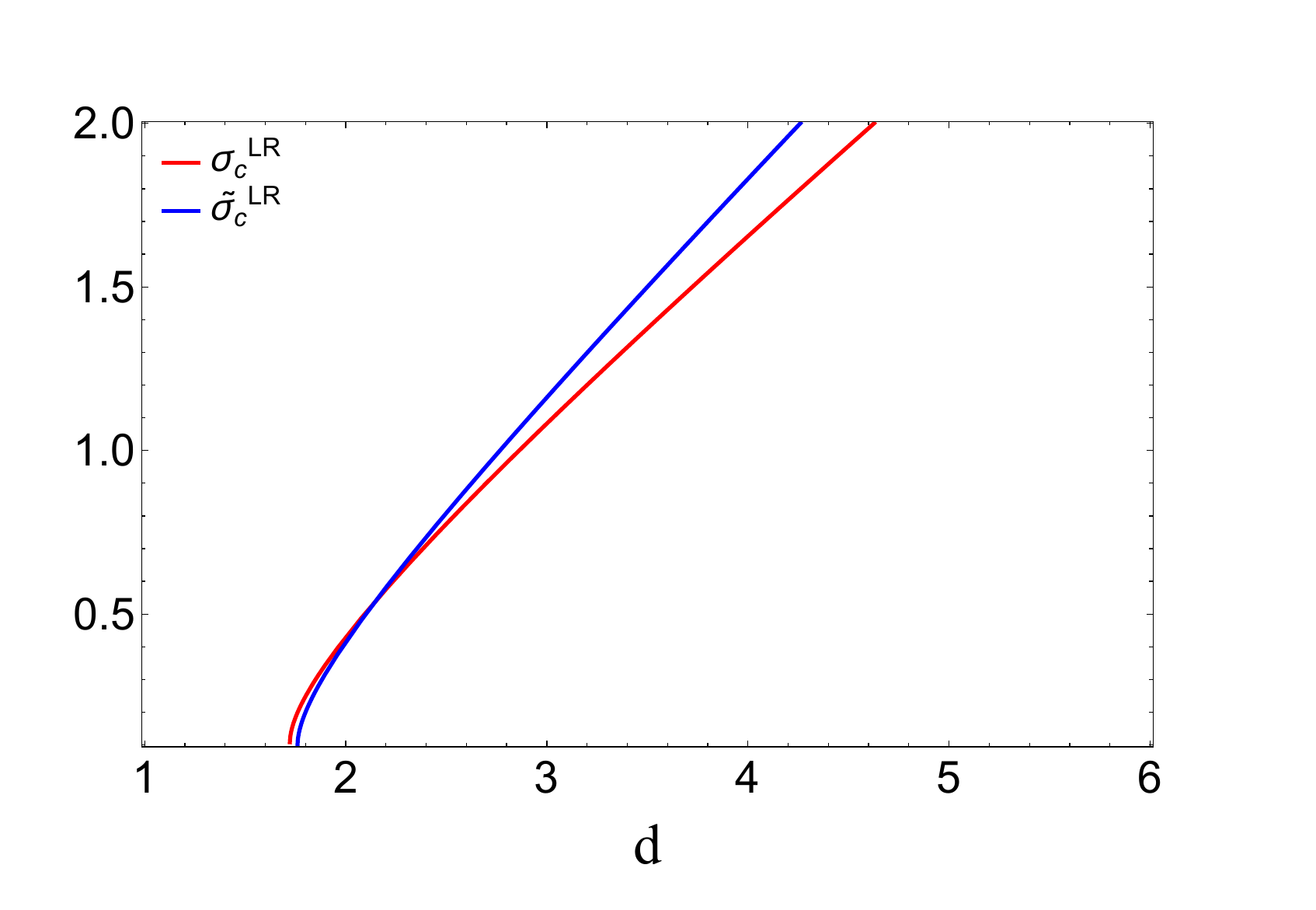}
   \caption{{\it{Left}}: $d_c^{LR}$ and $\tilde{d}_c^{LR}$ as a function of $\s$ given in \eqref{eqn:dc_lrn} for the long range disorder. For $\s=2$ the fixed point becomes unstable below  $d_c=4.63\,$. {\it Right }: $\s_c^{LR}$ and $\tilde{\s}_c^{LR}$ as a function of $d$ given in \eqref{eqn:sc_lrn}. For $d=3$,  $\s_c^{LR}=1.082$.}
\label{fig:longrange_noise_dc_vs_sigma}
\end{figure*}
There are operators that can become relevant as we lower $d$ at some critical dimension. The critical dimension is given by the solutions to the following equations
\begin{align}
    \D_{(\chi_i^2)^2}=d\,,\label{eqn:chi23_lrn}\\
    \D_{\mathcal{F}_6}=d\,\label{eqn:f6_lrn}\,,
\end{align}
which results in
\begin{align}\label{eqn:dc_lrn}
 d^{\text{LR}}_c&= \frac{1}{4} \left(8+11 \sigma -\sqrt{9 \sigma^2 +48\s}\right)\,,\nn
 \tilde d^{\text{LR}}_c&=\frac{13 \sigma }{5}-\frac{2}{5} \sqrt{3\sigma } (\sqrt{2 \sigma +5})+2 \,.
\end{align}
One can also obtain the critical value of $\sigma$ for a fixed $d$ using \eqref{eqn:chi23_lrn} and \eqref{eqn:f6_lrn}
\begin{align}\label{eqn:sc_lrn}
    \s^{\text{LR}}_c&= \frac{1}{28} \left(\sqrt{(9 d^2+96 d-192)}+11 d-16\right)\,,\nn
 \tilde \s^{\text{LR}}_c&=\frac{1}{29} \left(13 d+2 \sqrt{(3 d (2 d+5)-45)}-20\right). \,
\end{align}
\begin{figure}[!htbp]
  \centering
  \includegraphics[width=0.53\textwidth]{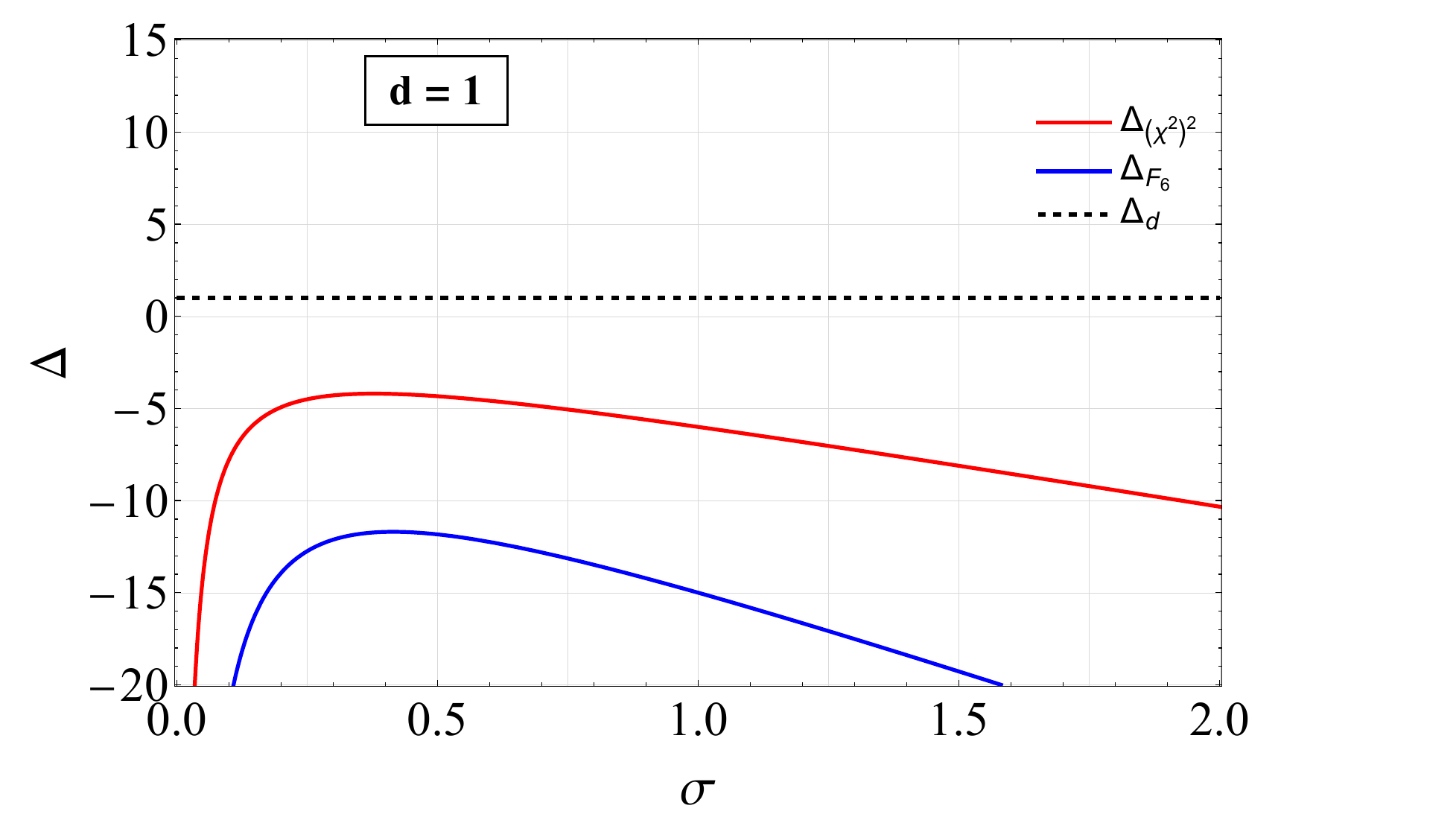}\includegraphics[width=0.53\textwidth]{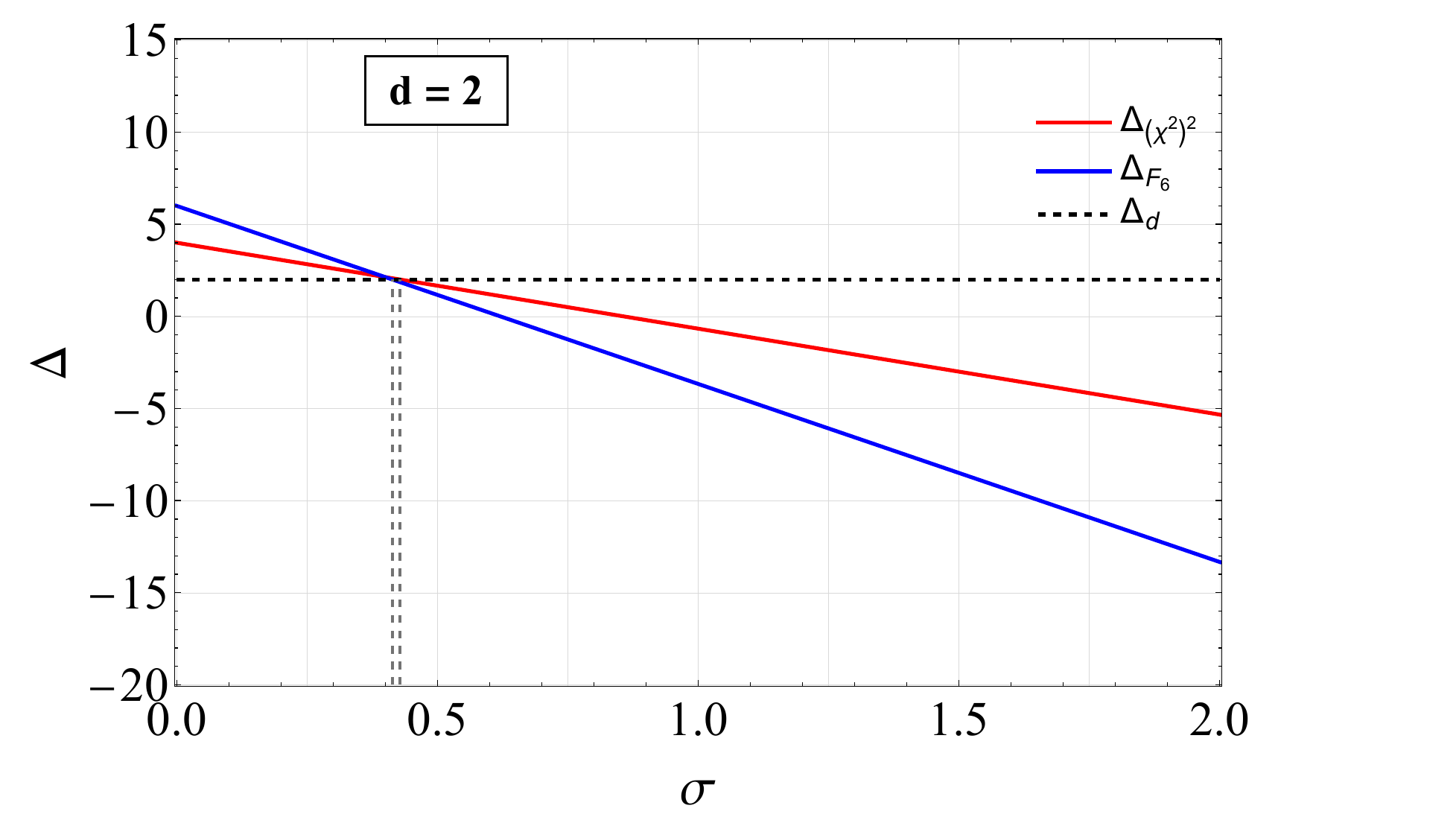}
  \includegraphics[width=0.53\textwidth]{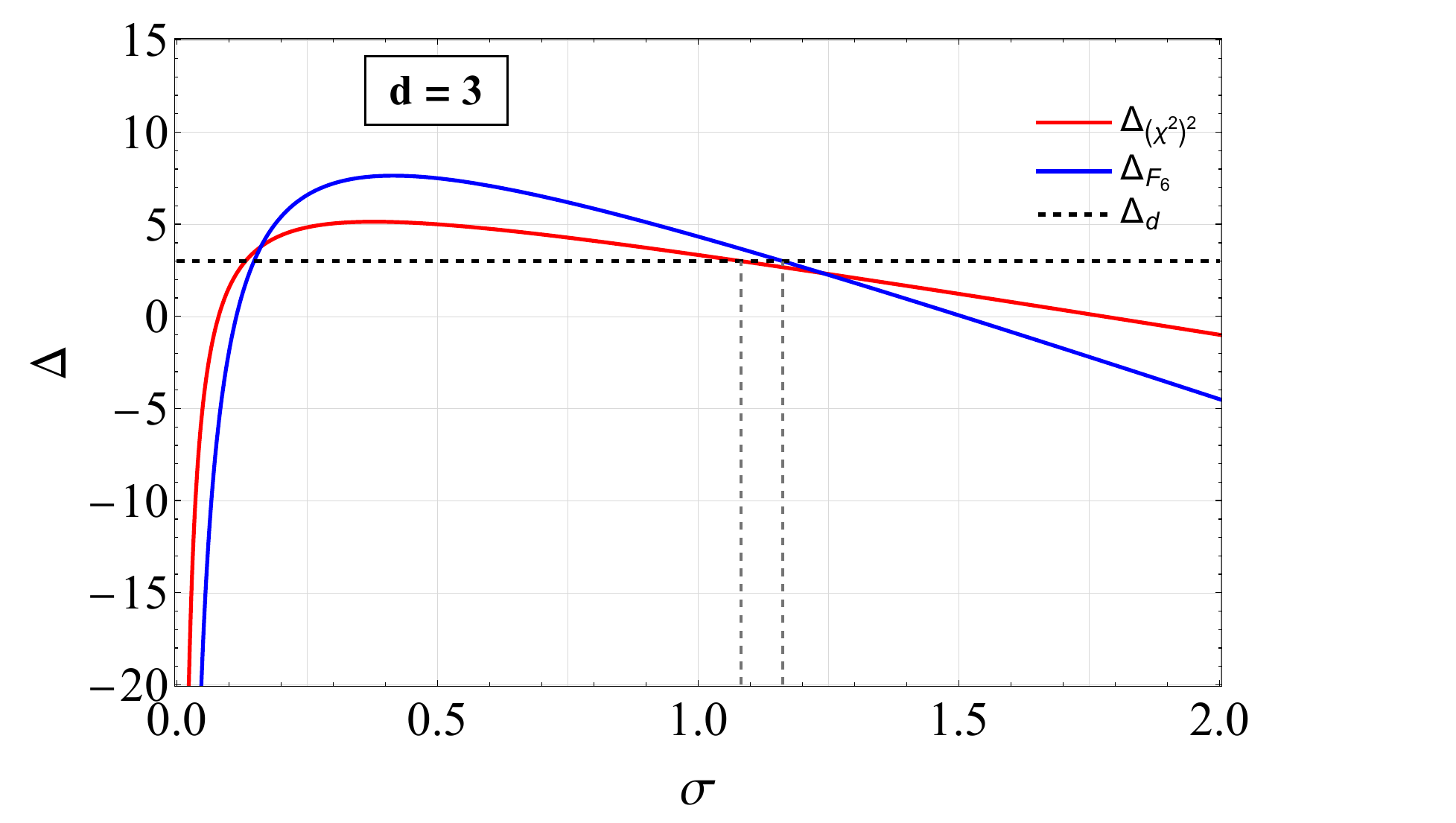}\includegraphics[width=0.53\textwidth]{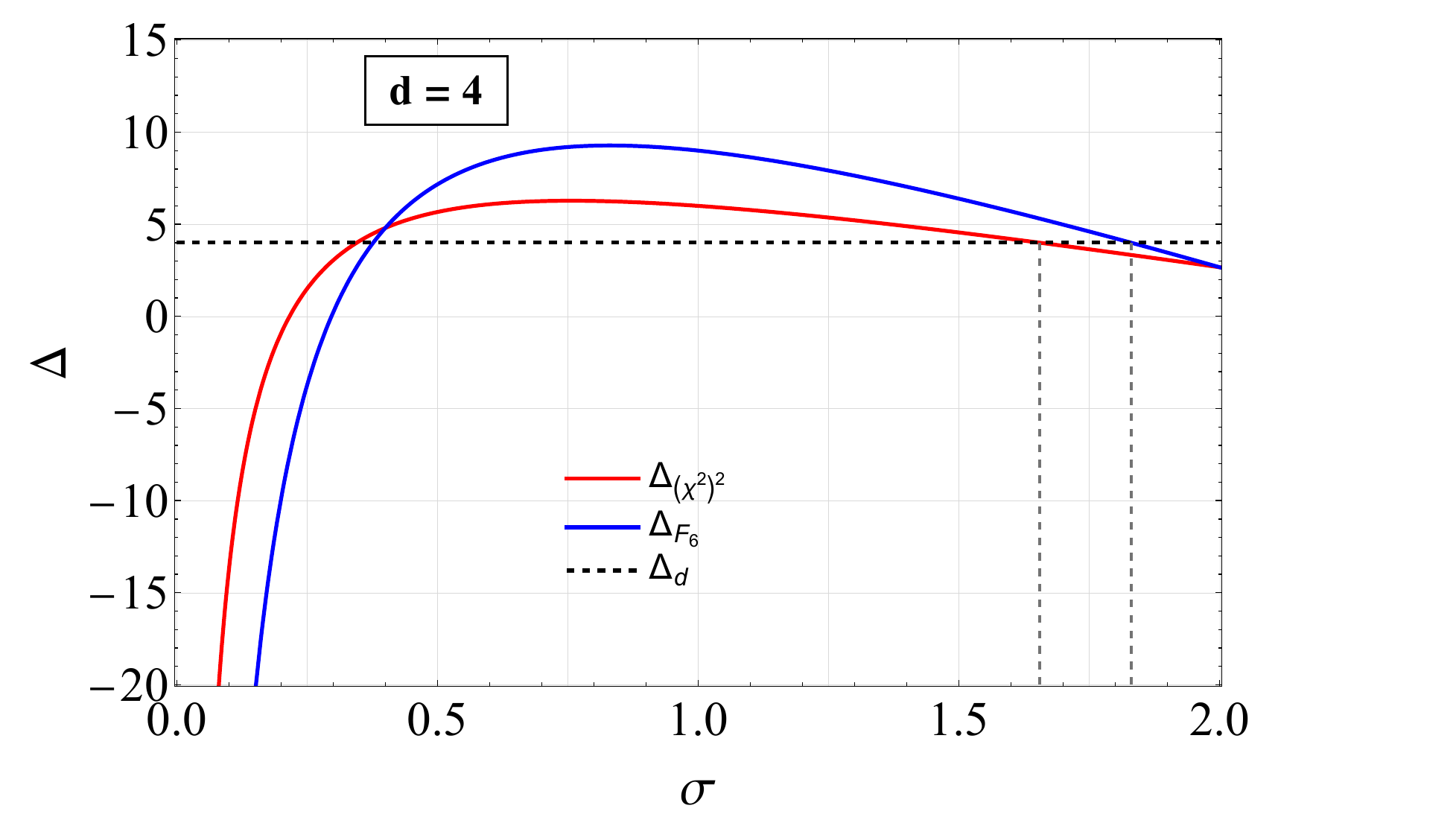}
  \caption{Scaling dimensions of  $(\chi_i^2)^2$ and $\mathcal{F}_6$ as listed in Table \ref{table:long_range_noise} \ as a function of $\s$ for $d=1,2,3,4$. The vertical grey dotted lines denote the value of $\s$ where these operators intersect the $\D=d$ line.}
  \label{fig:leader_lr_noise_plot2}
\end{figure}
This shows that the fixed point \eqref{eqn:susy_fp} becomes unstable at $d<d^{\text{LR}}_c$. As we lower the dimension,  perturbations that were irrelevant at $d>d^{\text{LR}}_c$ become relevant at $d<d^{\text{LR}}_c$. We plot $d^{\text{LR}}_c$  as a function of $\s$ in Fig. \ref{fig:longrange_noise_dc_vs_sigma}. We plot $\D$ as a function of $\s$ for fixed $d$ in Fig. \ref{fig:leader_lr_noise_plot2}. The critical value  $\s^{\text{LR}}_c$ as a function of $d$ is plotted in Fig. \ref{fig:longrange_noise_dc_vs_sigma}. In \cite{Baczyk_2013} the authors use the nonperturbative functional renormalization group (NP-FRG) approach to show that the dimensional reduction breaks down for $\s> 0.71$ at $d=3$. We observe that the dimensional reduction fails for $\s\geq 1.082 $ for $d=3$. This is a perturbative result at $O(\epsilon^2)$ and higher order corrections can improve the value. The operators $\varphi\omega(\chi_i^2)^2$ and $(\chi_i^2)^3$ in Table \ref{table:long_range_noise} have the same bare dimension and one needs to unmix these operators to find the anomalous dimensions. The details of this unmixing method is discussed in Appendix \ref{appendix:mixing}.

\section{Discussions}\label{sec:summary}
 In this work we study the LRIM with disorder using the framework of perturbative RG.  We discuss two variants of this model with a short range correlated disorder and a long range correlated disorder. We use the replica method and Cardy transform to study the critical behavior of both the models. We show that both the theories flow to a non-trivial fixed point under the RG flow. The nature of the disorder determines the infrared fixed point of the theory: long range correlated disorder and short range correlated disorder drive the RG flow to distinct fixed points. In the former case the fixed point admits a supersymmetric description for a particular value of the disorder exponent, whereas in the latter it does not. This highlights the  role of disorder in selecting the critical point \cite{Harris1974, Weinrib1983}.
 We show that the fixed points for both the disorders become unstable as the dimension is lowered below a certain value, which depends on $\s$. This is related to the fact that some irrelevant operators become relevant below this dimension. We compute the correlation functions of composite operators using the Feynman diagrams upto $O(\epsilon^2)$.  It turns out that when the long range disorder  exponent is $\rho=2-\s$, the correlation functions match with those of the pure LRIM upto $O(\epsilon^2)$ in two less dimensions. This is expected because of the dimensional reduction from $d \rightarrow d-2$, which was previously shown using the NP-FRG \cite{Baczyk_2013}. This theory is described by a Parisi-Sourlas CFT. For the short range  disorder, the correlation functions are different at $O(\epsilon^2)$.

There are several interesting directions to pursue in future. One immediate generalisation is to study the RG flow in long range random field $O(N)$ models  as a function of $N, \s$ and $d$. We have discussed the supersymmetric description and the dimensional reduction for the long range disorder. It would be important to understand if there exists a supersymmetric description for the short range disorder as well.  A dimensional reduction from $d \rightarrow d-\s$, based on perturbative computations, has been conjectured in \cite{Grinstein_76} for the LRIM with a short range disorder.  This was shown to fail at second order in perturbation theory \cite{A_P_Young_1977}.   
Understanding these theories non perturbatively using the framework of conformal field theory would be important. Moreover, it would be interesting to see if there exists a supersymmetric field theory associated to this. These questions will be addressed in an upcoming work \cite{Dey_Dhar_Kaviraj}. 

Since the long range kinetic term is a fractional Laplacian, the fractional calculus methods recently used to obtain exact conformal blocks in three dimensions \cite{Song:2023sgv} may also prove useful in this setting.  
Numerical simulations would provide an independent test of these predictions, in particular the value of $d, \s$ at which dimensional reduction holds.

The LRIM can be realised as a defect theory in an auxiliary higher dimensional space  as shown in \cite{Paulos:2015jfa}. It would be interesting to understand the dimensional reduction from the defect perspective. The recent study of Parisi--Sourlas supersymmetry in the presence of defects \cite{Ghosh:2025lzb} could provide a framework to understand the dimensional reduction relevant to LRRFIM. We hope to address these questions in future.

\acknowledgments{We thank Urna Basu and Apratim Kaviraj for useful discussions. We also thank Apratim Kaviraj for comments on the draft. PD is supported by ANRF Early Career Research Grant ANRF/ECRG/2024/000247/PMS. 
}

\appendix
\section{Anomalous dimensions}\label{sec:anm_dim}
In this appendix we give the details of the Feynman diagram computations for the anomalous dimensions.

\subsection*{\underline{Anomalous dimension of $\vf^n$}:}
Here we compute the corrections to the correlator $\la\vf^n\vf(p_1)\vf(p_2)\cdots\vf(p_n)\ra$ upto two loops which results in
\eqref{eqn:zphin}.
\tikzfeynmanset{warn luatex=false}
\makeatletter
\def\tikzfeynman@luatex@required@path{}
\def\tikzfeynman@luatex@required@key{}
\makeatother

\tikzfeynmanset{
  phph/.style={plain},
  phom/.style={draw=none,
    postaction={decorate,decoration={markings,
      mark=between positions 0 and 0.5 step 0.25pt with {\draw (0,0) -- (0.3pt,0);},
      mark=between positions 0.5 and 0.97 step 3.6pt with {\draw (0,0) -- (2pt,0);}}}},
  chch/.style={photon},
}
\newcommand{\oplegs}[1]{
  \vertex (l1) at (-0.9, 0.45);
  \vertex (l2) at (-0.9,-0.45);
  \node at (-1.25,0) {\scriptsize $#1$};
}
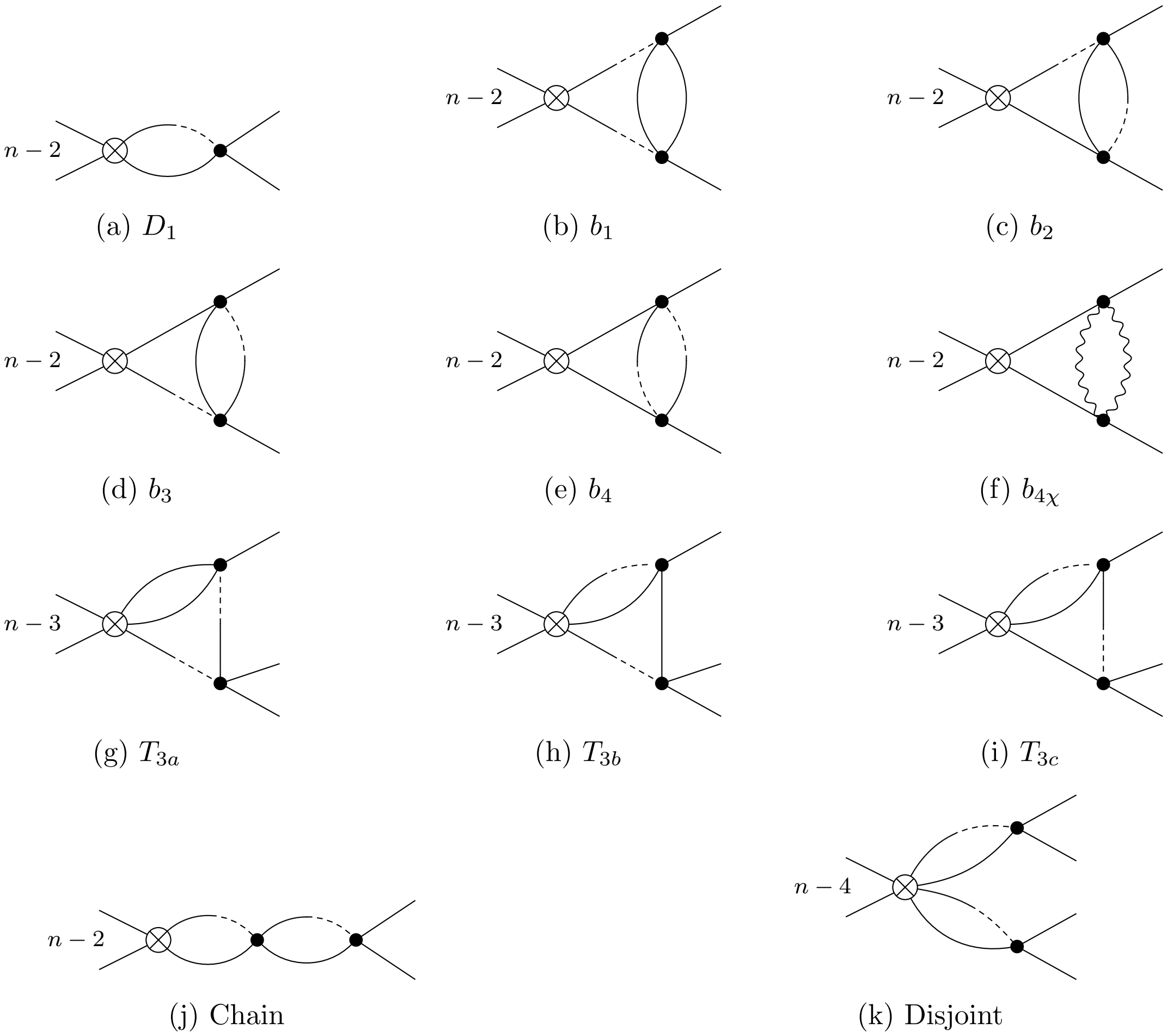
\begin{figure}[H]
\centering
\begin{subfigure}[t]{0.31\textwidth}\centering
\begin{tikzpicture}[scale=0.8]
\begin{feynman}
  \vertex[crossed dot] (o) at (0,0) {};
  \oplegs{n-2}
  \vertex[dot] (v) at (1.6,0) {};
  \vertex (e1) at (2.5, 0.6); \vertex (e2) at (2.5,-0.6);
  \diagram*{
    (l1) -- (o), (l2) -- (o),
    (o) -- [phom, bend left=45] (v),
    (o) -- [phph, bend right=45] (v),
    (v) -- (e1), (v) -- (e2),
  };
\end{feynman}
\end{tikzpicture}
\caption{$D_1$}\label{dig:D1}
\end{subfigure}\hfill
\begin{subfigure}[t]{0.31\textwidth}\centering
\begin{tikzpicture}[scale=0.8]
\begin{feynman}
  \vertex[crossed dot] (o) at (0,0) {};
  \oplegs{n-2}
  \vertex[dot] (v1) at (1.6, 0.9) {};
  \vertex[dot] (v2) at (1.6,-0.9) {};
  \vertex (e1) at (2.5, 1.4); \vertex (e2) at (2.5,-1.4);
  \diagram*{
    (l1) -- (o), (l2) -- (o),
    (o) -- [phom] (v1),
    (o) -- [phom] (v2),
    (v1) -- [phph, bend left=40] (v2),
    (v1) -- [phph, bend right=40] (v2),
    (v1) -- (e1), (v2) -- (e2),
  };
\end{feynman}
\end{tikzpicture}
\caption{$b_1$}\label{dig:b1}
\end{subfigure}\hfill
\begin{subfigure}[t]{0.31\textwidth}\centering
\begin{tikzpicture}[scale=0.8]
\begin{feynman}
  \vertex[crossed dot] (o) at (0,0) {};
  \oplegs{n-2}
  \vertex[dot] (v1) at (1.6, 0.9) {};
  \vertex[dot] (v2) at (1.6,-0.9) {};
  \vertex (e1) at (2.5, 1.4); \vertex (e2) at (2.5,-1.4);
  \diagram*{
    (l1) -- (o), (l2) -- (o),
    (o) -- [phom] (v1),
    (o) -- [phph] (v2),
    (v1) -- [phom, bend left=40] (v2),
    (v1) -- [phph, bend right=40] (v2),
    (v1) -- (e1), (v2) -- (e2),
  };
\end{feynman}
\end{tikzpicture}
\caption{$b_2$}
\end{subfigure}

\vspace{0.6em}
\begin{subfigure}[t]{0.31\textwidth}\centering
\begin{tikzpicture}[scale=0.8]
\begin{feynman}
  \vertex[crossed dot] (o) at (0,0) {};
  \oplegs{n-2}
  \vertex[dot] (v1) at (1.6, 0.9) {};
  \vertex[dot] (v2) at (1.6,-0.9) {};
  \vertex (e1) at (2.5, 1.4); \vertex (e2) at (2.5,-1.4);
  \diagram*{
    (l1) -- (o), (l2) -- (o),
    (o) -- [phph] (v1),
    (o) -- [phom] (v2),
    (v2) -- [phom, bend right=40] (v1),
    (v1) -- [phph, bend right=40] (v2),
    (v1) -- (e1), (v2) -- (e2),
  };
\end{feynman}
\end{tikzpicture}
\caption{$b_3$}
\end{subfigure}\hfill
\begin{subfigure}[t]{0.31\textwidth}\centering
\begin{tikzpicture}[scale=0.8]
\begin{feynman}
  \vertex[crossed dot] (o) at (0,0) {};
  \oplegs{n-2}
  \vertex[dot] (v1) at (1.6, 0.9) {};
  \vertex[dot] (v2) at (1.6,-0.9) {};
  \vertex (e1) at (2.5, 1.4); \vertex (e2) at (2.5,-1.4);
  \diagram*{
    (l1) -- (o), (l2) -- (o),
    (o) -- [phph] (v1),
    (o) -- [phph] (v2),
    (v2) -- [phom, bend right=40] (v1),
    (v1) -- [phom, bend right=40] (v2),
    (v1) -- (e1), (v2) -- (e2),
  };
\end{feynman}
\end{tikzpicture}
\caption{$b_4$}
\end{subfigure}\hfill
\begin{subfigure}[t]{0.31\textwidth}\centering
\begin{tikzpicture}[scale=0.8]
\begin{feynman}
  \vertex[crossed dot] (o) at (0,0) {};
  \oplegs{n-2}
  \vertex[dot] (v1) at (1.6, 0.9) {};
  \vertex[dot] (v2) at (1.6,-0.9) {};
  \vertex (e1) at (2.5, 1.4); \vertex (e2) at (2.5,-1.4);
  \diagram*{
    (l1) -- (o), (l2) -- (o),
    (o) -- [phph] (v1),
    (o) -- [phph] (v2),
    (v1) -- [chch, bend left=40] (v2),
    (v1) -- [chch, bend right=40] (v2),
    (v1) -- (e1), (v2) -- (e2),
  };
\end{feynman}
\end{tikzpicture}
\caption{$b_{4\chi}$}
\end{subfigure}

\vspace{0.6em}
\begin{subfigure}[t]{0.31\textwidth}\centering
\begin{tikzpicture}[scale=0.8]
\begin{feynman}
  \vertex[crossed dot] (o) at (0,0) {};
  \oplegs{n-3}
  \vertex[dot] (v1) at (1.6, 0.9) {};
  \vertex[dot] (v2) at (1.6,-0.9) {};
  \vertex (e1) at (2.5, 1.4);
  \vertex (e2) at (2.5,-0.6); \vertex (e3) at (2.5,-1.4);
  \diagram*{
    (l1) -- (o), (l2) -- (o),
    (o) -- [phph, bend left=30] (v1),
    (o) -- [phph, bend right=30] (v1),
    (o) -- [phom] (v2),
    (v2) -- [phom] (v1),
    (v1) -- (e1), (v2) -- (e2), (v2) -- (e3),
  };
\end{feynman}
\end{tikzpicture}
\caption{$T_{3a}$}\label{dig:T3a}
\end{subfigure}\hfill
\begin{subfigure}[t]{0.31\textwidth}\centering
\begin{tikzpicture}[scale=0.8]
\begin{feynman}
  \vertex[crossed dot] (o) at (0,0) {};
  \oplegs{n-3}
  \vertex[dot] (v1) at (1.6, 0.9) {};
  \vertex[dot] (v2) at (1.6,-0.9) {};
  \vertex (e1) at (2.5, 1.4);
  \vertex (e2) at (2.5,-0.6); \vertex (e3) at (2.5,-1.4);
  \diagram*{
    (l1) -- (o), (l2) -- (o),
    (o) -- [phom, bend left=30] (v1),
    (o) -- [phph, bend right=30] (v1),
    (o) -- [phom] (v2),
    (v1) -- [phph] (v2),
    (v1) -- (e1), (v2) -- (e2), (v2) -- (e3),
  };
\end{feynman}
\end{tikzpicture}
\caption{$T_{3b}$}
\end{subfigure}\hfill
\begin{subfigure}[t]{0.31\textwidth}\centering
\begin{tikzpicture}[scale=0.8]
\begin{feynman}
  \vertex[crossed dot] (o) at (0,0) {};
  \oplegs{n-3}
  \vertex[dot] (v1) at (1.6, 0.9) {};
  \vertex[dot] (v2) at (1.6,-0.9) {};
  \vertex (e1) at (2.5, 1.4);
  \vertex (e2) at (2.5,-0.6); \vertex (e3) at (2.5,-1.4);
  \diagram*{
    (l1) -- (o), (l2) -- (o),
    (o) -- [phom, bend left=30] (v1),
    (o) -- [phph, bend right=30] (v1),
    (o) -- [phph] (v2),
    (v1) -- [phom] (v2),
    (v1) -- (e1), (v2) -- (e2), (v2) -- (e3),
  };
\end{feynman}
\end{tikzpicture}
\caption{$T_{3c}$}
\end{subfigure}

\vspace{0.6em}
\begin{subfigure}[t]{0.45\textwidth}\centering
\begin{tikzpicture}[scale=0.8]
\begin{feynman}
  \vertex[crossed dot] (o) at (0,0) {};
  \oplegs{n-2}
  \vertex[dot] (v1) at (1.5,0) {};
  \vertex[dot] (v2) at (3.0,0) {};
  \vertex (e1) at (3.9, 0.6); \vertex (e2) at (3.9,-0.6);
  \diagram*{
    (l1) -- (o), (l2) -- (o),
    (o) -- [phom, bend left=45] (v1),
    (o) -- [phph, bend right=45] (v1),
    (v1) -- [phom, bend left=45] (v2),
    (v1) -- [phph, bend right=45] (v2),
    (v2) -- (e1), (v2) -- (e2),
  };
\end{feynman}
\end{tikzpicture}
\caption{Chain}\label{dig:chain}
\end{subfigure}\hfill
\begin{subfigure}[t]{0.45\textwidth}\centering
\begin{tikzpicture}[scale=0.8]
\begin{feynman}
  \vertex[crossed dot] (o) at (0,0) {};
  \oplegs{n-4}
  \vertex[dot] (v1) at (1.7, 0.9) {};
  \vertex[dot] (v2) at (1.7,-0.9) {};
  \vertex (e1) at (2.6, 1.4); \vertex (e2) at (2.6, 0.4);
  \vertex (e3) at (2.6,-0.4); \vertex (e4) at (2.6,-1.4);
  \diagram*{
    (l1) -- (o), (l2) -- (o),
    (o) -- [phom, bend left=35] (v1),
    (o) -- [phph, bend right=20] (v1),
    (o) -- [phom, bend left=20] (v2),
    (o) -- [phph, bend right=35] (v2),
    (v1) -- (e1), (v1) -- (e2), (v2) -- (e3), (v2) -- (e4),
  };
\end{feynman}
\end{tikzpicture}
\caption{Disjoint}\label{dig:disjoint}
\end{subfigure}
\caption{Feynman diagrams contributing to the renormalisation of $\varphi^n$ in \eqref{eqn:zphin} up to two loops. The cross denotes the operator $\varphi^n$.} 
\label{fig:Zn-delta}
\end{figure}
\subsection*{\underline{Anomalous dimension of Feldman operators}:}
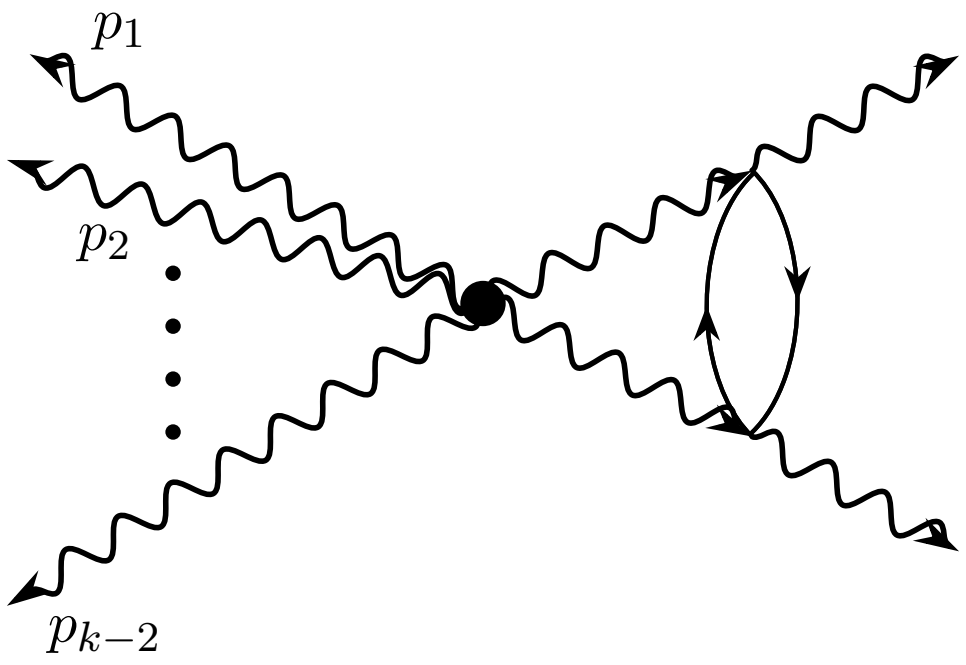
\begin{figure}[htbp]
    \centering
        
\usetikzlibrary{decorations.pathmorphing, arrows.meta}

\begin{tikzpicture}[
    line width=1.05pt,
    line cap=round,
    line join=round,
    >={Stealth[length=3mm,width=1.7mm]}
]

 \tikzset{
    propagator/.style={->,
        decorate,
        decoration={
            snake,
            amplitude=1.05mm,
            segment length=4.1mm
        }
    },
}

\draw[propagator] (0,0) -- (-3.0,1.65);
\node at (-2.4,1.8) {$p_1$};
\draw[propagator] (0,0) -- (-3.15,0.95);
\node at (-2.5,0.4) {$p_2$};
\draw[propagator] (0,0) -- (-3.15,-2.0);
\node at (-2.5,-2.2) {$p_{k-2}$};

\draw[propagator] (0,0) -- (1.78,0.88);
\draw[propagator] (1.78,0.88) -- (3.15,1.64);
\draw[propagator] (0,0) -- (1.78,-0.88);
\draw[propagator] (1.78,-0.88) -- (3.15,-1.64);

\foreach \y in {0.20,-0.15,-0.50,-0.85}
    \fill (-2.05,\y) circle (1.45pt);

\fill (0,0) circle (0.15);

\draw[thick] (1.78,0.88) arc (60:-60:0.6 and 1);
\draw[thick] (1.78,-0.88) arc (240:120:0.6 and 1);
   \draw[
    thick,
    postaction={decorate},
    decoration={
        markings,
        mark=at position 0.5 with {\arrow{Stealth}}
    }
] (1.78,0.88) arc (60:-60:0.6 and 1);

 \draw[
    thick,
    postaction={decorate},
    decoration={
        markings,
        mark=at position 0.5 with {\arrow{Stealth}}
    }
] (1.78,-0.88) arc (240:120:0.6 and 1);
\end{tikzpicture}
    \caption{Two loop diagram correcting the correlator $\left\langle (\mathcal{F}_k)(p=0)\chi_{i_1}(p_1)\cdots\chi_{i_k}(p_k)\right\rangle$ }
    \label{fig:placeholder}
\end{figure}
 
We begin with the Feldman operator $\mathcal{F}_k$ listed in Table \ref{table:leader_delta_noise}.  It receives no correction at one loop and the first non-trivial correction is at two loops. In order to renormalise the operator $\mathcal{F}_k$ at two loops, we consider the correlator $\la(\mathcal{F}_k)(p=0)\chi_{i_1}(p_1)\chi_{i_2}(p_2)...\chi_{i_k}(p_k)\ra$. The two-loop amputated correlator is given by the tree-level correlator times the correction 
\begin{align}
 & \la(\mathcal{F}_k)(p=0)\chi_{i_1}(p_1)\chi_{i_2}(p_2)...\chi_{i_k}(p_k)\ra\nn &=  \bigg(Z_k^{-1}+\frac{k(k-1)}{4} I_{\mathcal{F}_k}\bigg) \la(\mathcal{F}_k)(p=0)\chi_{i_1}(p_1)\chi_{i_2}(p_2)...\chi_{i_k}(p_k)\ra_0\,,
\end{align}
where $Z_k$ is the renormalisation constant and 
\begin{align}
    I_{\mathcal{F}_k}&=\frac{\lambda^2H^2}{(2\pi)^{2d}}\int d^dl \, d^dq \,\frac{1}{(l)^{2\s}(q)^{\s}(l+q-p_1)^{2\s}(p_3+p_4+q)^{\s}} \nn
   & =\frac{H^2\,\lambda^2\,8^{1-d}\,\pi^{\frac{3}{2}-d}}{\G\big(\frac{d}{2}\big)\G^3\big(\frac{d+3}{6}\big)\epsilon}+\O(\epsilon^0)\,.
\end{align}
Demanding the renormalised operator is free of poles as $\epsilon\rightarrow0$ gives the  renormalisation constant 
\begin{align}
    Z_k^{-1}&=1-\frac{k(k-1)}{4}\bigg[I_{\mathcal{F}_k}\bigg]_{{1}/{\epsilon}}\,\nn
    \Rightarrow
    Z_k &=1+\frac{k(k-1)}{4}\frac{H^2\,\lambda^2\,8^{1-d}\,\pi^{\frac{3}{2}-d}}{\G\big(\frac{d}{2}\big)\G^3\big(\frac{d+3}{6}\big)\epsilon}\,.
\end{align}
This results in  the following anomalous dimension  of $\mathcal{F}_k$
\begin{align}
    \g_{\mathcal{F}_k}=-\frac{k(k-1)}{18}\frac{2^{1-d}\pi^{\frac{3}{2}}\G(d/2)}{\G^3(\frac{d+3}{6})}\epsilon^2+\O(\epsilon^3)\,.
\end{align}
Since $\mathcal{F}_4\equiv (\chi_i^2)^2$ 
\begin{align}
    \g_{(\chi_i^2)^2} &=-\frac{2^{2-d}\,\pi^{\frac{3}{2}}\G(d/2)}{3\,\G^3\big(\frac{d+3}{6}\big)}\epsilon^2+\O(\epsilon^3)\,.
\end{align}

Next we calculate the anomalous dimension of $\vf^2(\chi_i^2)^2$ using the OPE. The relevant OPE's for this computation are given by
\begin{align}
\varphi^2(\chi_i^2)^2(x) \times \chi_j^2\varphi^2(0)
&\sim 32
\langle \varphi(x)\varphi(0)\rangle_0
\langle \chi_i(x)\chi_j(0)\rangle_0
\varphi^2(\chi_k^2)\chi_i\chi_j(0)
+ \cdots
\\[6pt]
\varphi^2(\chi_i^2)^2(x) \times \omega\varphi^3(0)
&\sim 6
\langle \varphi(x)\varphi(0)\rangle_0
\langle \varphi(x)\omega(0)\rangle_0
\varphi^2(\chi_i^2)^2(0)
+ \cdots
\end{align}
Integrating over the point $x$ in the rhs, we obtain the following anomalous dimension 
\begin{align}
    \g_{\varphi^2(\chi_i^2)^2}=3\epsilon+\O(\epsilon^2)\,. 
\end{align}

\textbf{\underline{Anomalous dimensions for long range disorder}:}~\\
Similarly, we can derive the anomalous dimensions given in Table \ref{table:long_range_noise}. The renormalisation constant $Z_k$ in this case is given by 
\begin{align}
    Z_k &=1+\frac{k(k-1)}{4}\frac{H^2\,\lambda^2\,2^{3-2d}\,\pi^{-d}\,}{(d-2)\,\G(\frac{d}{2})^2\,\epsilon}\,.
\end{align}
This results in  the following anomalous dimension  of $\mathcal{F}_k$
\begin{align}
    \g_{\mathcal{F}_k}=-\frac{k(k-1)}{9\,(d-2)}\epsilon^2+\O(\epsilon^3)\,
    \end{align}
\section{Renormalization constants}\label{appendix:zphi}
This appendix gives the computation of the renormalisation constants \eqref{eq:zphi_srn} and \eqref{eqn:zlambda}.
\subsection*{\underline{Renormalization of $\vf$ and $\o$}:}
\begin{figure}[htbp]
\centering
\begin{tikzpicture}[baseline=(a)]
  \begin{feynman}
    \vertex (i) at (-1.8, 0);
    \vertex [dot] (a) at ( 0.0, 0) {};
    \vertex (m) at ( 1.2, 0);
    \vertex [dot] (b) at ( 2.4, 0) {};
    \vertex (c) at ( 3.3, 0);
    \vertex (o) at ( 4.2, 0);

    \diagram* {
      (i) -- [fermion] (a),                 
      (a) -- [fermion, half left] (b),      
      (b) -- [fermion, half left] (a),      
      (a) -- [scalar] (m),                  
      (m) -- [junction start] (b),          
      (b) -- [scalar] (c),                  
      (c) -- [junction start] (o),          
    };
  \end{feynman}
\end{tikzpicture}
\hspace{1.5cm}
\begin{tikzpicture}[baseline=(a)]
  \begin{feynman}
    \vertex (i) at (-1.8, 0);
    \vertex (d) at (-0.9, 0);
    \vertex [dot] (a) at ( 0.0, 0) {};
    \vertex [dot] (b) at ( 2.4, 0) {};
    \vertex (c) at ( 3.3, 0);
    \vertex (o) at ( 4.2, 0);

    \diagram* {
      (i) -- [junction end] (d),            
      (d) -- [scalar] (a),                  
      (a) -- [fermion, half left] (b),      
      (b) -- [fermion, half left] (a),      
      (a) -- [fermion] (b),                 
      (b) -- [scalar] (c),                  
      (c) -- [junction start] (o),          
    };
  \end{feynman}
\end{tikzpicture}
\caption{Two loop corrections to $\langle \varphi(p)\varphi(-p)\rangle$.}
\label{fig:wavenorm}
\end{figure}
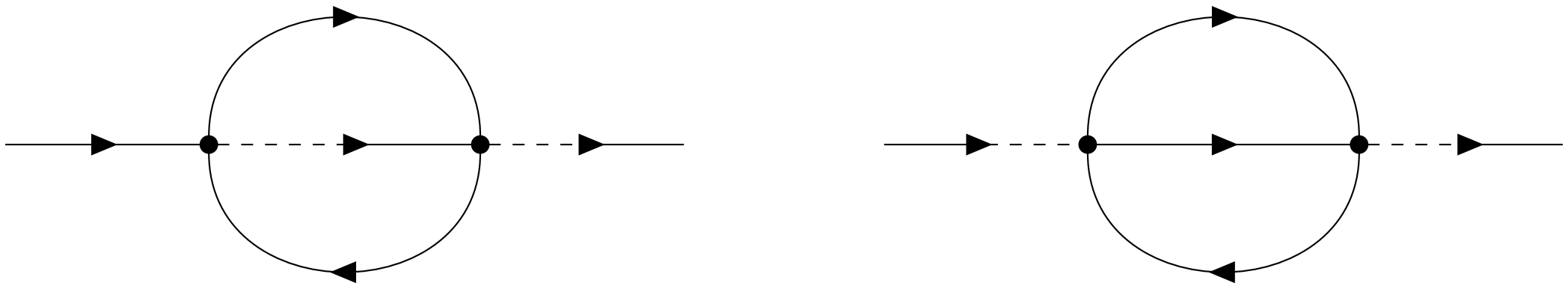

Let us compute the renormalisation constant \eqref{eq:zphi_srn}.  
The kernel we get from the action \eqref{eqn:ell0} has the matrix form
\begin{align}
    \mathcal{K}=\begin{pmatrix} 0 & p^\s \\ p^\s & -H \end{pmatrix}\,.
\end{align}
The propagators can be found after inverting this kernel. These correlators will be corrected by the $1$PI self-energy corrections. The corrected kernel has the form
\begin{align}
    \mathcal{K}_{corrected}=\begin{pmatrix} -\Sigma_{\vf\vf} & p^\s-\Sigma_{\vf\o} \\ p^\s-\Sigma_{\o\vf} & -(H+\Sigma_{\o\o}) \end{pmatrix}\,,
\end{align}
where $\Sigma_{\vf\vf}$ is the $1$PI amputated correction to the correlator $\la\o\o\ra$, which is zero because the diagram contributions cancel. Inverting the corrected kernel, we get, 
\begin{align}
    \la\vf\vf\ra=\frac{H+\Sigma_{\o\o}}{(p^\s-\Sigma_{\vf\o})^2},\, \quad\la\vf\o\ra=\frac{1}{p^\s-\Sigma_{\vf\o}},\,\quad \la\o\o\ra=0\,.
\end{align}
The $\la\vf\vf\ra$ correlator is corrected by the two sunset diagrams: $\Sigma_{\vf\o}$ and $\Sigma_{\o\o}$, shown in Fig. \ref{fig:wavenorm}.
\tikzfeynmanset{
  junction start/.style={plain, with arrow=0.08},
  junction end/.style={plain, with arrow=0.92},
  every dot/.style={draw=black, fill=black, circle, minimum size=1.2mm, inner sep=0pt},
}

The diagram on the left has the following form
\begin{align}
   \Sigma_{\vf\o}& = \frac{\lambda^2\,H^2}{2(2\pi)^d} \int d^dk\, d^dl \frac{1}{(l+k+p)^{2\s}\,l^\s\,k^{2\s}}\nn
   &=\frac{\lambda^2H^2}{2}\frac{(4 \pi )^{\epsilon -3 \sigma } p^{\sigma -2 \epsilon } \Gamma \left(\epsilon -\frac{\sigma }{2}\right) \Gamma \left(\frac{\sigma -\epsilon }{2}\right)^2 \Gamma \left(\sigma -\frac{\epsilon }{2}\right)}{\Gamma \left(\frac{\sigma }{2}\right) \Gamma (\sigma )^2 \Gamma \left(2 \sigma -\frac{3 \epsilon }{2}\right)}\,.
\end{align}
This integral has no pole when $0 < \sigma < 2$, but diverges only when $\sigma=2k$, where $k$ is an integer. The divergent part is given by
\begin{align}
    \Sigma_{\vf\o}\bigg|_{\s=2k}=\frac{(-1)^k (4 \pi )^{-6 k} p^{2 k} \Gamma (k)}{\epsilon  \,k!\, \Gamma (2 k)\, \Gamma (4 k)}+\O\left(\epsilon ^0\right)\,.
\end{align} 
For $0<\s<2$, the divergent part comes from the right diagram of Fig.\ref{fig:wavenorm} and has the form
\begin{align}
    \Sigma_{\o\o}= \frac{N_\s}{24\epsilon}H^2\lambda^2 A_{(0)}^2+\O(\epsilon^0).
\end{align}
where $N_\s$ is given in \eqref{eqn:const}. 
 Demanding finiteness of $\la\vf\vf\ra$  as $\epsilon \rightarrow 0 $ results in the following renormalisation constant
\begin{align}\label{eq:wavenorm}
    Z_\vf=Z^{-1}_\o=1+\frac{N_\s}{48\epsilon}{H^2\lambda^2 A_{(0)}^2} +\O(\lambda^3)\,,
\end{align}
which gives \eqref{eq:zphi_srn}. 

\subsection*{\underline{Renormalization of $\lambda$}:}
\begin{figure}[htbp]
\centering
\begin{subfigure}[b]{0.31\textwidth}\centering
\begin{tikzpicture}[scale=0.8]
\begin{feynman}
  \vertex[dot] (x) at (0,0) {};
  \vertex[dot] (y) at (1.6,0) {};
  \vertex (f1) at (-0.9,-0.9);
  \vertex (f2) at (-0.9, 0.9);
  \vertex (f3) at (2.5, 0.9);
  \vertex (f4) at (2.5,-0.9);
  \diagram*{
    (f2) -- (x), (f1) -- (x),
    (y) -- [extom] (f3), (y) -- (f4),
    (x) -- [phph, half left] (y),
    (y) -- [phom, half left] (x),
  };
\end{feynman}
\end{tikzpicture}
\caption{}
\end{subfigure}\hfill
\begin{subfigure}[b]{0.31\textwidth}\centering
\begin{tikzpicture}[scale=0.8]
\begin{feynman}
  \vertex (w) at (-0.9, 0.55) {$\omega$};
  \vertex (f1) at (-0.9,-0.55);
  \vertex[dot] (x) at (0,0) {};
  \vertex[dot] (y) at (1.4,0) {};
  \vertex[dot] (z) at (2.8,0) {};
  \vertex (f2) at (3.7, 0.55); \vertex (f3) at (3.7,-0.55);
  \diagram*{
    (w) -- [extom] (x), (f1) -- (x),
    (x) -- [phom, bend left=45] (y),
    (x) -- [phph, bend right=45] (y),
    (y) -- [phom, bend left=45] (z),
    (y) -- [phph, bend right=45] (z),
    (z) -- (f2), (z) -- (f3),
  };
\end{feynman}
\end{tikzpicture}
\caption{}
\label{fig:Zl-chain}
\end{subfigure}\hfill
\begin{subfigure}[b]{0.31\textwidth}\centering
\begin{tikzpicture}[scale=0.8]
\begin{feynman}
  \vertex (w) at (-0.9, 0.55) {$\omega$};
  \vertex (f1) at (-0.9,-0.55);
  \vertex[dot] (x) at (0,0) {};
  \vertex[dot] (y) at (1.6, 0.9) {};
  \vertex[dot] (z) at (1.6,-0.9) {};
  \vertex (f2) at (2.5, 1.4); \vertex (f3) at (2.5,-1.4);
  \diagram*{
    (w) -- [extom] (x), (f1) -- (x),
    (x) -- [phom] (y),
    (x) -- [phom] (z),
    (y) -- [phph, bend left=40] (z),
    (y) -- [phph, bend right=40] (z),
    (y) -- (f2), (z) -- (f3),
  };
\end{feynman}
\end{tikzpicture}
\caption{}
\label{fig:Zl-I1}
\end{subfigure}\hfill
\begin{subfigure}[b]{0.31\textwidth}\centering
\begin{tikzpicture}[scale=0.8]
\begin{feynman}
  \vertex (w) at (-0.9, 0.55) {$\omega$};
  \vertex (f1) at (-0.9,-0.55);
  \vertex[dot] (x) at (0,0) {};
  \vertex[dot] (y) at (1.6, 0.9) {};
  \vertex[dot] (z) at (1.6,-0.9) {};
  \vertex (f2) at (2.5, 1.4); \vertex (f3) at (2.5,-1.4);
  \diagram*{
    (w) -- [extom] (x), (f1) -- (x),
    (x) -- [phom] (y),
    (x) -- [phph] (z),
    (y) -- [phom, bend left=40] (z),
    (y) -- [phph, bend right=40] (z),
    (y) -- (f2), (z) -- (f3),
  };
\end{feynman}
\end{tikzpicture}
\caption{}
\label{fig:Zl-I2}
\end{subfigure}
\begin{subfigure}[b]{0.31\textwidth}\centering
\begin{tikzpicture}[scale=0.8]
\begin{feynman}
  \vertex (w) at (-0.9, 0.55) {$\omega$};
  \vertex (f1) at (-0.9,-0.55);
  \vertex[dot] (x) at (0,0) {};
  \vertex[dot] (y) at (1.6, 0.9) {};
  \vertex[dot] (z) at (1.6,-0.9) {};
  \vertex (f2) at (2.5, 1.4); \vertex (f3) at (2.5,-1.4);
  \diagram*{
    (w) -- [extom] (x), (f1) -- (x),
    (x) -- [phph] (y),
    (x) -- [phph] (z),
    (z) -- [phom, bend right=40] (y),
    (y) -- [phom, bend right=40] (z),
    (y) -- (f2), (z) -- (f3),
  };
\end{feynman}
\end{tikzpicture}
\caption{}
\label{fig:Zl-eyephiom}
\end{subfigure}
\begin{subfigure}[b]{0.31\textwidth}\centering
\begin{tikzpicture}[scale=0.8]
\begin{feynman}
  \vertex (w) at (-0.9, 0.55) {$\omega$};
  \vertex (f1) at (-0.9,-0.55);
  \vertex[dot] (x) at (0,0) {};
  \vertex[dot] (y) at (1.6, 0.9) {};
  \vertex[dot] (z) at (1.6,-0.9) {};
  \vertex (f2) at (2.5, 1.4); \vertex (f3) at (2.5,-1.4);
  \diagram*{
    (w) -- [extom] (x), (f1) -- (x),
    (x) -- [phph] (y),
    (x) -- [phph] (z),
    (y) -- [chch, bend left=40] (z),
    (y) -- [chch, bend right=40] (z),
    (y) -- (f2), (z) -- (f3),
  };
\end{feynman}
\end{tikzpicture}
\caption{}
\label{fig:Zl-eyechi}
\end{subfigure}
\caption{Feynman diagrams for the renormalisation of the coupling constant $\lambda$ \eqref{eqn:renorm} which corrects the correlator $\la\vf(p_1)\vf(p_2)\vf(p_3)\vf(p_4)\ra$ upto two loops.}
\label{fig:Zlambda-delta}
\end{figure}
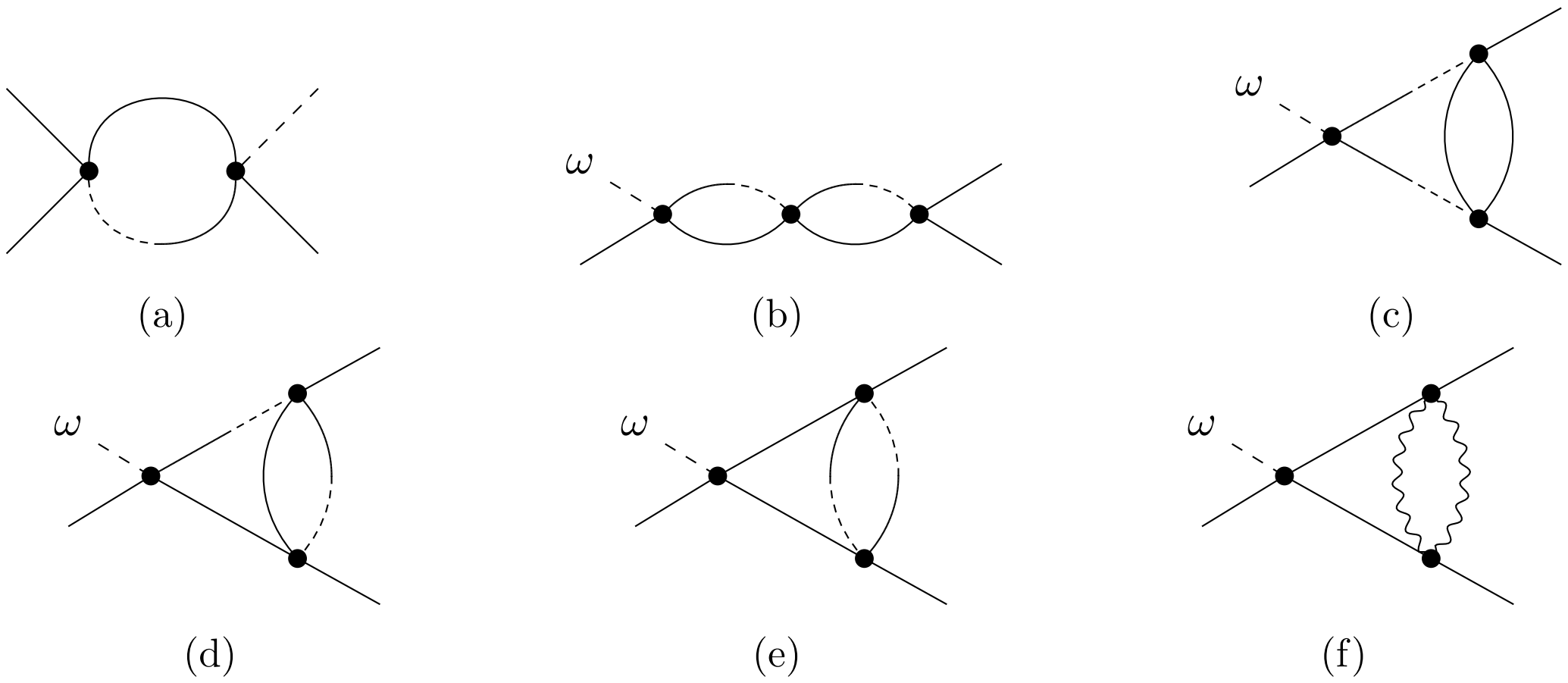

Here we compute the renormalisation constant \eqref{eqn:renorm}. The $\vf^3\omega$ coupling will correct the correlator $\la\vf(p_1)\vf(p_2)\vf(p_3)\vf(p_4)\ra$. The Feynman diagrams upto two loops  are shown in Fig. \ref{fig:Zlambda-delta}. 
\tikzfeynmanset{
  phph/.style={plain},
  phom/.style={draw=none,
    postaction={decorate,decoration={markings,
      mark=between positions 0 and 0.5 step 0.25pt with {\draw (0,0) -- (0.3pt,0);},
      mark=between positions 0.5 and 0.97 step 3.6pt with {\draw (0,0) -- (2pt,0);}}}},
  chch/.style={photon},
  extom/.style={scalar},
}
This results in the following correlator
\begin{align}\label{eqn:ffff}
    \la\vf(p_1)\vf(p_2)\vf(p_3)\vf(p_4)\ra=Z_\vf^2\big(Z_\lambda\mu^\epsilon\lambda+(Z_\lambda\mu^\epsilon\lambda)^2 \, I^{(1)}_{\vf^3\omega}+(Z_\lambda\mu^\epsilon\lambda)^3 \, I^{(2)}_{\vf^3\omega}\big)\,,
\end{align}
where
\begin{align}
    I^{(1)}_{\vf^3\omega} &=-\frac{\,H}{(2\pi)^d}\int d^dp \frac{1}{p^{2\s}(p+l)^\s}+\text{(t,u channels)} \nn \,
    &=-H A_{(0)}\bigg(\frac{3}{\epsilon}+\frac{3}{2}\,c_0-\frac{1}{2}\ln{s^2t^2u^2}\bigg)+O(\epsilon),\nn \, 
    I^{(2)}_{\vf^3\o} 
    &=H^2A_{(0)}^2\Big[\frac9{\epsilon^2}+\frac1\epsilon\Big(6c_0+3c_1+\frac{3N_\s}4-3\ln s^2t^2u^2\Big)\Big]
+\mathcal O(\epsilon^0).
\end{align}
and
\begin{align}\label{eqn:coc1}
   & c_0=\ln(4\pi)-\psi(\s/2)-\psi(\s)+2\psi(3\s/2)-\g_E,\nn \, 
    &c_1=\ln(4\pi)-2\psi(\s/2)-2\psi(\s)+3\psi(3\s/2)-2\g_E,\nn \,
    &s^2=(p_1+p_2)^2,\, t^2=(p_1+p_3)^2,\, u^2=(p_1+p_4)^2.
\end{align} 
Now we express the vertex in terms of the renormalised couplings in \eqref{eqn:renorm}, expand the
resulting expression in powers of $\lambda$, and demand that all poles in $\epsilon$ cancel at
each order in $\epsilon$. This results in \eqref{eqn:zlambda}.

\section{From long range to short range disorder}\label{appendix:interpolate}
In this section we discuss how to obtain the short range correlated disorder \eqref{eqn:short_range_disorder} from the long range  \eqref{eqn:gaussian_longrange} by tuning the value of $\rho$ to $0$. Let us write down the disorder correlation in momentum space.
For a Gaussian disorder  with 
\begin{equation}
\overline{h(p)}=0\,,\quad
  \overline{h(p)\,h(q)} = \frac{H}{|p|^{\rho}}\,\delta^{(d)}(p+q)\,, 
\end{equation}
the position space correlation follows from the Fourier transform
\begin{equation}\label{eq:FT}
  \int \frac{d^dp}{(2\pi)^d}\,\frac{e^{ip\cdot x}}{|p|^{\rho}}
  = \frac{c_\rho}{|x|^{d-\rho}}\,, \qquad
  c_\rho = \frac{\Gamma\!\left(\frac{d-\rho}{2}\right)}{2^{\rho}\,\pi^{d/2}\,\Gamma\!\left(\frac{\rho}{2}\right)}\,,
  \qquad 0<\rho<d\,.
\end{equation}
Hence
\begin{equation}\label{eqn:hhcorr}
  \overline{h(x)\,h(y)} =\frac{H\ c_\rho}{|x-y|^{d-\rho}}\,.
\end{equation}
In the limit $\rho\to 0$ the normalization vanishes
\begin{equation}
 \lim_{\rho \rightarrow 0} c_\rho \simeq \frac{\rho}{2}\,\frac{\Gamma(d/2)}{\pi^{d/2}} \;\longrightarrow\; 0\,,
\end{equation}
and \eqref{eqn:hhcorr} vanishes at any fixed $x\neq y$. On the other hand, its integral over a ball of radius $R$ remains finite:
\begin{equation}
  \int_{|x|<R} d^dx\,\frac{c_\rho}{|x|^{d-\rho}}
  = c_\rho\,S_d\,\frac{R^{\rho}}{\rho}
  \;\simeq\; R^{\rho} \;\xrightarrow{\;\rho\to 0\;}\; 1\,,
  \qquad S_d=\frac{2\pi^{d/2}}{\Gamma(d/2)}\,,
\end{equation}
for every $R>0$. The kernel therefore tends to a delta function,
\begin{equation}
  \frac{c_\rho}{|x|^{d-\rho}} \;\xrightarrow{\;\rho\to 0\;}\; \delta^{(d)}(x)\,,
  \qquad\Longrightarrow\qquad
  \overline{h(x)\,h(y)} \;\xrightarrow{\;\rho\to 0\;}\; H\,\delta^{(d)}(x-y)\,,
\end{equation}
which is uncorrelated disorder. This implies that the results of Sec. \ref{sec:rflrim} follow as a special case of those in Sec. \ref{sec:rflrim_lrn} by carefully taking the limit $\rho \rightarrow 0$.
We write below the scaling dimension of the operator $\vf^n$ for $\rho \geq 0$ 
\begin{align}
\Delta_{\varphi^n}
&=n\,\left(\frac{d-\rho-2\sigma}{2}\right)+\frac{n(n-1)}{6}\epsilon-\frac{n(n-1)(n-3)}{18}\bigg(\frac{N^{(\rho)}_\sigma}{4}+P^{(\rho)}_\sigma\bigg)\epsilon^2\nn
&+\delta_{\rho,0}\,\frac{n(n-4)}{648}\,N^{(\rho)}_\sigma\,\epsilon^2+\mathcal O(\epsilon^3)\,.    
\end{align}

\section{Non-conservation of stress tensor}\label{appendix:stress_tensor}
In this section we show that the theory described by \eqref{eqn:ell0} does not have a conserved stress tensor as expected from a non-local theory. We use the Caffarelli-Silvestre trick to rewrite this non-local Gaussian theory as an equivalent higher-dimensional theory \cite{Caffarelli_2007}. We uplift the Cardy fields in a higher-dimensional manifold as
$\hat{\vf}(x,y)\,, \hat{\o}(x,y)\,,\hat{\chi}_i (x,y)$ where $y$ is the extra coordinate that takes values in the flat space in $p=2-\s$ dimensions. The values of the fields in the plane $y=0$ are the Cardy fields $\vf(x), \o(x)$ and $\chi_i(x)$ 
\begin{align}
 \hat{\vf}(x,0)=\vf(x)\,, \hat{\o}(x,0)=\o(x)\,,\hat{\chi}_i (x,0)=\chi_i(x)\,.   
\end{align}
We use $X\equiv \{x,y\}$ to denote the $d+p$-dimensional space. In this space we have the local action as
\begin{align}
    S_{\text{local}}=\int d^dx \,d^py \, \mathcal{L}_{\text{local}}\,,
\end{align}
where 
\begin{align} \mathcal{L}_{\text{local}}=\bigg[\partial_X\hat\vf(X)\partial_X\hat\o(X)+\sum_{i=2}^{n}\partial_X\hat{\chi}_i(X)\partial_X\hat{\chi}_i(X)-\delta^{(p)}(y)\bigg(\frac{H}{2}\hat\o^2-\frac{\lambda}{6}\hat{\vf}^3\hat{\o}-\frac{\lambda}{4}\hat{\vf}^2\hat{\chi}_i^2\bigg)\bigg]\,.
\end{align}
Here $\mathcal{L}_{\text{local}}$ is a $d+p$ dimensional theory with a $d$ dimensional defect. The equations of motion of the $d+p$-dimensional theory is given by
\begin{align}\label{eom}
    E_\o &\equiv-\partial_X^2\hat\vf-H \delta^{(p)}(y)\,\hat{\o}+\delta^{(p)}(y)\frac{\lambda}{6}\hat{\vf}^3=0 \,,\nn 
    E_\vf & \equiv -\partial_X^2\hat{\o}+\delta^{(p)}(y)\, \bigg(\frac{\lambda}{2}\hat{\vf}^2\hat{\o}+\frac{\lambda}{2}\hat{\vf}\sum_{i=2}^{n}\hat{\chi}_i^2\bigg)=0\,,\nn 
    E_{\chi_i} &\equiv -2\partial_X^2 \hat{\chi}_i+\delta^{(p)}(y)\, \frac{\lambda}{2}\hat{\vf}^2\hat{\chi}_i=0 \,. 
\end{align}
The  stress tensor  reads
\begin{align}
T_{AB}&=\partial_A\hat{\vf}\partial_B\hat{\o}+\partial_A\hat{\o}\partial_B\hat{\vf}+2\sum_{i=2}^{n}\partial_A\hat{\chi}_i\partial_B\hat{\chi}_i-\delta_{AB}\mathcal{L}_{\text{local}}\nn \,
    &= \partial_A\hat{\vf}\partial_B\hat{\o}+\partial_A\hat{\o}\partial_B\hat{\vf}+2\sum_{i=2}^{n}\partial_A\hat{\chi}_i\partial_B\hat{\chi}_i-\delta_{AB}\bigg(\partial_K\hat\vf\partial^K\hat\o+\sum_{i=2}^{n}\partial_K\hat{\chi}_i\partial^K\hat{\chi}_i\bigg)\nn \,
    & -\delta^{\parallel}_{AB}\delta^{(p)}(y)\bigg(-\frac{H}{2}\hat{\o}^2+\frac{\lambda}{6}\hat{\vf}^3\hat{\o}+\frac{\lambda}{4}\hat{\vf}^2\hat{\chi}_i^2\bigg)\,,
\end{align}
where 
\begin{align}
    A, B &=1,2,\cdots, d+p\,,\nn
    \mu,\nu &=1,2,\cdots d\,,\nn
    a,b &=d+1,\cdots d+p\,.
\end{align}
Here $\delta^{\parallel}_{AB}$ is  non zero when both $A, B$ take the values $\mu,\nu$. The derivative of the stress tensor gives
\begin{align}
\partial^AT_{AB}=\partial^2\hat{\vf}\partial_B\hat{\o}+\partial^2\hat{\o}\partial_B\hat{\vf}+2\sum_{i=2}^{n}\partial^2\hat{\chi}_i\partial_B\hat{\chi}_i-\delta^{\parallel}_{AB}\delta^{(p)}(y) \partial^{A}\bigg(-\frac{H}{2}\hat{\o}^2+\frac{\lambda}{6}\hat{\vf}^3\hat{\o}+\frac{\lambda}{4}\hat{\vf}^2\hat{\chi}_i^2\big)\bigg)\,.
\end{align}
If $B=\nu$, $\partial^AT_{A\nu}=\partial_\nu\hat{\vf}E_\vf+\partial_\nu\hat{\o}E_\o+\sum_{i=2}^{n}\partial_{\nu}\chi_iE_{\chi_i}$, which vanishes on-shell using the equation of motions \eqref{eom}. This shows that the stress tensor is conserved along the parallel directions. On the other hand, if $B=b$, $\partial^AT_{Ab}=\partial_b\hat{\vf}\partial^2\hat{\o}+\partial_b\hat{\o}\partial^2\hat{\vf}+\sum_{i=2}^{n}\partial_b\chi_i\partial^2\hat{\chi}_i\neq0$. This shows that the stress tensor is not conserved along the perpendicular directions.

\section{Invariance under super-Poincaré transformations}\label{appendix:ps_invariance}
In this section, we show how the long range Ising model with a long range disorder, given by the Lagrangian \eqref{eqn:ps_susy} is invariant under super-Poincaré transformations. The super-Poincaré transformations consist of super-translations and super-rotations. The super-space metric $ds^2=dx^2-\frac{2\s}{H}d\theta \,d\bar\theta$ is invariant under these transformations.
Under super-translations $\d\theta=\varepsilon,\,\d\bar\theta=\bar\varepsilon$ the fields transform as
\begin{align}
    \d\vf=\bar\varepsilon\psi-\varepsilon\bar\psi ,\quad \d\psi=\varepsilon\o,\quad\d\bar\psi=\bar\varepsilon\o,\quad \d\o=0\,.
\end{align}
Super-rotations mix the bosonic and Grassmann coordinates of superspace. They act as
\begin{equation}
\delta x_\mu=\varepsilon_{\mu\theta}\,\theta+\varepsilon_{\mu\bar\theta}\,\bar\theta\,,\qquad
\delta\theta=\frac{H}{\sigma}\,\varepsilon_{\mu\bar\theta}\,x^\mu\,,\qquad
\delta\bar\theta=-\frac{H}{\sigma}\,\varepsilon_{\mu\theta}\,x^\mu\,,
\label{eq:superrot}
\end{equation}
where $\varepsilon_{\mu\theta}$ and $\varepsilon_{\mu\bar\theta}$ are constant Grassmann-odd parameters.
The coefficient $H/\sigma$ is fixed by requiring that the superspace interval
$y^2=x^2-\frac{2\sigma}{H}\,\theta\bar\theta$ be invariant.
A scalar superfield transforms as
$\delta\Phi=\big(\delta x^\mu\partial_\mu+\delta\theta\,\partial_\theta+\delta\bar\theta\,\partial_{\bar\theta}\big)\Phi$.
Expanding in $\theta,\bar\theta$, this induces the following transformations of the
component fields:
\begin{equation}
\begin{aligned}
\delta\varphi&=\frac{H}{\sigma}\,x^\mu\big(\varepsilon_{\mu\bar\theta}\,\bar\psi-\varepsilon_{\mu\theta}\,\psi\big)\,,
&\qquad
\delta\omega&=\varepsilon_{\mu\theta}\,\partial^\mu\psi-\varepsilon_{\mu\bar\theta}\,\partial^\mu\bar\psi\,,\\
\delta\bar\psi&=-\varepsilon_{\mu\theta}\,\partial^\mu\varphi-\frac{H}{\sigma}\,x^\mu\varepsilon_{\mu\theta}\,\omega\,,
&\qquad
\delta\psi&=-\varepsilon_{\mu\bar\theta}\,\partial^\mu\varphi-\frac{H}{\sigma}\,x^\mu\varepsilon_{\mu\bar\theta}\,\omega\,.
\end{aligned}
\label{eq:superrot-fields}
\end{equation}
These transformations leave the action invariant.
\section{Comparison with earlier work}\label{appendix:bray}
In this appendix we show how to extract the anomalous dimension $\g_\vf$   in \eqref{eqn:phi_o_anmdim_srn} from \cite{Bray1985}. This can be read off from the exponent for $n=1$ below eqn. 4.4 of \cite{Bray1985}
\begin{align}\label{eqn:lre}
    \lambda_{\text{LRE}}=\frac{E(\s)}{108}\epsilon^2+\O(\epsilon^3)\,,
\end{align}
where $E(\s)=\frac{\G(\frac{3\s}{2})\G(\s/2)^3}{\G(\s)^3}$. The decay exponent $\lambda_{\text{LRE}}$ is related to  the amputated disconnected correlation function 
\begin{align}\label{lamblre}
    A(k)=\frac{G_{\text{disconnected}}}{G_{\text{connected}}^2}\sim k^{-\lambda_{\text{LRE}}}\,.
\end{align} 
The connected  and disconnected correlation functions can be written in terms of  the decay exponents $\eta$ and $\bar\eta$ respectively
\begin{align}\label{eqn:conn_dis_mon}
    G_{\text{connected}}(k)&\sim\frac{1}{k^{2-\eta}} \,,\nn
    G_{\text{disconnected}}(k)&\sim\frac{1}{k^{4-\bar\eta}}\,.
\end{align}
This implies 
\begin{align}\label{eqn:glre}
    \lambda_{\text{LRE}}\equiv2\eta-\bar\eta\,.
\end{align}
These correlation functions can be written in terms of Cardy fields \eqref{eqn:chi_constraint} \cite{Kaviraj:2019tbg}
\begin{align}
    G_{\text{connected}}&=\la\f_1\f_1\ra-\la\f_1\f_i\ra=\la\vf\o\ra\,,\nn
    G_{\text{disconnected}}&=\la\f_1\f_i\ra=\la\vf\vf\ra
\end{align}
The scaling dimensions of the Cardy fields read
\begin{align}
    \D_\vf&=\frac{d}{2}-\s+\g_\vf\,,\quad
   \D_\o=\frac{d}{2}-\g_\vf\,,
\end{align}
where we used $\g_\o=-\g_\vf$ which follows from $Z_\vf Z_\o=1$ \eqref{eqn:zphio}. In momentum space this translates to 
\begin{align}\label{eqn:conn_dis}
    G_{\text{connected}}&\sim {k^{\D_\vf+\D_\o-d}}=k^{-\s} \,,\nn
    G_{\text{disconnected}}&\sim k^{2\D_\vf-d}=k^{2\g_\vf-2\s}\,.
\end{align}
Comparing \eqref{eqn:conn_dis} and \eqref{eqn:conn_dis_mon} we obtain 
\begin{align}
  \eta=2-\s  \,,\quad \bar\eta=4-2\s+2\g_\vf\,.
\end{align}
This results in 
\begin{align}\label{eqn:lre2}
   \lambda_{\text{LRE}}\equiv2\eta-\bar\eta=-2\g_\vf\,.  
\end{align}
Substituting \eqref{eqn:lre} in \eqref{eqn:lre2} gives \eqref{eqn:phi_o_anmdim_srn}.
\section{Unmixing of operators for the long range disorder}\label{appendix:mixing}
In this appendix, we discuss the unmixing of  operators given in Table \ref{table:long_range_noise}.  We work with the equivalence class of operators up to a total derivative. There are five operators 
\[
\begin{aligned}
\O_1=\vf\omega(\chi^2)^2\,,
\O_2=(\chi^2)^3\,,
\O_3=\frac{1}{H}(\partial\vf)^2(\chi^2)^2\,,
\O_4=\frac{1}{H}\vf\partial^2\vf(\chi^2)^2\,,
\O_5=\frac{1}{H}\vf^2\chi^2(\chi\partial^2\chi)\,\,,
\end{aligned}
\]
which share the same bare dimension and mix. We use the OPE method to compute the mixing matrix of these operators following \cite{Kaviraj:2020pwv}. The complete set of the OPE computation is shown below  
\begin{align}
\varphi\omega(\chi^2)^2(0)\times\chi^2\varphi^2(x)\;&\sim\;
16\langle\varphi\varphi\rangle_0\langle\chi_i\chi_j\rangle_0\,\varphi\omega\chi^2\chi_i\chi_j
+2\langle\varphi\varphi\rangle_0\langle\varphi\omega\rangle_0(\chi^2)^3\nonumber\\
&\quad+8x^\mu x^\nu\langle\varphi\omega\rangle_0\langle\chi_i\chi_j\rangle_0\,
\varphi\chi^2\chi_i\,\partial_\mu\partial_\nu(\varphi\chi_j)+\ldots\label{eq:O1V2}\\[4pt]
\varphi\omega(\chi^2)^2(0)\times\varphi^3\omega(x)\;&\sim\;
6\langle\varphi\varphi\rangle_0\langle\varphi\omega\rangle_0\,\varphi\omega(\chi^2)^2
+\tfrac32\,x^\mu x^\nu\langle\varphi\omega\rangle_0\langle\varphi\omega\rangle_0
\big(\partial_\mu\partial_\nu\varphi^2\big)(\chi^2)^2+\ldots\label{eq:O1V1}\\[4pt]
(\chi^2)^3(0)\times\chi^2\varphi^2(x)\;&\sim\;
3x^\mu x^\nu\langle\chi_i\chi_j\rangle_0\langle\chi_i\chi_j\rangle_0
\big(\partial_\mu\partial_\nu\varphi^2\big)(\chi^2)^2\nonumber\\
&\quad+12x^\mu x^\nu\langle\chi_i\chi_j\rangle_0\langle\chi_i\chi_k\rangle_0
\big(\partial_\mu\partial_\nu\varphi^2\big)\chi^2\chi_j\chi_k+\ldots\label{eq:O2V2}\\[4pt]
(\partial\varphi)^2(\chi^2)^2(0)\times\varphi^3\omega(x)\;&\sim\;
3x^\mu x^\nu\,\partial^\alpha\langle\varphi\varphi\rangle_0\,\partial_\alpha\langle\varphi\omega\rangle_0
\big(\partial_\mu\partial_\nu\varphi^2\big)(\chi^2)^2\nonumber\\
&\quad+6\,\partial^\alpha\langle\varphi\varphi\rangle_0\,\partial_\alpha\langle\varphi\varphi\rangle_0\,
\varphi\omega(\chi^2)^2+\ldots\label{eq:O3V1}\\[4pt]
(\partial\varphi)^2(\chi^2)^2(0)\times\chi^2\varphi^2(x)\;&\sim\;
-32x^\nu\langle\chi_i\chi_j\rangle_0\,\partial^\mu\langle\varphi\varphi\rangle_0
\,(\partial_\mu\varphi)\chi^2\chi_i\,\partial_\nu(\varphi\chi_j)\nonumber\\
&\quad+2\,\partial^\alpha\langle\varphi\varphi\rangle_0\,\partial_\alpha\langle\varphi\varphi\rangle_0(\chi^2)^3+\ldots\label{eq:O3V2}\\[4pt]
\varphi\,\partial^2\varphi\,(\chi^2)^2(0)\times\varphi^3\omega(x)\;&\sim\;
\tfrac32\,x^\mu x^\nu\langle\varphi\omega\rangle_0\,\partial^2\langle\varphi\varphi\rangle_0
\big(\partial_\mu\partial_\nu\varphi^2\big)(\chi^2)^2\nonumber\\
&\quad+\tfrac32\,x^\mu x^\nu\langle\varphi\varphi\rangle_0\,\partial^2\langle\varphi\omega\rangle_0
\big(\partial_\mu\partial_\nu\varphi^2\big)(\chi^2)^2\nonumber\\
&\quad+6\langle\varphi\varphi\rangle_0\,\partial^2\langle\varphi\varphi\rangle_0\,
\varphi\omega(\chi^2)^2+\ldots\label{eq:O4V1}\\[4pt]
\varphi\,\partial^2\varphi\,(\chi^2)^2(0)\times\chi^2\varphi^2(x)\;&\sim\;
2\langle\varphi\varphi\rangle_0\,\partial^2\langle\varphi\varphi\rangle_0(\chi^2)^3
+16\langle\varphi\varphi\rangle_0\langle\chi_i\chi_j\rangle_0\,
\varphi\,\partial^2\varphi\,\chi^2\chi_i\chi_j\nonumber\\
&\quad+8x^\mu x^\nu\,\partial^2\langle\varphi\varphi\rangle_0\langle\chi_i\chi_j\rangle_0\,
\varphi\chi^2\chi_i\,\partial_\mu\partial_\nu(\varphi\chi_j)+\ldots\label{eq:O4V2}\\[4pt]
\varphi^2\chi^2(\chi\cdot\partial^2\chi)(0)\times\varphi^3\omega(x)\;&\sim\;
6\langle\varphi\varphi\rangle_0\langle\varphi\omega\rangle_0\,
\varphi^2\chi^2(\chi\cdot\partial^2\chi)+\ldots\label{eq:O5V1}\\[4pt]
\varphi^2\chi^2(\chi\cdot\partial^2\chi)(0)\times\chi^2\varphi^2(x)\;&\sim\;
16\langle\varphi\varphi\rangle_0\langle\chi_i\chi_j\rangle_0\,
\varphi^2\chi_i\chi_j(\chi\cdot\partial^2\chi)
+8\langle\varphi\varphi\rangle_0\langle\chi_i\chi_j\rangle_0\,
\varphi^2\chi^2\chi_j\,\partial^2\chi_i\nonumber\\
&\quad+4x^\mu x^\nu\langle\varphi\varphi\rangle_0\,\partial^2\langle\chi_i\chi_j\rangle_0\,
\varphi\chi^2\chi_i\,\partial_\mu\partial_\nu(\varphi\chi_j)+\ldots\label{eq:O5V2}
\end{align}
One useful relation which came up during the computation is the total-derivative relation
$\varphi\,\partial_\mu\varphi\,\chi^2(\chi\cdot\partial_\mu\chi)\cong
-\tfrac14(\partial\varphi)^2(\chi^2)^2-\tfrac14\varphi\,\partial^2\varphi\,(\chi^2)^2$.
The anomalous dimension mixing matrix at the fixed point is 
\begin{equation}
\frac{\Gamma}{\epsilon}=
\begin{pmatrix}
\frac53 & \frac16 & -\frac{\sigma^2}{12(\sigma+1)} & \frac{\sigma^2}{4(\sigma+1)} & \frac{\sigma^2}{3(\sigma+1)}\\[6pt]
0 & 0 & \frac{\sigma^2}{2(\sigma+1)} & \frac{\sigma^2}{2(\sigma+1)} & 0\\[6pt]
\frac13 & \frac16 & \frac{\sigma(\sigma+8)}{6(\sigma+1)} & \frac{\sigma^2}{6(\sigma+1)} & 0\\[6pt]
-\frac13 & -\frac16 & \frac{1}{3(\sigma+1)} & \frac{5-\sigma}{3} & -\frac{\sigma^2}{3(\sigma+1)}\\[6pt]
0 & 0 & \frac{\sigma^2-4}{12(\sigma+1)} & \frac{4-\sigma^2}{12(\sigma+1)} & \frac{18+14\sigma-\sigma^2}{6(\sigma+1)}
\end{pmatrix}\,.
\label{eq:mixing}
\end{equation}
This mixing matrix can be diagonalised for specific values of $\s$ to obtain \ the anomalous dimension.

\bibliographystyle{JHEP}
\bibliography{ref}
\end{document}